\documentclass[a4paper,11pt]{article}
\pdfoutput=1

\usepackage[usenames,dvipsnames,table]{xcolor}
\usepackage[utf8]{inputenc}
\usepackage{jheppub}
\usepackage{comment}
\usepackage{ytableau}
\usepackage{cancel} 
\usepackage{xcolor}
\usepackage{amsmath,bm}
\usepackage{mathtools}
\usepackage{float}
\usepackage{graphicx}
\usepackage{amsmath, amssymb}
\usepackage{youngtab}
\usepackage{changepage}
\usepackage{etoolbox}

\pretocmd{\eqref}{Eq.\:}{}{}

\usepackage{tikz-cd} 
\usepackage{circuitikz}
\usepgfmodule{shapes}
\usetikzlibrary{decorations.pathmorphing}
\usetikzlibrary{decorations.pathreplacing,decorations.markings,snakes}
\usetikzlibrary{backgrounds, arrows,calc,shapes,decorations.pathreplacing, automata,positioning}
\usetikzlibrary {arrows.meta}
\usetikzlibrary{shapes.misc}

\tikzset{cross/.style={cross out, draw=black, minimum size=5*(#1-\pgflinewidth), inner sep=0pt, outer sep=0pt}, 
cross/.default={2pt}}
\tikzset{snake it/.style={decorate, decoration=snake}}
\tikzset{mid arrow/.style={postaction={decorate,decoration={
        markings,
        mark = at position .55 with {\arrow[#1]{Straight Barb[width=5pt]}}
    }}}}   
\tikzset{mid arrowsm/.style={postaction={decorate,decoration={
        markings,
        mark = at position .55 with {\arrow[#1]{Straight Barb[width=3pt]}}
    }}}}     
\tikzset{middx arrowsm/.style={postaction={decorate,decoration={
        markings,
        mark = at position .7 with {\arrow[#1]{Straight Barb[width=3pt]}}
    }}}}      
\tikzset{midsx arrowsm/.style={postaction={decorate,decoration={
        markings,
        mark = at position .4 with {\arrow[#1]{Straight Barb[width=3pt]}}
    }}}}

\newcommand{\DHB}[1]{\Delta^{HB}_{#1}}

\def\cN{{\cal N}}

\def\cS{{\cal S}}

\def\CZ{{\cal Z}}

\def\d{\delta}

\def\D{\Delta}

\newcommand{\nn}{\nonumber}
\newcommand{\PFS}[1]{\mathcal{Z}_{#1}}

\newcommand{\intd}{\int \; \text{d}}

\newcommand{\DCB}[1]{\Delta^{\rm CB}_{#1}}

\title{Algorithmic mirror dualization through bad theories: symplectic theories and antisymmetric matter

}

\author[a]{Riccardo Comi}
\author[b,c]{Sebastiano Garavaglia}
\affiliation[a]{Abdus Salam Centre for Theoretical Physics, Imperial College London, London SW7 2AZ, UK}
\affiliation[b]{Dipartimento di Fisica, Università degli Studi di Milano-Bicocca, Piazza della Scienza 3, I-20126 Milano, Italy}
\affiliation[c]{INFN, Sezione di Milano--Bicocca, Piazza della Scienza 3, I-20126 Milano, Italy}
\emailAdd{rcomi@ic.ac.uk} 
\emailAdd{s.garavaglia18@campus.unimib.it}

\abstract{
We develop a purely field-theoretical algorithm to derive mirror dualities for 3d $\mathcal{N}=4$ gauge theories with symplectic gauge groups and/or matter in the antisymmetric representation, relying solely on Aharony duality. Our approach generalises the deconfinement technique, in which not only matter in tensor representations but also symplectic gauge nodes can be traded for suitable unitary gauge nodes coupled to quiver theories. The construction exploits spontaneous symmetry breaking in bad theories (in particular, the subclass of broken theories) with gauged emergent symmetries, a mechanism we establish via partition function identities. We recover known mirror dualities and derive new ones for theories beyond known brane constructions, whose mirrors generically admit quasi-Lagrangian descriptions. We further derive electric dualities, some of which relate theories describing instanton moduli spaces, and initiate the study of the distributional structure of the partition function of bad symplectic SQCD.
}

\begin{document} 

\maketitle
\flushbottom
\newpage

\section{Introduction}
\label{sec:intro}

Mirror dualities \cite{Intriligator:1996ex} are among the most interesting and well-studied dualities in supersymmetric quantum field theory. They provide interesting insight in the non-perturbative dynamics
of theories with eight supercharges in various dimensions as well as an interesting playground to study properties about IR dualities more in general. An interesting property to investigate is whether they can be systematically derived from simpler dualities, such as Seiberg-like ones. This question is indeed a piece of a the broader investigation of the intricate network of IR dualities in different dimensions and amount of supercharges.

Much work has been already put in this direction. Initially, (some) mirror dualities have been shown to follow from $\mathcal{S}$-duality of Hanany-Witten Type IIB brane \cite{Hanany:1996ie,deBoer:1996ck,Kapustin_1998,Hanany:1999sj,deBoer:1996mp,Feng:2000eq}. It was later shown that mirror dualities for linear and circular quivers with unitary gauge groups can be derived solely from field theoretic arguments using a strategy called \textit{mirror dualization algorithm} \cite{Hwang:2021ulb,Comi:2022aqo,Comi:2026lcj,Brolis:2026tph}. This procedure, inspired from the pioneering work of Kapustin and Strassler for Abelian gauge theories \cite{Kapustin:1999ha}, effectively implements the idea of $\mathcal{S}$-dualizing a theory piecewise, in the spirit of \cite{Gaiotto:2008ak}. An important result of this outline of works is that all the elementary dualities involved are proved to be consequence of Aharony duality \cite{Aharony:1997gp}, therefore establishing a hierarchy where Seiberg-like dualities in three dimensions result to be more elementary than mirror dualities, at least for a class of unitary quiver gauge theories.

The aim of this work is to extend these results to the case of 3d $\mathcal{N}=4$ gauge theories with symplectic gauge group and to theories with matter in the antisymmetric representation to establish a purely field theoretic strategy, assuming only Aharony duality, to derive also these mirror dualities\footnote{It is important to point out that theories with symplectic gauge group are known to enjoy two type of mirror dualities, one relating them to D-shaped quivers with unitary gauge groups and the second to quivers with alternating orthogonal/symplectic gauge groups. In this work we refer only to the former type of mirror dualities thus never including orthogonal gauge groups. The second type of mirror dualities have not been investigated yet in this direction.}.
The results presented are not simply incremental in this direction as we introduce a new strategy, that is distinguished by its similarity to the \textit{deconfinement} techinique.
On a general ground, the procedure of \textit{deconfinement} typically refers to trading a supermultiplet in a tensor representation for a quiver gauge theory with no tensor matter. 
By further performing a sequence of dualization involving only simpler dualities, one can derive an IR dual of the initial theory. This strategy has been used widely in the context of three and four dimensional theories with four supercharges \cite{Bottini:2022vpy,Pasquetti:2019uop,Benvenuti:2020gvy,Bajeot:2022lah,Benvenuti:2024glr,Amariti:2024usp,Amariti:2025lem}.

In this work we employ this strategy by describing how to  deconfine a 3d $\mathcal{N}=4$ hypermultiplet in the antisymmetric representation of a $USp(2N)$ or $U(N)$ gauge group to derive mirror dualities for these theories. More importantly, we introduce a generalization of the deconfinement technique by describing how to trade a $USp(2N)$ gauge group as $U(2N)$ coupled to a gauge theory. If we invert the logic, the procedure is equivalent to identify a 3d $\mathcal{N}=4$ gauge theory with unitary gauge groups that exibit spontaneous symmetry breaking of a $U(2N)$ global symmetry to $USp(2N)$. By combining this strategy with already proven mirror dualities for unitary quivers, we establish an algorithmic strategy to derive mirror dualities for theories with symplectic gauge groups and/or antisymmetric matter. With this strategy we are not only able to recover dualities already motivated from brane dualities but also to discuss more generic theories, as we will explain in a moment.

To be more concrete, let us show an example to illustrate the procedure.
Let us consider the known mirror duality for $USp(4)$ with $7$ flavors.\cite{Hanany:1999sj, Kapustin_1998, deBoer:1996ck,deBoer:1996mp}
\begin{figure}[h!]
    \centering
    \includegraphics[width=.75\linewidth]{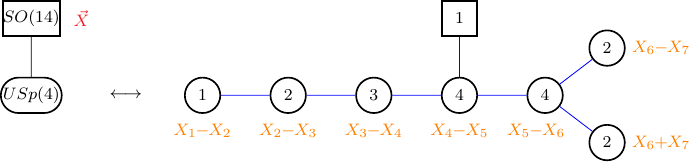}
    \caption{Mirror duality between $USp(4)$ SQCD with $7$ flavours and a $D$-shaped unitary quiver. Here and in the rest of the paper, we depict real mass parameters for flavour symmetries in red and FI parameters (i.e.\ parameters for topological symmetries) in orange. Hypermultiplets in the mirror theory are drawn in blue (see Section~\ref{sec:notation}).}
    \label{fig: intro_usp4_mirror}
\end{figure}
\\We claim that the $USp(4)$ gauge group of the SQCD theory can be traded with a quiver gauge theory as follows.
\begin{figure}[h!]
    \centering
    \includegraphics[width=.35\linewidth]{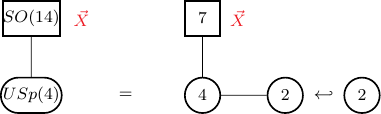}
    \caption{The $USp(4)$ gauge group traded for a $U(4)$ gauge node coupled to a $U(2)$ node, with the $U(2)$ subgroup of the quiver's emergent topological symmetry gauged. Here and in the following, a gauge node attached to a theory via a hook arrow denotes the gauging of (a subgroup of) that theory's global symmetry.}
    \label{fig: usp4deconf_introex}
\end{figure}
\\That is we can trade the $USp(4)$ gauge group for $U(4)$ coupled to a $U(2)$ with a bifundamental hyper. The $U(2)$ gauge group is then balanced, as it sees 4 effective flavors, thus its topological symmetry is enhanced to $SU(2)$ which can be completed to $U(2)$ by combining it with the $U(1)$ topological symmetry of the $U(4)$ gauge group. Crucially, this topological symmetry is gauged, which triggers the confinement of the tail and the conversion of the gauge group from $U(4)$ to $USp(4)$.

We will describe later in more detail this statement and how it can be proved, for the moment being let us use this statement to derive the mirror dual for $USp(4)$ with $7$ flavors. We start from the unitary linear quiver on the r.h.s.~of Figure \ref{fig: usp4deconf_introex}, without the topological symmetry being gauged, perform mirror duality on it and then, finally, gauge the $U(2)$ symmetry. The picture is schematically the following.
\begin{figure}[H]
    \centering
    \includegraphics[width=.75\linewidth]{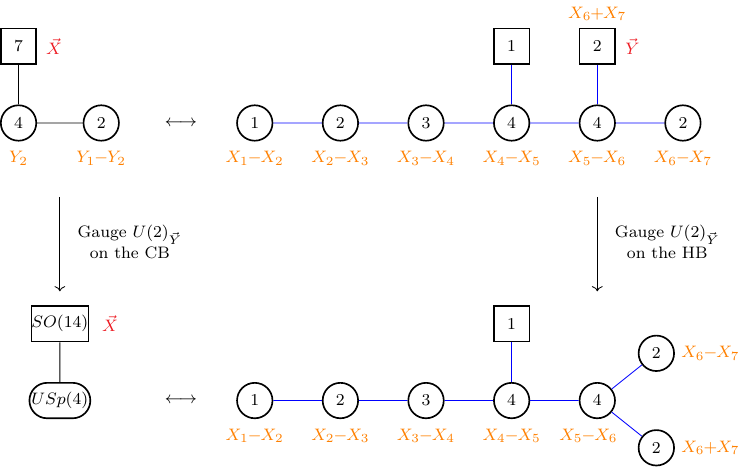}
    \caption{Derivation of the mirror dual of $USp(4)$ SQCD with $7$ flavours. The first line shows the mirror duality between linear unitary quivers, where the $U(2)_{\vec Y}$ symmetry emerges on the Coulomb branch on the l.h.s.\ and appears as a manifest flavour symmetry on the r.h.s. In the second line, gauging $U(2)_{\vec Y}$ converts $U(4)$ into $USp(4)$ on the l.h.s., yielding the mirror duality for $USp(4)$ with $7$ flavours.}
    \label{fig: intro_usp4_derivation}
\end{figure}
On the l.h.s.~by gauging the $U(2)$ topological symmetry we trigger an RG-flow which results in the spontaneous breaking of the $U(4)$ gauge symmetry to $USp(4)$, while on the r.h.s.~it corresponds to the gauging of a flavor symmetry, as expected in a typical mirror duality, which yields the D-shaped quiver. By generalizing this procedure to higher rank cases, generic number of flavors and even quiver theories, we can derive mirror dualities for generic theories containing $USp(2N)$ gauge nodes.

Having established the strategy, it is then crucial to prove that trading the $USp(4)$ gauge group for $U(4)$ coupled to a quiver gauge theory with a gauged topological symmetry is valid. 
In order to do that, we study the theory causing the breaking of the gauge symmetry in isolation, that is we freeze the $U(4)$ gauge symmetry and study what happens to this theory when we perform the $U(2)$ gauging of its emergent topological symmetry. As it usual for this type of problems, it is quite powerful to study the gauging on its mirror dual, where the symmetry becomes a flavor symmetry. Following this strategy we see that the gauging in the mirror dual leads to a \textit{bad} node, in the nomenclature of Gaiotto-Witten \cite{Gaiotto:2008ak}.
\begin{figure}[]
    \centering
    \includegraphics[width=.55\linewidth]{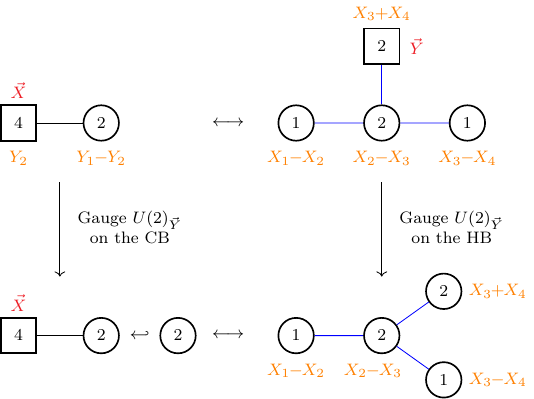}
    \caption{The theory responsible for the conversion of the $U(4)$ gauge node to $USp(4)$, studied in isolation. The first line shows a mirror duality between unitary quivers. In the second line, we gauge $U(2)_{\vec Y}$; on the r.h.s., the new $U(2)$ gauge node is bad. Its partition function shows that the theory is broken, with the $U(4)$ symmetry emerging on the Coulomb branch spontaneously broken to $USp(4)$.}
    \label{fig: introbrokentheory}
\end{figure}
This theory can be nonetheless studied using a recently introduced strategy, called the \textit{electric algorithm} \cite{Giacomelli:2023zkk,Giacomelli:2024laq}.
The strategy starts from the key result that the partition function of $U(N)$ SQCD with $F$ fundamental hypermultiplets is distributionally equivalent to a sum of \textit{frames}, each corresponding to the partition function of good unitary SQCD of lower rank, a contribution from free chiral multiplets, and, generically, a $\delta$ function.

For $N\le F\le 2N-1$, there is a single frame without a $\delta$ function, describing the vacuum the theory reaches for generic FI parameters. Physically, for generic values of the FI parameter, bad $U(N)$ SQCD flows to good $U(F-N)$ SQCD with $F$ flavours, together with $2N-F$ free twisted hypermultiplets~\cite{Kim:2012uz,Yaakov:2013fza}. However, by giving a VEV to a monopole operator, as signalled by the $\delta$ functions, the theory can instead reach different vacua, described by good $U(N')$ SQCD theories with $F-N< N'\le\lfloor F/2\rfloor$.

This same picture can be extended to generic unitary quiver theories, where now the computation of the frames does not go trough a fresh new computation but instead leverage on the SQCD result, by applying iteratively the SQCD formula locally on the bad nodes of the quiver until every frame is a good theory. Sometimes, for special quiver theories, it happens that all the final frames are identical up to global symmetry transformations and when this happens the theories are said to be \textit{broken}. It was argued first in \cite{Comi:2025zwu} that these theories can be interpreted as having spontaneous symmetry breaking. This is precisely the case of the theory on the bottom right~of Figure \ref{fig: introbrokentheory}, where the partition function indicates that the $U(4)$ global symmetry, expected to emerge on the CB, it is broken to $USp(4)$. This implies the attempt of gauging the $U(4)$ symmetry results in the Higgsing to $USp(4)$ and a carefoul analysis shows that there are no extra degrees of freedom in this vacuum.

Having established a purely field-theoretical strategy we are then able to re-derive known mirror dualities, typically obtained from Hanany-Witten brane setups with orientifolds. One advantege of the strategy is to establish a precise map of the real parameters across mirror dualities, that are typically hard to recover from brane constructions.
The strategy can be also used to generalize the results to theoriess that do not admit a known brane construction, showing that their mirror duals are generically quasi-Lagrangian, namely obtained from the gauging of emergent symmetries of Lagrangian theories, and contain building blocks arising from the circle compactification of theories of class S of type $\mathfrak{su}(2N)$ \cite{Gaiotto:2009we,Benini:2010uu}.

We also use this strategy to derive ``electric'' dualities, namely dualities between pairs of theories sharing the same mirror dual. A first class of examples involves theories whose Higgs branches describe the moduli spaces of $SU(4)$ and $SO(6)$ instantons~\cite{Dey:2013fea,Cremonesi:2014xha}. By virtue of the isomorphism $SU(4)\cong SO(6)$, these Higgs branches are expected to coincide, and our electric dualities promote this geometric matching to genuine IR dualities between the corresponding theories. We also find further electric dualities, still related to the $SU(4)\cong SO(6)$ isomorphism, though not to instanton moduli spaces, which, to the best of our knowledge, have not previously appeared in the literature.

Finally, we also analyze the partition function of the bad $USp(2N)$ SQCD, that is for $F \leq 2N$ flavors. The aim is to leverage on the strategy discussed above in the bad regime to reproduce a result similar in spirit to that obtained in \cite{Giacomelli:2023zkk,Giacomelli:2024laq} for the unitary case, that is a partition function which is equal to a sum over the contribution of good theories. Although a complete solid analysis is not achieved in this work, we initiate this program by studying examples and discussing the results against the prediction of \cite{Assel:2018exy,vandeBult:2007}.

The work is organized as follows. After a review on the notation employed in Section \ref{sec:notation} and on bad unitary theories in Section \ref{sec:brokenbad}, we start by introducing the strategy employed in this paper in Section \ref{sec: uspgood_converter} applied to the good $USp(2N)$ SQCD. In Section \ref{sec: un_antimodule} we apply the strategy to the $U(N)$ SQCD with antyisimmetric tensor. In Section \ref{sec: quiverexamples} we extend the analysis to more complicated examples, such as quiver theories. In Section \ref{sec: balancedcase} we discuss the relation between the strategy proposed and the balanced regime of quiver theories with $USp(2N)$ nodes and/or antisymmetric tensors. In Section \ref{sec: badusp} we discuss the $USp$ SQCD in the bad regime.

\flushbottom
\newpage

\section{Notation}\label{sec:notation}
\begin{figure}[h!]
    \centering
    \includegraphics[width=\linewidth]{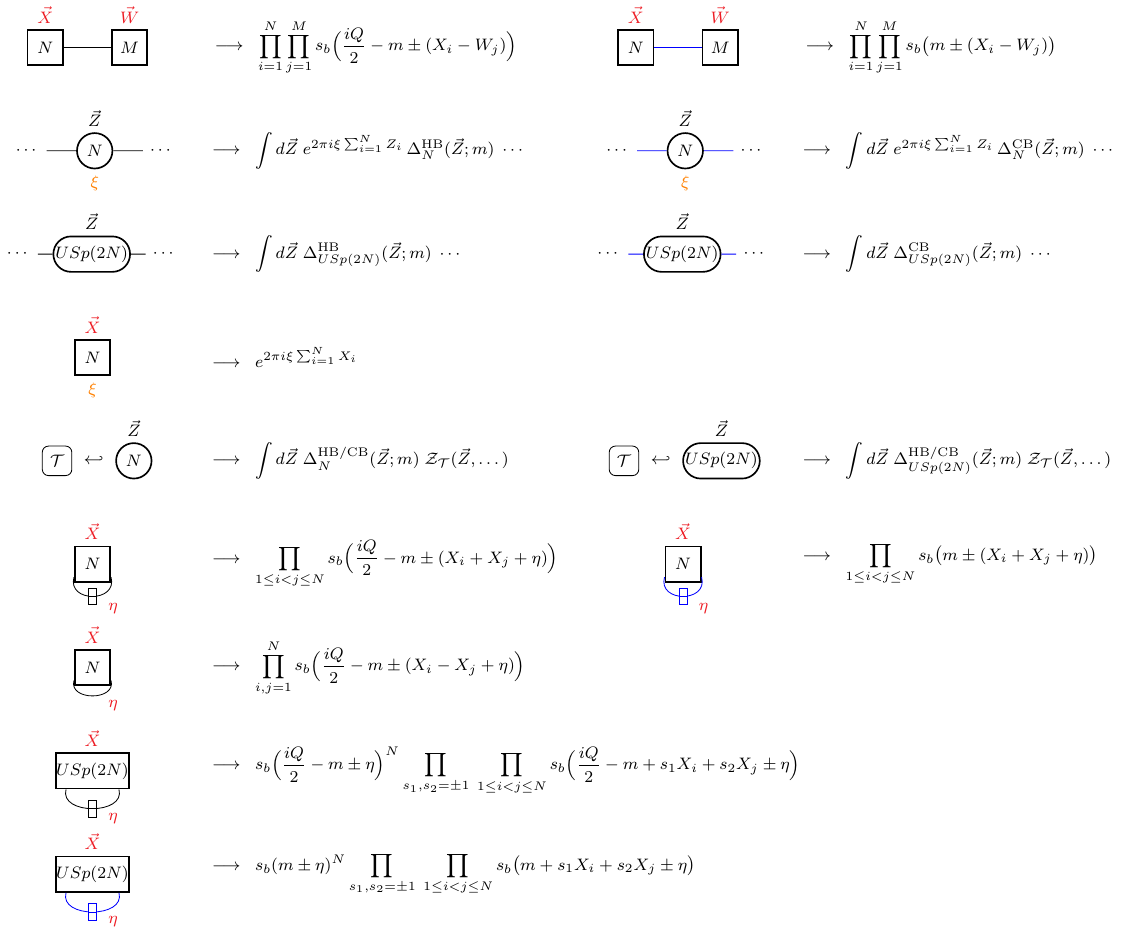}
    \caption{\textbf{Quiver notation conventions.} Mapping between graphical quiver elements and their $S^3_b$ partition function contributions. Unless stated otherwise, the integer inside a circular or square node denotes the rank of a unitary group. Flavour mass parameters are shown in red, and FI parameters (or contact terms for flavour nodes) in orange. Hypermultiplets are drawn in black (electric) or blue (magnetic) depending on their $U(1)_R \times U(1)_A$ charge assignments.
The first row gives bifundamental hypermultiplets, the second and third give $U(N)$ and $USp(2N)$ gaugings, and the fourth shows a flavour contact term. The fifth row introduces the hook arrow, denoting the gauging of a $U(N)$ or $USp(2N)$ global symmetry of a theory $\mathcal{T}$, with measure $\Delta^{\mathrm{HB}}$ or $\Delta^{\mathrm{CB}}$ depending on whether it acts on the Higgs or Coulomb branch. Finally, the remaining rows depict hypermultiplets in the antisymmetric representation (indicated by a Young tableau) for $U(N)$ and in the traceful antisymmetric representation for $USp(2N)$, as well as an electric $U(N)$ adjoint hypermultiplet (an arc without a Young tableau).}
    \label{conventions}
\end{figure}

In this section, we introduce the notation chosen for this paper. We study 3d $\mathcal{N}=4$ theories using the partition function on the squashed sphere \cite{Kapustin:2009kz,Hama:2011ea}, reviewed in Appendix \ref{S3conventions}. Since we study theories with many gauge groups and matter in different representations, we use quivers to encode all the information about the partition function without explicitly writing it for each theory.
The specific rules for extracting the partition function from the quiver are outlined below and summarized in Figure \ref{conventions}, which details the contribution assigned to each building block of the quiver. We also introduce mirror dualities that will be useful in the following sections.

\subsection*{Partition functions from quivers}
We study 3d $\mathcal{N}=4$ theories using the $\mathcal{N}=2^*$ formalism~\cite{Tong:2000ky}. We turn on a real mass $\mathrm{Re}(m)$ for the axial symmetry $U(1)_A$, which is the commutant of the chosen $\mathcal{N}=2$ $R$-symmetry subgroup $U(1)_R$ (with parameter $iQ/2$) in the full $\mathcal{N}=4$ $R$-symmetry group $SU(2)\times SU(2)$. Whenever the theory flows to an $\mathcal{N}=4$ superconformal fixed point, the $U(1)_R$ $R$-symmetry is a subgroup of $SU(2)\times SU(2)$, which commutes with flavour and topological symmetries. Hence, $U(1)_A$ is the only Abelian symmetry that can mix with $U(1)_R$ in the infrared.

To keep track of this mixing, it is useful to package the parameters into the following holomorphic combination:
\begin{equation}
    m = \mathrm{Re}(m) + \frac{iQ}{2}\,r \,,
\end{equation}
where $r$ parametrises the mixing: a field with trial $R$-charge $R_0$ under $U(1)_R$ and charge $q_A$ under $U(1)_A$ acquires the IR $R$-charge $R = R_0 + q_A\,r$. The canonical $\mathcal{N}=4$ assignment, for which hypermultiplets have $R$-charge $1/2$, corresponds to $r=1/2$, namely $m=iQ/4$ at vanishing real axial mass.

3d $\mathcal N=4$ theories enjoy mirror duality. Through mirror duality, the two $SU(2)$ groups in $R$-symmetry group are swapped; therefore, under mirror duality, there is a nontrivial mapping of charges under $U(1)_R$ and $U(1)_A$. 
\\ In particular hypermultiplets in theories on the electric sides (of mirror dualities) are chosen with trial R-charge zero, axial charge 1, with the line representing the hypermultiplet depicted in black. 
Theories on the mirror sides are chosen with chirals with R-charge one, axial charge -1. The lines (representing hypermultiplets) in the quiver are depicted in \textcolor{blue}{blue}. We refer to hypermultiplets with the latter charge assignment as \textit{twisted} hypermultiplets. Our conventions are summarized in Table \ref{tab1007}.
\begin{table}[h]
    \centering
    \begin{tabular}{|c|c|c|}
    \hline
       & $U(1)_R$ & $U(1)_A$ \\
        \hline
       Electric theory & 0 & 1 \\
        \hline
        \textcolor{blue}{Magnetic theory} & 1 & -1 \\
        \hline
    \end{tabular}
    \caption{Charges of hypermultiplets under $R$-symmetry in electric and magnetic theory. Hypers are drawn in black in electric theories in mirror dualities and in \textcolor{blue}{blue} in magnetic theories.}
    \label{tab1007}
\end{table}
\\The corresponding contributions to the partition function of black and \textcolor{blue}{blue} bifundamental hypers are shown in the first line of Figure \ref{conventions}.

We introduce also the notation for gauging global symmetries in theories (across mirror dualities) at the level of the partition function. 
\\Since we are working in the $\mathcal{N}=2^*$ setup we have to be careful in the procedure of gauging. In particular, we have to assign correctly the charges to the adjoint chiral in the $\mathcal{N}=4$ vector multiplet\footnote{In the $\mathcal{N}=2^*$ setup, the adjoint chiral multiplet carries a non-trivial $U(1)_A$ charge and must be kept explicitly in the gauging measure. At the canonical $\mathcal{N}=4$ point $m=iQ/4$, it has $R$-charge $1$ and its contribution to the partition function becomes trivial.} in order to respect the $\mathcal{N}=4$ superpotential. The correct charges that we have to assign depends on the convention chosen for the hypers in the electric and magnetic theory. We can focus on the electric theory, and perform gaugings of its global symmetries.
Remember that the charges of the hyper are the ones reported in Table \ref{tab1007}.
So, we define $\DHB{}$ as the measure of the gauging of a symmetry on the Higgs branch of the electric theory, and $\DCB{}$ as the measure of the gauging of a symmetry on the Coulomb branch.
$\DHB{}$ and $\DCB{}$ are defined in the appendix \ref{S3conventions}.
$\DHB{}$ contains an adjoint chiral with trial R-charge 2, 
and $U(1)_A$ charge $-2$ and $\DCB{}$ contains an adjoint chiral with trial R-charge 0, 
and $U(1)_A$ charge $2$, so that the $\mathcal{N}=4$ superpotential is respected.
Vice versa in the mirror dual theories (with hypers depicted in blue) in order to gauge Higgs or Coulomb branch symmetries we use the
measures given by $\DCB{}$ and $\DHB{}$ respectively.
\\In the second line of Figure \ref{conventions} it is shown how to gauge flavor (Higgs branch) symmetries of two hypers on the electric and on the mirror side and the correct measure to use.
In the Figure we also add an FI parameter $\xi$ for this gauging. The third line of Figure~\ref{conventions} shows the analogous gauging of a $USp(2N)$ symmetry, with the measures $\Delta^{\rm HB}_{USp(2N)}$ and $\Delta^{\rm CB}_{USp(2N)}$ defined in Appendix~\ref{S3conventions}. Since $USp(2N)$ has no $U(1)$ factor, no FI parameter can be introduced in this case.
\\Throughout the paper we write in \textcolor{orange}{orange} FI parameters (or contact terms for flavour nodes) and in \textcolor{red}{red} parameters for flavour symmetries.
For instance, a parameter $\textcolor{orange}{\xi}$ attached to a $U(N)_{\vec X}$ node (see Figure \ref{conventions}) contributes to the partition function a factor
$e^{2\pi i \xi \sum_{j=1}^{N} X_j}$, which is an FI term if the node is gauged and a mixed background CS term if it is a flavour node.

The fifth row of Figure~\ref{conventions} introduces the hook arrow, already used in Figure~\ref{fig: usp4deconf_introex}: a $U(N)$ or $USp(2N)$ gauge node attached to a theory $\mathcal{T}$ via a hook arrow denotes the gauging of a corresponding global symmetry of $\mathcal{T}$. The gauging measure follows the same rules as above: in electric theories, $\Delta^{\mathrm{HB}}$ is used for symmetries acting on the Higgs branch and $\Delta^{\mathrm{CB}}$ for those acting on the Coulomb branch, and vice versa in magnetic theories.

The final elements we introduce that can appear in the quivers we study are the antisymmetric and adjoint hypermultiplets. We draw it with an arc decorated with the Young tableau of the antisymmetric representation, as shown in Figure \ref{conventions}. We report its contribution to the partition function for both unitary and $USp$ groups, distinguishing between electric (black) and magnetic (\textcolor{blue}{blue}) theories, where $\eta$ denotes the mass parameter for the U(1) flavor symmetry rotating this hypermultiplet.
Similarly, we draw a hypermultiplet in the adjoint representation of a unitary group as an arc with no Young tableau, with $\eta$ the mass parameter of the $U(1)$ flavour symmetry rotating it.

With these conventions, together with the dashed-line notation introduced later in this section, quivers encode all the information about the theories, and we can avoid writing down their partition functions.
We will only write partition functions of bad and broken theories which are distributions and contain chirals with non-canonical R-charge assignment and $\delta$ functions.

\subsection*{Useful mirror dualities}
In the following sections we will introduce theories that we label as \textit{converter} and \textit{antisymmetric modules}. 
These theories are derived from the mirror dualities of linear quiver theories 
 $T_{\rho}^{\sigma}[U(N)] \leftrightarrow T^{\rho}_{\sigma}[U(N)]$\footnote{We write $T^{\rho}_{\sigma}[U(N)]$ instead of $T^{\rho}_{\sigma}[SU(N)]$. The difference consists in the fact that we add some contact terms for global symmetries \cite{Closset:2012vp}. We write explicitly everytime what contact terms we add. These contact terms disappear once we impose the $SU(N)$ conditions for parameters of global symmetries and they play a crucial role when gauging the global symmetry as a unitary group rather than a special unitary one}\cite{Gaiotto:2008ak}, with $\rho$ and $\sigma$ partitions of $N$.

We focus on mirror pairs where $\sigma$ is trivial and $\rho$ is either $[1^N]$ for $U(N)$, $[2^N]$ for $U(2N)$, or $[2^N,1]$ for $U(2N+1)$. Because $\sigma$ is trivial, we omit it from the notation and simply write $T_{\rho}[U(N)]$ or $T^{\rho}[U(N)]$; when $\rho$ is also trivial, we denote the theory simply as $T[U(N)]$.

We label the partition function of $T_{\rho}[U(N)]$ as $\PFS{\rho}(\vec{X},\vec{Y},m)$, where the first argument $\vec{X}$ is for parameters of Higgs branch symmetry, while the second one $\vec{Y}$ is for parameters of Coulomb branch symmetry.
By convention, we treat $T_{\rho}[U(N)]$ as electric theories in the mirror duality. Because they feature black hypermultiplets, their partition functions require the measure $\DCB{}$ to gauge a CB symmetry and $\DHB{}$ to gauge an HB symmetry.

Correspondingly, we denote the partition function of the magnetic dual $T^{\rho}[U(N)]$ by $\PFS{}^{\rho}(\vec{Y},\vec{X},iQ/2-m)$\footnote{Note that $\PFS{}^{\rho}(\vec{Y},\vec{X},m)$ represents the partition function defined with standard (black) hypermultiplets. Evaluating it at $iQ/2-m$ effectively maps these into twisted (\textcolor{blue}{blue}) hypermultiplets and exchanges the integration measures $\DHB{}$ and $\DCB{}$, thereby yielding the partition function of the magnetic theory.}(where $\vec{X}$ and $\vec{Y}$ parametrise symmetries, which now act on the Coulomb and Higgs branch, respectively). These theories feature blue hypermultiplets; thus, the gauging of a CB symmetry requires the measure $\DHB{}$, while an HB symmetry requires $\DCB{}$.

Under mirror duality these partition functions are related in the following way:
\begin{equation}
    \PFS{\rho}(\vec{X},\vec{Y},m)=\PFS{}^{\rho}(\vec{Y},\vec{X},iQ/2-m)
\end{equation}
This is because across mirror duality axial symmetry and the trial r-charge are related in a non trivial way.\footnote{Note that if we shift $m\to m+\frac{iQ}{4}$ (so hypers with trial r-charge $1/2$) in our choice of charges, the condition under mirror symmetry simply becomes the flip of the sign of the axial parameter $m$}

\begin{figure}[]
    \centering
       \includegraphics[width=0.9\linewidth]{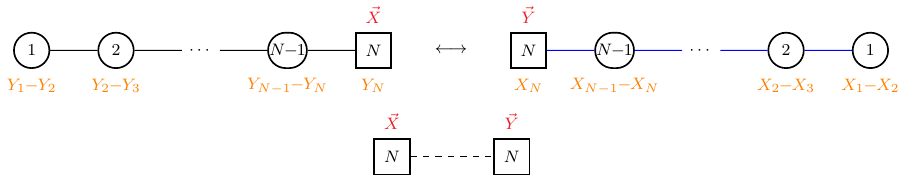}
    \caption{The self mirror duality of $T[U(N)]$ and the compact notation for the associated IR SCFT.}
    \label{tun}
\end{figure}

If we consider the partition $\rho=[1^N]$, we obtain the $T[U(N)]$ theory, which is self-dual under mirror symmetry. The mirror pair is depicted in the first line of Figure \ref{tun}.
At the level of the $S^3_b$ partition function, the self-mirror duality is encoded in the following nontrivial identity:
\begin{equation}
    \PFS{[1^N]}(\vec{X},\vec{Y}, m)=\PFS{}^{[1^N]}(\vec{Y},\vec{X},iQ/2-m)\,.
\end{equation}
The $T[U(N)]$ theories we consider differ from the standard $T[SU(N)]$ theory \cite{Gaiotto:2008ak} by the introduction of specific BF couplings. For the electric theory, we add the contact term $e^{2\pi i Y_N \sum_{i=1}^N X_i}$, while for the magnetic dual $e^{2\pi i X_N \sum_{i=1}^N Y_i}$, as it can be seen in Figure \ref{tun}. These BF couplings extend the global symmetries of the theories to unitary groups and trivially vanish when the $SU(N)$ on-shell conditions for the parameters are imposed,  namely $\sum_{i=1}^NX_i=\sum_{i=1}^NY_i=0$. As a result, both UV quivers flow in the IR to an SCFT with global symmetry $U(N)_{\vec X} \times U(N)_{\vec Y }$ (which reduces to $SU(N)_{\vec X} \times SU(N)_{\vec Y }$ upon imposing the on-shell condition for the parameters $\vec X$ and $\vec Y$).\footnote{Throughout this paper we only keep track of the global symmetry algebras, without specifying the global form of the corresponding groups. The global structure plays no role in the analysis carried out in this work.} We represent this SCFT using a compact notation given by a dashed line connecting two sets of blocks denoting these IR global symmetries, as denoted in the second line of Figure \ref{tun}.\footnote{The SCFT represented by this compact notation is the IR fixed point of either the electric quiver (with hypermultiplets of trial $R$-charge $0$ and axial charge $1$) or its mirror (with hypermultiplets of trial $R$-charge $1$ and axial charge $-1$, drawn in blue). Because the $R$-symmetry mixes with $U(1)_A$ in the IR, the moment maps of the global symmetries acquire their canonical $R$-charges in both descriptions. However, since we treat these blocks as generalized bifundamentals and gauge their global symmetries, it is convenient to keep track of the original UV charge assignments. At the level of the partition function, this dictates whether a given symmetry should be gauged using the $\DHB{}$ or $\DCB{}$ measure.}

\begin{figure}[H]
    \centering
       \includegraphics[width=0.9\linewidth]{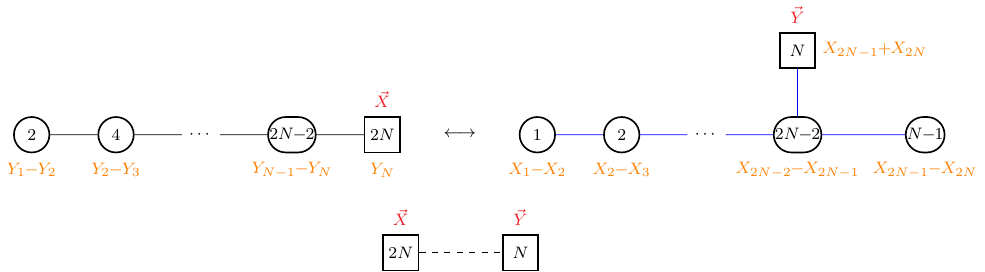}
    \caption{The $T_{[2^N]}[U(2N)]\leftrightarrow T^{[2^N]}[U(2N)]$ mirror pair and the compact notation for the associated IR SCFT.
    Notice that with this conventions $U(2N)$  is gauged with the HB measure $\DHB{}$ while $U(N)$ is gauged with the CB measure $\DCB{}$.}
    \label{2toN}
\end{figure}

Since it will be useful in next sections we also report the mirror pair corresponding to the $\rho=[2^N]$ partition, depicted in the first line of Figure \ref{2toN}.
The mirror duality between the electric theory $T_{[2^N]}[U(2N)]$ and the magnetic theory $T^{[2^N]}[U(2N)]$ reads:
\begin{equation}
    \PFS{[2^N]}(\vec{X},\vec{Y}, m)=\PFS{}^{[2^N]}(\vec{Y},\vec{X},iQ/2-m)\,.
\end{equation}

The $T_{[2^N]}[U(2N)]$ theory and its dual are related to the standard $SU(2N)$ versions by BF couplings that effectively extend the $SU(2N) \times SU(N)$ global symmetry to $U(2N)\times U(N)$. As it can be seen in Figure \ref{2toN}, we add the contact term $e^{2\pi i Y_N\sum_{i=1}^{2N} X_i}$ for the electric theory and $e^{2\pi i (X_{2N-1}+X_{2N})\sum_{i=1}^{N} Y_i}$ for the magnetic theory. 

These quivers flow in the IR to an SCFT with global symmetry $U(2N)\times U(N)$ (which on-shell becomes $SU(2N)\times SU(N)$). In our compact notation, this is denoted by a dashed line connecting two square blocks, reported in the second line of Figure \ref{2toN}. In the first UV completion (the electric theory), the $U(2N)$ symmetry is manifest and acts on the HB, while the $U(N)$ symmetry emerges in the IR and acts on the CB. In the second UV completion (the magnetic theory), the situation is reversed: the $U(N)$ symmetry is manifest and acts on the HB, while the $U(2N)$ symmetry enhances in the IR and acts on the CB. Therefore, by convention, we consider the gauging of the $U(2N)$ symmetry using the HB measure $\DHB{}$, and the gauging of the $U(N)$ symmetry using the CB measure $\DCB{}$.

Note that this theory is valid for $N\geq 1$. While for $N>1$ the $T_{[2^N]}[U(2N)]$ theory is interacting, for $N=1$ the theory simply consists of a BF coupling:
\begin{equation}\label{PFN=1case}
    \PFS{[2]}(\vec{X},\vec{Y}, m)=e^{2\pi i Y_1(X_1+X_2)}\,.
\end{equation}

\begin{figure}[H]
    \centering
    \includegraphics[width=0.9\linewidth]{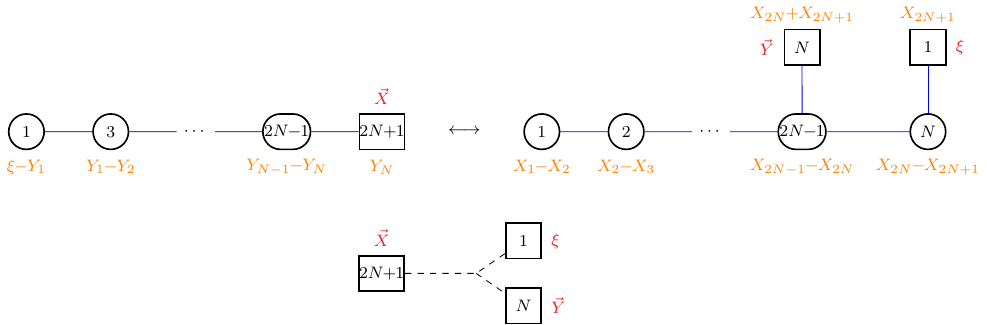}
    \caption{The $T_{[2^N,1]}[U(2N+1)]\leftrightarrow T^{[2^N,1]}[U(2N+1)]$ mirror pair and the compact notation for the associated IR SCFT. Notice that, with these conventions, $U(2N+1)$ is gauged with the HB measure $\DHB{}$, while $U(N)\times U(1)$ is gauged with the CB measure $\DCB{}$.}
    \label{2toN1}
\end{figure}

Finally, we will need the mirror pair corresponding to the $\rho=[2^N,1]$ partition, depicted in Figure \ref{2toN1}.

The mirror duality between the electric theory $T_{[2^N,1]}[U(2N+1)]$ and the magnetic theory $T^{[2^N,1]}[U(2N+1)]$ reads:
\begin{equation}
    \PFS{[2^N,1]}(\vec{X},(\vec{Y},\xi),m)=\PFS{}^{[2^N,1]}((\vec{Y},\xi),\vec{X},iQ/2-m)\,.
\end{equation}

As with the previous cases, these partition functions include specific contact terms extending the symmetries to unitary groups. For the electric theory on the left of Figure \ref{2toN1}, the added contact term is $e^{2\pi i Y_N\sum_{i=1}^{2N+1} X_i}$. For the magnetic theory on the right, the added contact term is $e^{2\pi i \sum_{i=1}^N Y_i(X_{2N}+X_{2N+1})}e^{2\pi i \xi X_{2N+1}}$.

Consequently, both UV descriptions flow to an SCFT whose off-shell global symmetries are $U(2N+1)\times U(N)\times U(1)$. This fixed point is represented by the compact notation shown in the second line of Figure \ref{2toN1}. In the first UV completion (the electric theory), the $U(2N+1)$ symmetry is manifest and acts on the HB, while the $U(N)\times U(1)$ symmetry emerges in the IR and acts on the CB. In the second UV completion (the magnetic theory), the situation is reversed: the $U(N)\times U(1)$ symmetry is manifest and acts on the HB, while the $U(2N+1)$ symmetry enhances in the IR and acts on the CB. Therefore, by convention, we consider the gauging of the $U(2N+1)$ symmetry using the HB measure $\DHB{}$, and the gauging of the $U(N)\times U(1)$ symmetry using the CB measure $\DCB{}$.

\section{Review of 3d bad and broken theories}
\label{sec:brokenbad}    

Here we review the main features of three-dimensional $\mathcal{N}=4$ bad theories that are relevant to our analysis, following \cite{Giacomelli:2023zkk,Giacomelli:2024laq,Comi:2025zwu}. We review the partition function of $U(N)$ bad theories and the electric algorithm, since these are tools that have a central role in this paper. We also review an important class of bad theories, that goes under the name of \textit{broken}.
\subsection*{Bad 3d $\cN=4$ $U(N)$ SQCD}
\label{subsec:badSQCD}

Three-dimensional $\cN=4$ gauge theories are classified according to their infrared (IR) behaviour \cite{Gaiotto:2008ak}, and in particular according to whether the $R$-symmetry algebra visible in the ultraviolet (UV) can be identified with that of the IR fixed point. The identification fails whenever a chiral primary operator has scaling dimension below the unitarity bound $\Delta \geq \tfrac{1}{2}$. Operators built out of hypermultiplets always respect the bound, saturating it only for a free hypermultiplet, while monopole operators can drop below it for suitable choices of gauge group and matter content. One is then led to a three-fold classification \cite{Gaiotto:2008ak}: a theory is {\it good} if it flows to an SCFT whose $R$-symmetry coincides with the UV one; \textit{ugly} if some monopole exactly saturates the bound, in which case the IR consists of an SCFT with the UV $R$-symmetry plus a decoupled free sector; and \textit{bad} if at least one monopole, with dimension computed in the standard way using the UV $R$-symmetry, violates the bound. The decoupling of such operators makes the IR dynamics of bad theories considerably more subtle.

As argued in \cite{Giacomelli:2023zkk}, the partition function of a bad theory should be regarded as a distribution rather than an ordinary function: it decomposes into a sum of \textit{frames}, each consisting of the partition function of an interacting SCFT, together with singlets accounting for the free sector, and multiplied by a Dirac delta imposing a constraint on the FI parameters (and in general parameters for axial and 
R-symmetry). In addition, a single special frame without any Dirac delta may be present.

To be concrete, $U(N)$ SQCD is good for $F\geq 2N$, and in the bad/ugly window $N \leq F \leq 2N-1$ its partition function takes the schematic form \cite{Giacomelli:2023zkk}:
\begin{equation}
    \includegraphics[width=.9\textwidth]{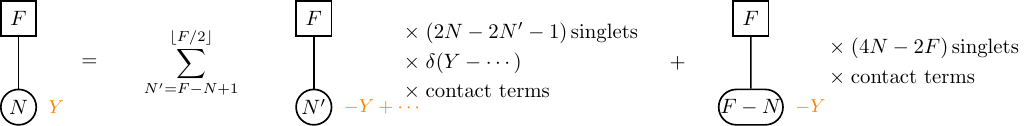} \nn
\end{equation}
At $F=2N-1$, i.e.\ in the ugly case, no frame carries a delta, and the partition function coincides exactly with that of a good $U(N-1)$ SQCD plus one free hypermultiplet \cite{Gaiotto:2008ak,Kapustin:2010mh}. When $F \leq N-1$ the bad SQCD is referred to as \textit{evil}, with schematic partition function:
\begin{equation}
    \includegraphics[]{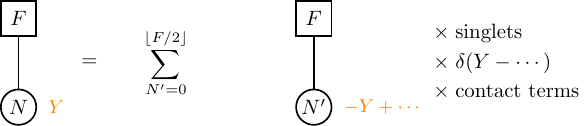} \nn
\end{equation}
where now every single frame is accompanied by a delta function.

Each Dirac delta freezes the FI parameters to a combination of axial and R-symmetry parameters 
(encoded generically in the ``$\cdots$" in formula), which was interpreted in \cite{Giacomelli:2023zkk} as a monopole operator of the original bad SQCD developing a VEV, pushing the theory into a vacuum whose effective IR description is a good $U(N')$ SQCD\footnote{For an operator to acquire a VEV, the linear combination of flavour, FI, axial, and $R$-symmetry parameters to which it couples, weighted by its respective charges, must vanish. At the level of the partition function, this constraint on the parameters is precisely what gives rise to a $\delta$-function.}; since the vacuum is selected by a monopole VEV, the topological symmetry is spontaneously broken there. Every frame moreover carries $(2N-2N'-1)$ chiral singlets, understood as UV monopoles becoming free in the IR: regarding the delta itself as a chiral multiplet of vanishing $R$-charge, these recombine into $N-N'$ free twisted hypermultiplets with the canonical IR $R$-charge, thanks to the mixing of the UV $R$-symmetry with an emergent global symmetry acting on the chirals. Finally, each frame features a contact term in the form of a BF coupling between the topological and the flavour symmetry.

In the range $N \leq F \leq 2N-1$ there always exists a distinguished delta-free frame, given by the good $U(F-N)$ SQCD with $F$ flavours, which is therefore not associated with any monopole VEV; this is precisely the frame identified in \cite{Kim:2012uz,Yaakov:2013fza}. Note that if we turn on a generic FI parameter this is the only frame that survives. This is because $\delta$ function conditions are not respected and set all the other frames to zero.
For $F<N$ no such frame exists, and all frames are reached through monopole VEVs. These statements agree with the analysis of the full quantum moduli space of bad $U(N)$ SQCD carried out in \cite{Assel:2017jgo} with the tools of \cite{Bullimore:2015lsa}.

Let us now state this result explicitly at the level of the $S^3_b$ partition function. Here $Z^{\rm SQCD}_{U(N,F)}(\vec X,Y_1-Y_2;m)$ denotes the partition function of $U(N)$ SQCD with $F$ flavours, with flavour parameters $\vec X$ and FI parameter $Y_1-Y_2$. For $N\le F\leq 2N-1$ we find:
\begin{equation}\label{eq:bad_sqcd}
    \begin{split}
        &\CZ_{{\rm SQCD}_U(N,N\leq F<2N)}\left(\vec X,Y_1-Y_2;m\right) \times e^{-\pi i(Y_1-Y_2)\sum_{i=1}^F X_i} = \\
        &\; = \sum_{n=0}^{\left\lfloor\frac{F}{2}\right\rfloor-(F-N)-1} \sum_{\substack{\beta=1 \text{ if } n-\epsilon=0, \\ \beta=\pm1 \text{ otherwise}}} \Bigg[ \delta\Big( Y_1-Y_2+\beta(n-\epsilon)(iQ-2m) \Big) \;\times \\
        &\qquad \times\; e^{-\pi i(W_2-W_1)\sum_{j=1}^F X_j} \; \frac{\prod_{j=1}^{N-F+\left\lfloor\frac{F}{2}\right\rfloor-1-n} s_b\left(\frac{iQ}{2}+j(iQ-2m)\right)}{\prod_{j=0}^{N-F+\left\lfloor\frac{F}{2}\right\rfloor-1-n} s_b\left(\frac{iQ}{2}-(j-(2N-F-1))(iQ-2m)\right)} \\
        &\qquad \times\; \prod_{j=1}^{N-\left\lfloor\frac{F}{2}\right\rfloor+n} s_b\left(\frac{iQ}{2}-\left(j-N+\frac{F}{2}\right)(iQ-2m)\pm(W_1-W_2)\right) \\
        &\qquad \times\; \left.\CZ_{{\rm SQCD}_U\left(\left\lfloor\frac{F}{2}\right\rfloor-n,F\right)} \left(\vec X,W_2-W_1;m\right) \right\vert_{W_{1,2}=Y_{1,2}\mp\frac12\beta\left(N-F+\left\lfloor\frac{F}{2}\right\rfloor-n\right)(iQ-2m)} \Bigg] \\
        &\quad\; +\; e^{-\pi i(Y_2-Y_1)\sum_{j=1}^F X_j} \prod_{j=1}^{2N-F} s_b\left(\frac{iQ}{2}-\left(j-N+\frac{F}{2}\right)(iQ-2m)\pm(Y_1-Y_2)\right) \\
        &\qquad \times\; \CZ_{{\rm SQCD}_U\left(F-N,F\right)} \left(\vec X,Y_2-Y_1;m\right) ~,
    \end{split}
\end{equation}
with:
\begin{equation}\label{eq:epsilon_exp}
    \epsilon = 
    \begin{cases}
        \quad0 & F \text{ even}, \\
        -\frac12 & F \text{ odd}.
    \end{cases}
\end{equation}

As anticipated, the delta functions lock the FI parameters onto specific multiples of $(iQ-2m)$. 

The identity of the monopole acquiring a VEV can be extracted directly from the argument of the corresponding $\delta$-function, read as a linear polynomial in the mass and FI parameters of the various symmetries with the associated charges as coefficients. \eqref{eq:bad_sqcd} then shows that the condensing operators are fundamental monopoles with various amounts of dressing.

We also stress that, within each frame, the singlet contribution must be simplified using the delta constraints in order to reproduce the expected number of chirals, and that the contact term encoding the BF couplings is visible as an exponential prefactor.

In the evil regime $F<N$ we obtain instead:
\begin{equation}\label{eq:evil_sqcd}
    \begin{split}
        &\CZ_{{\rm SQCD}_U(N,F<N)}\left(\vec X,Y_1-Y_2;m\right) \times e^{-\pi i(Y_1-Y_2)\sum_{i=1}^F X_i} = \\
        &\; = \sum_{n=0}^{\left\lfloor\frac{F}{2}\right\rfloor} \sum_{\substack{\beta=1 \text{ if } n-\epsilon=0, \\ \beta=\pm1 \text{ otherwise}}} \Bigg[ \delta\Big( Y_1-Y_2+\beta(n-\epsilon)(iQ-2m) \Big) \;\times \\
        &\qquad \times\; e^{-\pi i(W_2-W_1)\sum_{j=1}^F X_j} \; \frac{\prod_{j=1}^{N-F+\left\lfloor\frac{F}{2}\right\rfloor-1-n} s_b\left(\frac{iQ}{2}+j(iQ-2m)\right)}{\prod_{j=0}^{N-F+\left\lfloor\frac{F}{2}\right\rfloor-1-n} s_b\left(\frac{iQ}{2}-(j-(2N-F-1))(iQ-2m)\right)} \\
        &\qquad \times\; \prod_{j=1}^{N-\left\lfloor\frac{F}{2}\right\rfloor+n} s_b\left(\frac{iQ}{2}-\left(j-N+\frac{F}{2}\right)(iQ-2m)\pm(W_1-W_2)\right) \\
        &\qquad \times\; \left.\CZ_{{\rm SQCD}_U\left(\left\lfloor\frac{F}{2}\right\rfloor-n,F\right)} \left(\vec X,W_2-W_1;m\right) \right\vert_{W_{1,2}=Y_{1,2}\mp\frac12\beta\left(N-F+\left\lfloor\frac{F}{2}\right\rfloor-n\right)(iQ-2m)} \Bigg] ~,
    \end{split}
\end{equation}
where $\epsilon$ is again given by \eqref{eq:epsilon_exp} and, consistently with the general discussion, every frame necessarily involves a Dirac delta.

Although phrased here in terms of the $S^3_b$ partition function, analogous statements are naturally expected for the superconformal index (with periodic delta functions) and for partition functions on other 3-manifolds admitting localisation. More broadly, we expect this distributional structure to extend to the full path integral of a bad theory.

\subsection*{Bad quivers and the electric algorithm} \label{subsec: elec_algorithm}
\label{subsec:electric_algo}

The previous analysis extends naturally to arbitrary 3d $\cN=4$ unitary quiver gauge theories with bifundamental matter. A quiver may be bad because it has one or more underbalanced gauge nodes; quivers that are bad without containing any individually bad node also exist, and have been recently studied in \cite{Comi:2026lcj}, but here we restrict to the former situation. One then expects bad quivers to behave much like the SQCD, with $S^3_b$ partition functions organising into a sum over frames, each a good theory multiplied by a Dirac delta (together with a free sector), possibly supplemented by a lowest-rank delta-free frame. The classification thus extends to quivers directly at the level of the partition function: a quiver is \textit{ugly} if its partition function factorises into that of a good theory times a free sector, \textit{bad} if more than one frame appears, and \textit{evil} if every frame carries at least one Dirac delta.

\begin{figure}[h!]
    \centering
    \includegraphics[width=\linewidth]{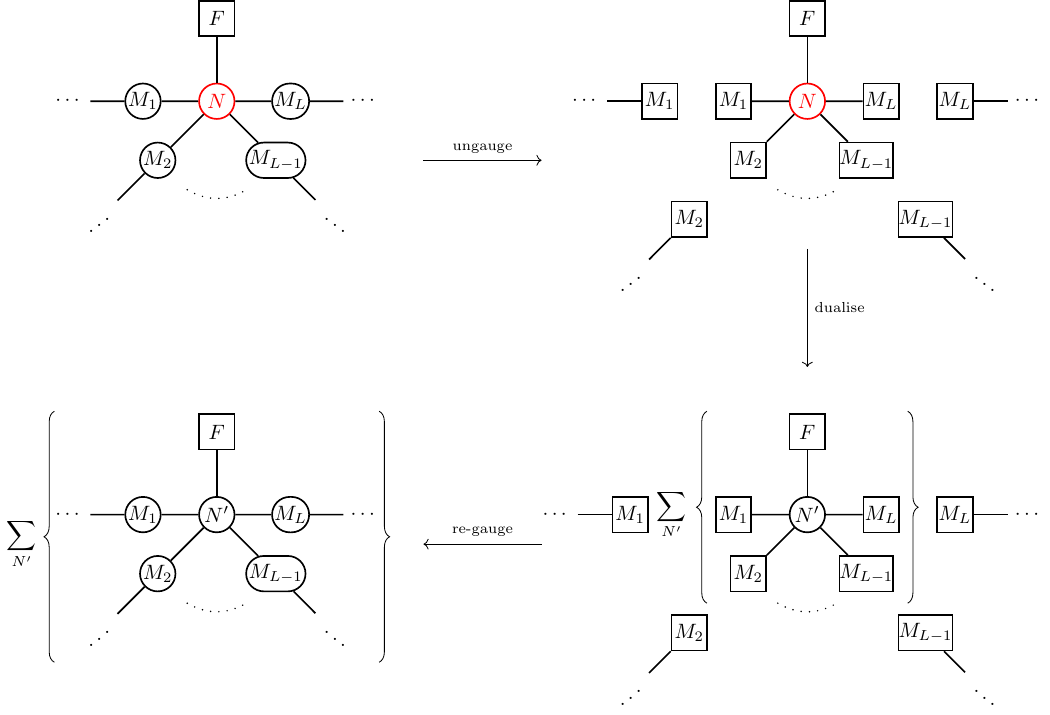}
    \caption{Schematic depiction of steps 1 through 4 of the electric algorithm. A local bad SQCD is first isolated by ungauging the neighbouring nodes (here we take $\sum_{j=1}^L M_j+F<2N-1$ so that the $U(N)$ node is bad); it is then dualised via \eqref{eq:bad_sqcd} or \eqref{eq:evil_sqcd}, and finally re-gauged. As the replacement $N\rightarrow  N'$ lowers the gauge rank, neighbouring nodes may in turn become bad: badness generically propagates, and the four steps must be iterated as in step 5 until no frame contains a bad node.}
    \label{fig: elec_algorithm}
\end{figure}

A systematic procedure to obtain such a decomposition, the \textit{electric (dualisation) algorithm}, was put forward in \cite{Giacomelli:2024laq} and applies to unitary quivers with bifundamental matter and arbitrary topology \cite{Comi:2025zwu,Comi:2026lcj}. It proceeds as follows:
\begin{enumerate}
    \item Pick any bad gauge node of the initial quiver; no particular choice is preferred.
    \item Un-gauge its neighbours, {\it i.e.}, freeze the gauge interactions connecting it to the nodes attached via bifundamental hypermultiplets, thereby isolating a local bad SQCD.
    \item Apply \eqref{eq:bad_sqcd} or \eqref{eq:evil_sqcd}, as relevant, to {\it dualise} this bad SQCD into a sum of frames.
    \item Glue each frame back by restoring the gauge interactions frozen at step 2, obtaining a sum of frames in which the node selected at step 1 has been traded for a good one.
    \item For each resulting frame, identify a remaining bad node and iterate steps 2 to 4, until no frame contains a bad node.\footnote{The algorithm may also yield spurious ``unphysical'' frames, which must be discarded. A frame is physically valid only if two consistency conditions are met: 1) its $\delta$-function constraints admit a solution for generic values of $m$ and $Q$; 2) its singlets remain regular once these constraints are imposed (i.e.\ no $s_b(iQ/2)$ factor appears in the partition function).}
\end{enumerate}
Steps 1 to 4 are depicted schematically in Figure \ref{fig: elec_algorithm}.
Starting from the $S^3_b$ partition function of the initial quiver, the algorithm combined with \eqref{eq:bad_sqcd} and \eqref{eq:evil_sqcd} provides an exact partition function identity, in which all the relevant physical data---delta functions, charges of the free chirals, and possible BF couplings---appear explicitly. Mathematica codes to study bad quivers are provided as ancillary files in \cite{Giacomelli:2024laq,Comi:2025zwu}.
\subsection*{Broken theories}
\label{subsec:broken}

Among bad theories, a subclass was recently identified in \cite{Comi:2025zwu} and named \textit{broken theories}. These are bad theories whose $S^3_b$ partition function consists of frames that are all \emph{identical} up to a global symmetry transformation: every frame has the same good theory (possibly free), the same set of Dirac delta constraints, and the same collection of chiral singlets, the different frames being related to one another simply by global symmetry transformations reshuffling the real parameters. An immediate consequence of this definition is that a broken theory is necessarily evil: the presence of a delta-free frame would single it out from the others, in contradiction with the requirement that all frames are equivalent.

The physics behind broken theories is the following. As discussed in Subsection \ref{subsec:badSQCD}, each frame of an evil theory is associated with a set of monopole operators acquiring a VEV, which freezes the FI parameters and partially breaks the topological symmetry. In a generic evil theory the sets of monopoles triggering the various frames are inequivalent operators: in the evil SQCD of \eqref{eq:evil_sqcd}, for example, different frames arise from VEV of the monopole with elementary fluxes with different amounts of dressing. In a broken theory, instead, the sets of monopole operators acquiring a VEV in the different frames are all related to one another by global symmetry transformations: the various frames simply correspond to different, but physically equivalent, choices of which monopoles takes VEV. A broken theory therefore possesses a single vacuum, modulo global symmetry transformations, in which the symmetry is spontaneously broken The multiplicity of frames simply counts the equivalent, symmetry-related ways in which the condensing monopoles can acquire their VEV, and is typically captured by a ratio of orders of Weyl groups of the UV and residual global symmetries.

This ``single vacuum'' structure endows broken theories with a property that distinguishes them from generic bad theories: upon gauging (part of) the spontaneously broken global symmetry, the monopole VEV Higgses the newly introduced gauge symmetry, and the resulting theory flows to a \emph{good} theory in the IR. A generic bad theory, with the different frames in the partition function (that corresponds to inequivalent vacua of the theory), does not enjoy this feature. In other words, broken theories are ``bad in isolation but good in company'': although distributional on their own, they produce good theories once we appropriately gauge their global symmetries.

\begin{figure}
    \centering
    \includegraphics[width=0.85\linewidth]{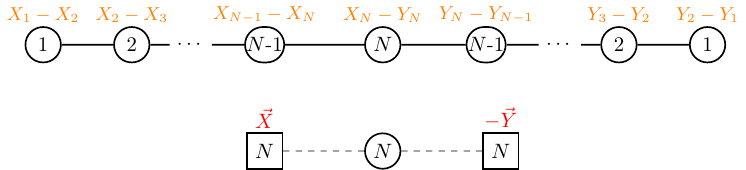}
    \caption{Diagonal gauging of flavour symmetries of two $T[U(N)]$ theories and the corresponding SCFT notation.}
    \label{fig:placeholder07071}
\end{figure}

An example is the quiver obtained by gauging a diagonal combination of the flavour symmetries of two $T[U(N)]$ tails. The theory is reported in Figure \ref{fig:placeholder07071}.
\\The central $U(N)$ node is underbalanced, the application of the electric algorithm produces $N!$ identical frames, related by the Weyl group of the broken symmetry, which repackage into the Identity wall identifying the Cartans of the two $U(N)$ Coulomb branch symmetries. The partition function of the theory is given by \cite{Bottini:2021vms}:
\begin{equation}\label{eq:tsun_delta2}
    \quad 
    \int {\rm d}\vec{U}_{N} \;\D^{\rm HB}_{N}(\vec{U};m)  \PFS{[1^N]}(\vec{U},\vec{X};m) \PFS{[1^N]}(\vec{U},-\vec{Y};m) = \sum_{\sigma \in S_N} \frac{ \prod_{j=1}^N \d( X_j - Y_{\sigma(j)} )}{\D^{\rm CB}_N(\vec{X};m)} ~.
\end{equation}
The structure of a broken theory is clear from this example since we see that the frames are equal and are rotated by the Weyl group of the broken symmetry.

Broken theories were originally introduced and studied in \cite{Comi:2025zwu} in the context of class $\cS$: there it was conjectured that the star-shaped quivers arising as 3d mirrors of pathological (bad) 4d configurations are always broken, and this property was used to determine the matter content and gauge groups of weakly-coupled channel decompositions of class $\cS$ theories. A different class of broken theories arise also in the study of 3d magnetic quivers of 5d SCFTs \cite{Garavaglia:2026kcc,Garavaglia:2026qgw}.

In the present paper we find yet another class of broken theories, that allows us to derive, purely within field theory, mirror dualities previously obtained from brane setups with orientifold planes.

\section{$USp(2N)$ SQCD and the converter module} \label{sec: uspgood_converter}

In this section we introduce the strategy to derive the mirror dual of theories with $USp(2N)$ gauge group, starting from mirror dualities for theories with unitary gauge group. For the moment, we focus only on the case of $F > 2N+1$ flavors, while we comment the balanced case $F=2N+1$ in Section \ref{sec: balancedcase}. We also discuss features of the bad regime $F < 2N+1$ in Section \ref{sec: badusp}.

\subsection{The mirror of the  good $USp(2N)$ SQCD}

\begin{figure}[]
    \centering
    \includegraphics[width=\linewidth]{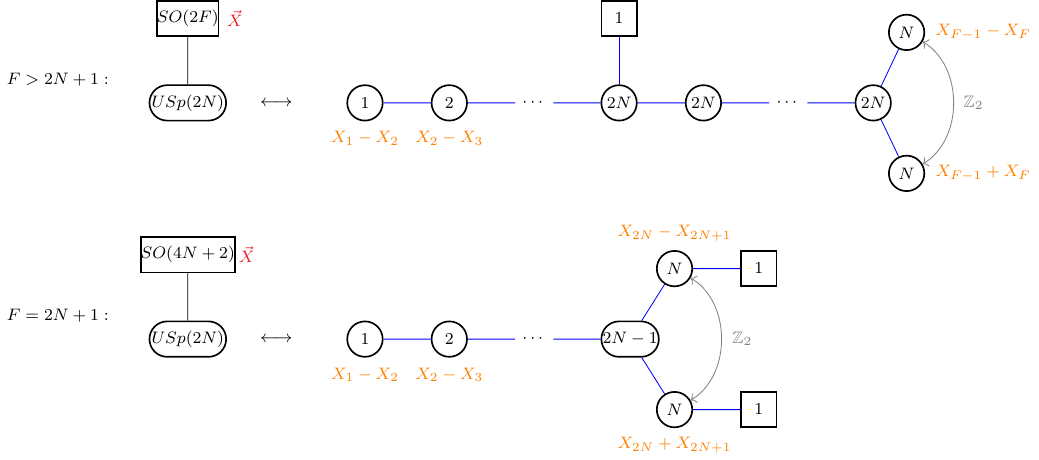}
    \caption{Mirror duality of the $USp(2N)$ SQCD with $F \geq 2N+1$ flavors. Notice that the mirror dual is qualitatively different if $F=2N+1$. In the figure we label in red the real mass parameters of the associated flavor symmetry and, in orange, the FI paramters of the associated gauge group. These parameters are given to explicit how they map across the duality. We distinguish in black/blue standard/twisted hypermultiplets (refer to Section \ref{sec:notation}).
    The gray arrow indicates the two nodes swapped by the action of the $\mathbb{Z}_2$ parity symmetry in the mirror theory.}
    \label{fig: uspgood_mirror}
\end{figure}

The mirror dual of the $USp(2N)$ SQCD with $F>2N+1$ fundamental hypermultiplets can be derived from Type IIB brane setups with orientifold five-planes \cite{Kapustin_1998,Hanany:1999sj,deBoer:1996ck,deBoer:1996mp}\footnote{A second strategy to derive the mirror dual of $USp(2N)$ theories is to consider Type IIB brane setups with orientifold three-planes \cite{Feng:2000eq}. This construction provides a different mirror dual which has ortho-symplectic gauge groups. We will not consider this alternative duality.}. 
The mirror duality is given in the first row in Figure \ref{fig: uspgood_mirror}.
Note that there is no topological symmetry in the $USp(2N)$ SQCD and, analogously, there is no flavor symmetry in the mirror dual. 
The flavor symmetry of the $USp(2N)$ SQCD is always given by $SO(2F) \rtimes  \mathbb{Z}_2 = O(2F)$.
On the electric side the $\mathbb{Z}_2$ parity symmetry flips the sign of one half-hyper, or in other words, it flips the Pfaffian. Monopoles are also charged under the $\mathbb{Z}_2$ parity symmetry, which acts by flipping the sign of monopoles with odd magnetic flux. 
On the mirror side the $\mathbb{Z}_2$  symmetry manifest itself as the graphical symmetry of the quiver under reflection w.r.t.~the horizontal axis, or in other words, it acts by exchanging the topological symmetries of the two $U(N)$ gauge nodes in the bifurcation, which can be thought as the sign flip $X_{F} \to -X_{F}$.\footnote{Notice that when the quiver is interpreted as being Dynkin-shaped, the $\mathbb{Z}_2$ symmetry acts as the outer-automorphism of the $\mathfrak{so}(2F)$ algebra.}

The $USp(2N)$ with $F=2N+1$ flavours is said to be balanced, in the language of \cite{Gaiotto:2008ak}, and in this case there is an emergent $U(1)$ topological symmetry. The mirror duality for this case is given in the second row of Figure \ref{fig: uspgood_mirror}.
Correspondingly, the unitary mirror has a qualitative different shape, w.r.t.~the generic mirror in the first row of Figure \ref{fig: uspgood_mirror}, most importantly it exhibits a $U(1)$ global symmetry. Notice that in the $USp(2N)$ SQCD this $U(1)$ global symmetry is not visible in the UV and, as such, there is no real parameter associated to this symmetry. For this reason, the duality between the two UV quivers in the second line of Figure \ref{fig: uspgood_mirror} should be intended at zero value of this real parameter.

In the next section we will provide  an alternative derivation of these dualities without relying on string-theoretic input, thereby placing them on a fully field-theoretic footing.
In particular this works build on the result of \cite{Comi:2022aqo,Hwang:2021ulb,Giacomelli:2023zkk,Giacomelli:2024laq} and all of the result obtained in these papers assume only Aharony duality \cite{Aharony:1997gp}. So we show that all the dualities introduced in this section and the dualities of next sections are consequence of Aharony duality.
\\We will focus only on the overbalanced case $F > 2N+1$, while we postpone the discussion of the balanced cases to Section \ref{sec: balancedcase}.

\subsection{CB gauging, broken theories and the converter module}

We now describe how the mirror dualities in Figure \ref{fig: uspgood_mirror} can be derived.

\begin{figure}[h]
    \centering
    \includegraphics[width=\linewidth]{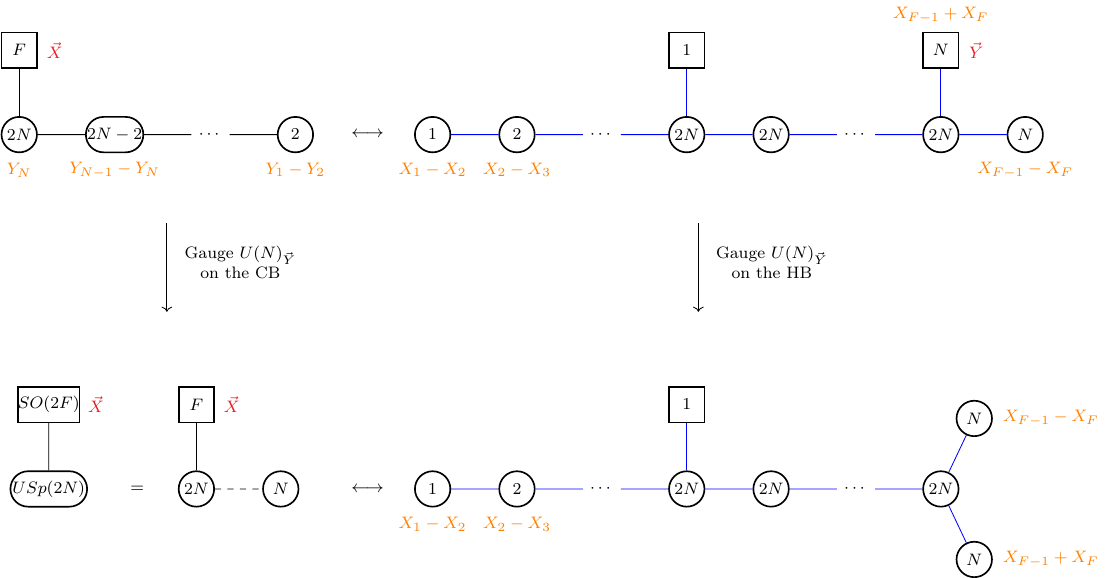}
    \caption{Schematic procedure to derive the mirror dual of the $USp(2N)$ SQCD with $F > 2N+1$ flavors. In the first line we have the starting mirror duality between linear unitary quivers. We then gauge the $U(N)$ global symmetry to reach the second line. On the l.h.s.~the dashed line connecting $U(2N)$ and $U(N)$ nodes it is a short notation for the $T_{[2^N]}[U(2N)]$ theory (see Section \ref{sec:notation}).
    }
    \label{fig: cbgauging}
\end{figure}

The starting point is the mirror duality between unitary quiver theories depicted in the first line of Figure \ref{fig: cbgauging}.
This duality can be derived from Type IIB brane setups \cite{Hanany:1996ie}. For the purpose of this story it is important to know precise details of the duality, such as the exact mapping of the real mass parameters, that can be derived with the mirror dualization algorithm of \cite{Hwang:2021ulb,Comi:2022aqo}.

We notice that on the r.h.s.~of the first line in Figure \ref{fig: cbgauging}, if we gauge the $U(N)$ flavor symmetry, parameterized by $\vec{Y}$, we get precisely the mirror dual of the $USp(2N)$ SQCD.
This  implies that gauging the corresponding $U(N)$ emergent CB symmetry on the l.h.s.~of the first row of Figure \ref{fig: cbgauging} must yield the $USp(2N)$ SQCD with $F$ flavors.

In the following we are going to show how this happens.
Notice that this strategy, consisting in starting from the mirror duality for unitary quivers followed by the  gauging the $U(N)_Y$ symmetry was used also in \cite{Dey:2014tka}. 
While \cite{Dey:2014tka} studies the effect of gauging at the level of the round sphere partition function, we leverage the recent results on the IR dynamics of bad theories and their distributional nature \cite{Giacomelli:2023zkk,Giacomelli:2024laq}.

\begin{figure}[]
    \centering
    \includegraphics[width=0.8\linewidth]{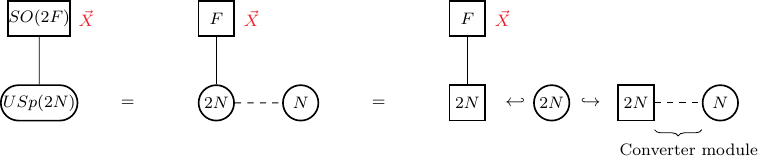}
    \caption{We start from the identity relating the $USp(2N)$ SQCD with the theory given by the gauged $T_{[2^N]}[U(2N)]$ theory, depicted in short as a dashed line. On the r.h.s.~we depict this situation in short as the diagonal gauging of the $U(2N)$ symmetry of $F \times 2N$ hypermultiplets and of the $T_{[2^N]}[U(2N)]$ theory.}
    \label{fig: ungconv}
\end{figure}

To concretely study this problem, it is convenient to ungauge the $U(2N)$ node and study in isolation the $T_{[2^N]}[U(2N)]$ theory with the $U(N)$ symmetry gauged, as shown in Figure \ref{fig: ungconv}. On a technical note, notice that we employ a notation where the $T_{[2^N]}[U(2N)]$ includes a BF coupling that on the three-sphere corresponds to the contribution $e^{2\pi i Y_N\sum_{i=1}^{2N} Z_i}$ (see Section \ref{sec:notation} for more details).
Therefore when we ungauge the $U(2N)$ gauge symmetry as in Figure \ref{fig: ungconv} the FI of the $U(2N)$ gauge symmetry is present in the form of this already included BF coupling.

\begin{figure}[h!]
    \centering
    \includegraphics[width=0.7\linewidth]{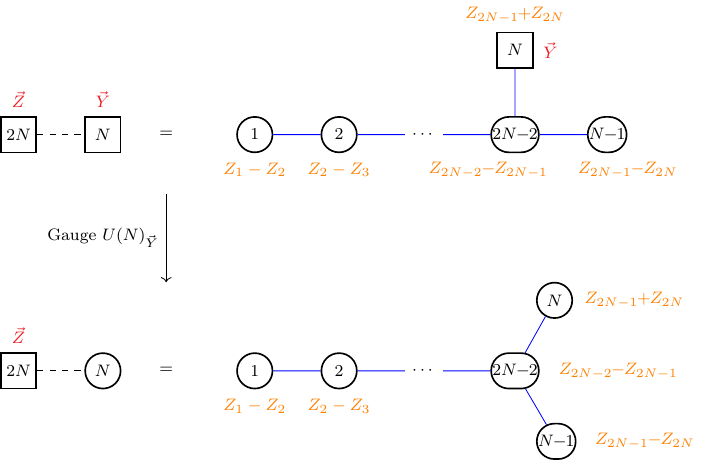}
    \caption{In the first row, the right-hand side displays the $T^{[2^N]}[U(2N)]$ quiver, which exhibits a manifest $U(N)$ flavor symmetry, whereas the dashed line on the left represents the IR SCFT to which it flows, where the two global symmetries are on same footing. In the second row, gauging the $U(N)$ symmetry yields the converter module. In the resulting right-hand quiver, the newly gauged $U(N)$ node is coupled to only $2N-2$ flavors, rendering the theory bad.}
    \label{fig: convbroken}
\end{figure}

According to the discussion above, the $T_{[2^N]}[U(2N)]$ linear quiver should indeed have the peculiar property of ``converting" a $U(2N)$ symmetry into an $USp(2N)$ symmetry upon gauging its $U(N)$ symmetry where, as we discuss in detail in a moment, the conversion should be understood as an Higgs mechanism.
To study this phenomenon, it is convenient to look at the $T_{[2^N]}[U(2N)]$ theory in isolation and, in particular to exploit mirror duality to study the gauging as that of a (manifest) flavor symmetry, significantly simplifying the problem. This procedure is depicted in Figure \ref{fig: convbroken}.
\\In the first line of Figure \ref{fig: convbroken} we report the $T^{[2^N]}[U(2N)]$ (that is the mirror dual of $T_{[2^N]}[U(2N)]$) and its dashed line notation. We then gauge the $U(N)_{\vec{
Y
}}$ symmetry in the second line of Figure \ref{fig: convbroken}.
We notice that the newly gauged $U(N)$ node is underbalanced since its sees a total of $2N-2 < 2N$ fundamental hypermultiplets.
We are in presence of a bad quiver with a non-linear shape.
We can evaluate the partition function of this theory employing the techniques introduced in \cite{Comi:2025zwu}, which leverages the analysis of unitary bad theories \cite{Giacomelli:2023zkk,Giacomelli:2024laq}. Specifically, we apply a technique called ``electric algorithm" (reviewed in Section \ref{subsec: elec_algorithm}) to iteratively dualize the underbalanced nodes to isolate the badness of the quiver from its good subsector.

Applying the algorithm we find:
\begin{equation}
\begin{split}
&\int \mathrm{d}\vec Y_N\, \Delta^{\rm CB}_N(\vec Y;m)\,\mathcal{Z}_{[2^N]}(\vec Z,\vec Y,m)=\frac{s_b\!\left(\frac{iQ}{2}-2m\right)^N}{2^N N!}\sum_{\sigma\in S_{2N}}\prod_{i=1}^N\Bigg[\delta\big(Z_{\sigma(2i-1)}+Z_{\sigma(2i)}\big)\times\\
&\qquad\times\prod_{j=2i+1}^{2N} s_b\!\left(\frac{iQ}{2}-2m\pm\big(Z_{\sigma(j)}+Z_{\sigma(2i)}\big)\right)s_b\!\left(\frac{iQ}{2}\pm\big(Z_{\sigma(j)}+Z_{\sigma(2i)}\big)\right)\Bigg]=\\
&=\sum_{\sigma\in \frac{W_{U(2N)}}{W_{USp(2N)}}}\frac{\Delta^{\rm HB}_{USp(2N)}(\vec Z_\sigma;m)}{\Delta^{\rm HB}_{2N}(\vec Z;m)}\,\prod_{i=1}^N\delta\big(Z_{\sigma(2i-1)}+Z_{\sigma(2i)}\big)\,,
\end{split}
\label{eq: converter}
\end{equation}
This is a sum of $(2N)!/(2^N N!)$ identical frames that can be expressed as a sum over the element of the Weyl group of $U(2N)$ modded by the Weyl group of its $USp(2N)$ subgroup. Each frame consists in a collection of chirals and a collection of Dirac delta functions.
The fact that all frames are identical up to permutations identifies this theory as a \textit{broken} theory, following the definition of \cite{Comi:2025zwu}, which is a special instance of a bad theory as in general the frames of a bad theory are different.
This theory is a new instance of a broken theory, beyond the classes identified in \cite{Comi:2025zwu,Garavaglia:2026qgw}.

In the last line of \eqref{eq: converter} we have expressed the collection of chirals produced by the dualization algorithm as the ratio between the $\mathcal{N}=4$ vector multiplet contribution of $USp(2N)$ and $U(2N)$. The axial mass $m$ enters in this expression in a way so that the two vector multiplets are associated to the gauging of HB symmetries.
The collection of delta functions should be understood as the contribution to partition function of charged multiplets acquiring a VEV, thus causing the spontaneous breaking of the $U(2N)$ symmetry to $USp(2N)$.
In fact, this formula is representing that if we try to gauge the $U(2N)$ naive global symmetry arising on the balanced tail of the bad theory on the r.h.s.~in the second row of Figure \ref{fig: convbroken}, it is spontaneously broken to $USp(2N)$. This is why we name ``converter module" the $T^{[2^N]}[U(2N)]$ theory (or equivalently the $T_{[2^N]}[U(2N)]$ theory) with the $U(N)$ symmetry gauged\footnote{One could also consider a different converter, analogous in spirit to the one studied here and derivable in a similar fashion. It consists of a $T[U(2N)]$ theory with a $U(N)\times U(N)$ subgroup of one of its $U(2N)$ symmetries gauged. When attached to a $U(2N)$ gauge node via its other $U(2N)$ symmetry, it converts the node into $USp(2N)$ with one additional fundamental flavour. A gauging related to this converter appears in~\cite{Bennett:2026jvy}, where it is formulated as a quotient quiver subtraction rule motivated by brane setups with ON planes.}.

Turning our attention back to the problem in Figure \ref{fig: ungconv}, where the $U(2N)$ symmetry is gauged, we indeed recover the $USp(2N)$ SQCD\footnote{Note that in the $N=1$ case the conversion from $U(2)$ to $SU(2)$ is obtained by simply gauging the topological symmetry of the $U(2)$ node, coinciding with the standard $SL(2,\mathbb{Z})$ trick of \cite{Witten:2003ya} that can be used to convert $U(N) \to SU(N)$ gauge groups. Remember that the $T_{[2]}[U(2)]$ theory is simply an FI term for the $U(2)$ gauge node, as reported in \eqref{PFN=1case}. Hence gauging it we convert the node from $U(2)$ to $SU(2)$.}:
\begin{equation}
    \begin{split}
       &\int d\vec{Y}_{N}\,\DCB{N}(\vec{Y};m)\intd \vec{Z}_{2N}\DHB{2N}(\vec{Z};m) \times\\&\times
       \PFS{[2^N]}(\vec{Z},\vec{Y},m) 
       \prod_{j=1}^{F}\prod_{l=1}^{2N}[s_b(\frac{iQ}{2}-m\pm (Z_l-X_j))]=\\&=\intd\vec{Z}_{Usp(2N)}\DHB{Usp(2N)}(\vec{Z};m)\prod_{j=1}^{F}\prod_{l=1}^{N}[s_b(\frac{iQ}{2}-m\pm Z_l\pm X_j)]
    \end{split}
\end{equation}
Notice that we consistently start from $F$ $U(2N)$ flavors rotated by a $SU(F)$ global symmetry and we convert them to $F$ flavors of $USp(2N)$ rotated by a $SO(2F)$ symmetry. 
The extra Cartan of $SO(2F)$ w.r.t.~$SU(F)$ is the overall $U(1)\subset U(F)$. In the starting duality in the first line of Figure~\ref{fig: cbgauging} the corresponding parameter is redundant, and $\vec X$ could be constrained to sum to zero. Throughout this section we have instead kept it, working with an off-shell parametrization of the $U(F)$ symmetry: after the conversion to $USp(2N)$ this parameter becomes physical and provides the $F$-th Cartan of $SO(2F)$.

We point out that this construction serves as a laboratory to understand in detail the definition and properties of the converter. Crucially, once this strategy is established we can then use it beyond the simple case of the $USp(2N)$ good SQCD. For example, we will apply it to study the mirror of theories with symplectic gauge nodes, beyond the Type IIB brane construction of \cite{Kapustin_1998,Hanany:1999sj}, in Section \ref{sec: quiverexamples}.  Also, in Section \ref{sec: badusp} the strategy is used to probe the physics of bad $USp(2N)$ theories.

\section{$U(N)$ SQCD with antisymmetric matter and the antisymmetric module} \label{sec: un_antimodule}

We begin this section by reviewing the known mirror duality for the $U(N)$ SQCD with fundamental flavors and an hypermultiplet in the antisymmetric representation. Also this mirror duality, in a similar way as for the $USp(2N)$ SQCD, it can be derived from $\mathcal{S}$-duality of Type IIB brane setups with orientifold five-planes \cite{Hanany:1999sj}.
Leveraging the results of the previous section, we introduce a strategy to derive the mirror of the $U(N)$ antisymmetric SQCD.

\subsection{The mirror of the  good $U(N)$ SQCD with an antisymmetric hypermultiplet}

\begin{figure}
    \centering
    \includegraphics[width=\linewidth]{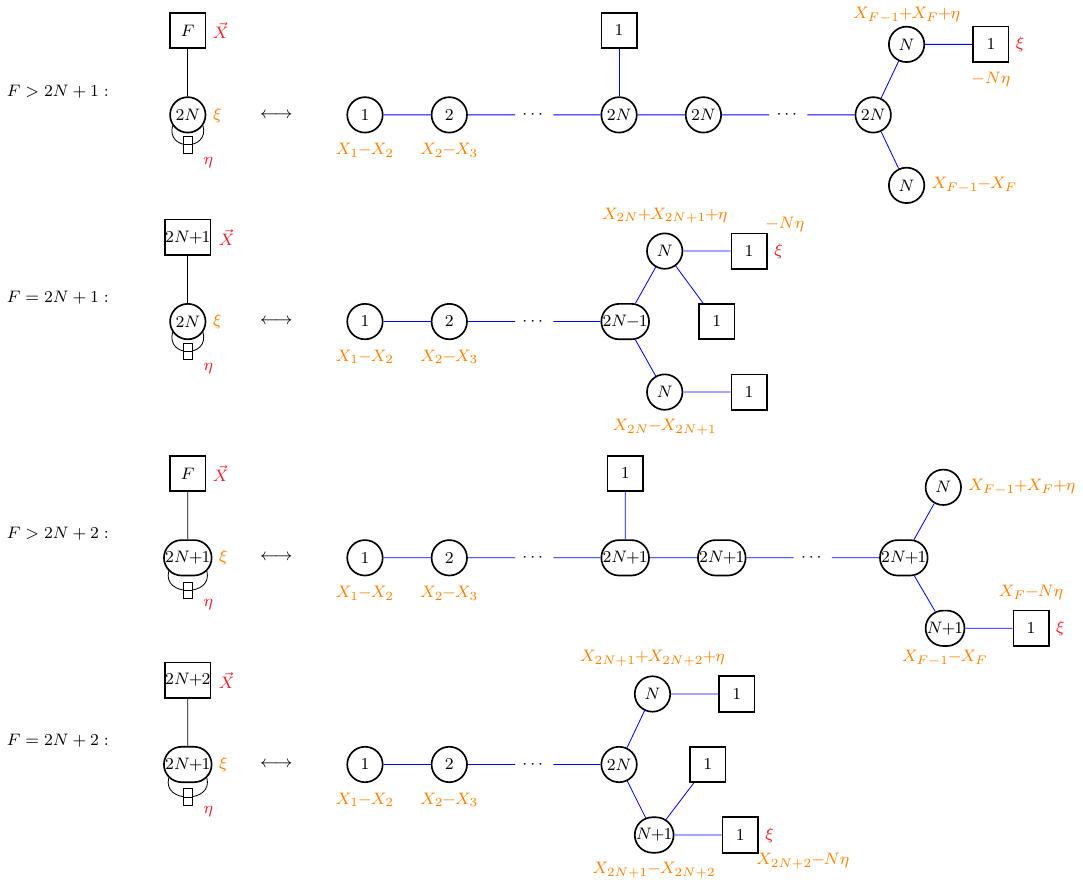}
    \caption{Mirror duality for the unitary SQCD with an antisymmetric tensor and fundamental flavors. Notice that the mirror dual is qualitatively different whether the rank of the gauge group is even/odd and if the number of flavor is the rank plus 1, which is the balanced case.}
    \label{fig: antsyimm_mirgood}
\end{figure}

The mirror dual of the $U(N)$ antisymmetric SQCD with $F$ fundamental flavours takes qualitatively different form depending whether the rank is even or odd. In this section we will focus only on the scenario $F > N+1$ flavors, while the balanced case $F=N+1$ is discussed later in Section \ref{sec: balancedcase}.

The mirror duality is depicted in Figure \ref{fig: antsyimm_mirgood}. The global symmetry of the SQCD, is the product of a $SU(F)_X \times U(1)_\eta$ flavor symmetry rotating the fundamental flavors and the antisymmetric tensor, times the $U(1)_\xi$ topological symmetry. The global symmetry in the mirror dual is given by an $SU(F)_X$ enhanced topological symmetry, arising from the $F-1$ balanced nodes, and a $U(1)_\eta$ topological symmetry, corresponding to the only overbalanced node. The mirror theory also possesses a single $U(1)_\xi$ flavor symmetry for generic number of flavors.
When the theory is balanced, for $F=N+1$ for generic $U(N)$, the topological symmetry enhances to $U(2)$, consequently the mirror dual theory exhibits a $U(2)$ flavor symmetry, as depicted in Figure \ref{fig: antsyimm_mirgood}. Notice however that the Cartan subgroup of the emergent $U(2)$ symmetry is never fully visible in the SQCD, but it is visible only a single $U(1)$ subgroup which is the UV topological symmetry. The mirror dual depicted in Figure \ref{fig: antsyimm_mirgood} is depicted so that we manifest the $\xi$ parameter. Indeed one can group together the two flavors seen by the same node to form a larger symmetry.

We now describe how these dualities can be derived in a purely field-theoretical ground. As the even/odd rank cases are qualitatively different, we consequently describe separately the two strategies. We will focus only on the overbalanced cases, while the balanced cases are discussed in Section \ref{sec: balancedcase}.

\subsection{The antisymmetric module for $U(2N)$}

Let us start from the derivation of the mirror duality for the antisymmetric SQCD with even rank $U(2N)$.

\begin{figure}
    \centering
    \includegraphics[width=1\linewidth]{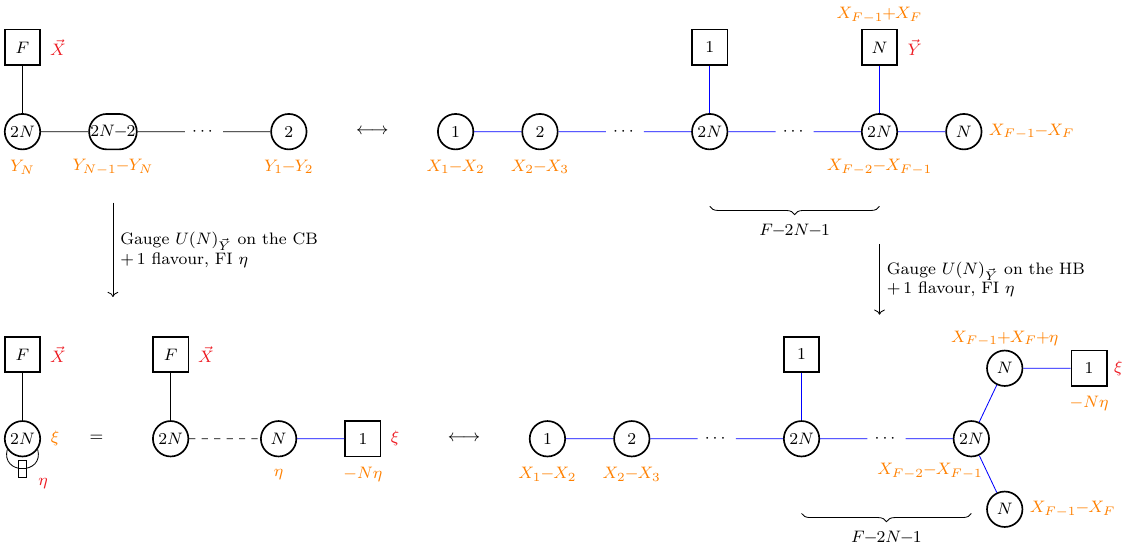}
    \caption{Schematic procedure to derive the mirror dual of the $U(2N)$ SQCD with $F > 2N+1$ flavors and an hypermultiplet in the antisymmetric representation. In the first line we have the starting mirror duality between linear unitary quivers. We then gauge the $U(N)$ global symmetry with 1 flavour to reach the wanted mirror duality in the second line.
     }    
    \label{fig: cbgaugingtoanti_even}
\end{figure}
Our starting point is the mirror duality between two unitary linear quivers depicted in the first line of Figure 
\ref{fig: cbgaugingtoanti_even}. If we gauge the $U(N)$ flavor symmetry on the r.h.s.~with a fundamental hypermultiplet we observe that the theory coincides with the mirror dual of the $U(2N)$ SQCD with an antisymmetric hypermultiplet.
To land on a theory with the correct number of real parameters, we introduce an FI parameter $\eta$ for the $U(N)$ symmetry and a real mass parameter $\xi$ for the new fundamental hyper and a contact term $e^{-2\pi i N\xi\eta}$.

This implies that gauging the $U(N)$ emergent symmetry with a fundamental hyper on the l.h.s.~of Figure \ref{fig: cbgaugingtoanti_even}, must yield the $U(2N)$ SQCD with $F$ flavors and one antisymmetric hypermultiplet. Thus, the effect of the gauging seems to be, intuitively, to transform the tail of the theory into an antisymmetric hypermultiplet of $U(2N)$.

\begin{figure}[]
    \centering
    \includegraphics[width=0.85\linewidth]{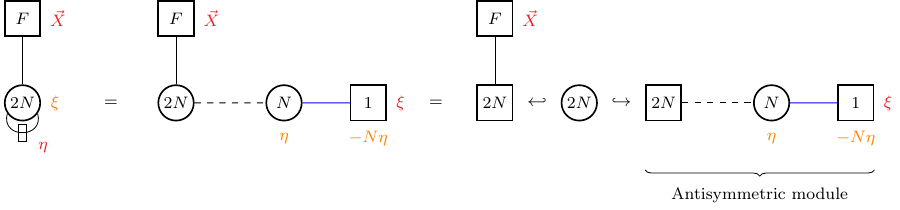}
    \caption{We start from the identity relating the $U(2N)$ SQCD with $F$ flavours and an antisymmetric hypermultiplet to the gauged $T_{[2^N]}[U(2N)]$ theory, schematically depicted by a dashed line. On the r.h.s. this setup is represented as the gauging of the $U(2N)$ symmetry of both the $F$ flavors and  $T_{[2^N]}[U(2N)]$ theory (which is in turn gauged with one flavor).}
    \label{antimodule.png}
\end{figure}
To compute in detail this effect, we proceed as in the previous section by
ungauging the $U(2N)$ node of the electric theory in the first line of Figure \ref{fig: cbgaugingtoanti_even} to study in isolation the $T_{[2^N]}[U(2N)]$ theory, with the $U(N)$ global symmetry gauged with a fundamental (twisted) hyper. We report the procedure in Figure \ref{antimodule.png}.
According to the discussion above, the $T_{[2^N]}[U(2N)]$ linear quiver (with the $U(N)$ global symmetry gauged with a fundamental hypermultiplet) should indeed have the peculiar property of "adding" an hypermultiplet in the antisymmetric representation of $U(2N)$ global symmetry (that we can then gauge).

\begin{figure}[]
    \centering
    \includegraphics[width=0.8\linewidth]{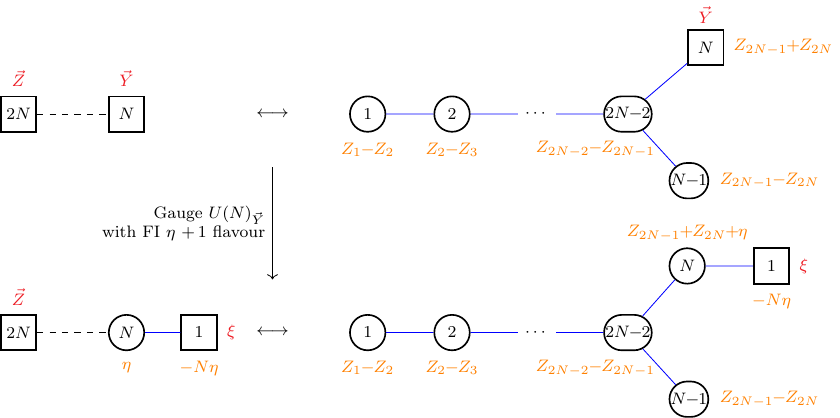}
    \caption{In the first row, the right-hand side shows the $T^{[2^N]}[U(2N)]$ quiver with a manifest $U(N)$ flavor symmetry, whereas the dashed line on the left represents the IR SCFT to which it flows. In the second row, gauging the $U(N)$ symmetry together with a fundamental hypermultiplet produces the antisymmetric module. In the resulting right-hand quiver, the newly gauged $U(N)$ node is coupled to $2N-1$ flavors, rendering it an ugly node.}
    \label{antimodulebroken}
\end{figure}

The problem is significantly easier if we consider the mirror description of the $T_{[2^N]}[U(2N)]$ theory (namely $T^{[2^N]}[U(2N)]$) and study the gauging of the flavor $U(N)$ symmetry, as shown in Figure \ref{antimodulebroken}.

Notice that the new $U(N)$ gauge node is ``ugly" since it sees $2N-1$ fundamental hypermultiplets. We analyze it using the electric algorithm by sequentially dualizing the underbalanced nodes.
A careful application of this strategy reveals that the theory does not become ``bad" at any stage; rather, we only encounter ugly nodes. The result of the dualization is then a non-interacting theory consisting of a collection of free hypermultiplets that belong the the antisymmetric representation of the naive $U(2N)$ emergent symmetry arising from the sequence of balanced nodes of the starting description.

The result of the electric algorithm from the point of view of the $S^3_b$ partition function is:
\begin{equation}
\begin{split}
    &\int d\vec{Y}_{N}\,\DCB{N}(\vec{Y};m)    e^{2\pi i \eta\sum_kY_k}\prod_{i=1}^{N}[s_b(m\pm(Y_i-\xi))]e^{-2\pi i N \xi \eta}\PFS{[2^N]}(\vec{Z},\vec{Y},m)= 
    \\&=\prod_{i< j}^{2N}s_b(iQ/2-m\pm(Z_i+Z_j+\eta ))e^{2\pi i \xi \sum_{i=1}^{2N}Z_i}   
\end{split}
\end{equation}

At a more schematic level, we can perform a consistency check of this result. Starting from the theory depicted in the second row of Figure \ref{antimodulebroken}, we can assume that the theory is ugly and consist of only a collection of free hypers whose amount must match the dimension of the Coulomb Branch. which is the sum of the ranks of its gauge nodes: $N(2N-1)$. This value matches exactly the dimension of the two-index antisymmetric representation of $U(2N)$.

We can now restore the $U(2N)$ gauging with the addition of the $F$ flavors. The final partition function is given by:
\begin{equation}
\begin{split}
    \PFS{}=&
    \int d\vec{Z}_{2N}\D^{HB}_{2N}(\vec{Z};m)   \int d\vec{Y}_{N}\,\DCB{N}(\vec{Y};m)    e^{2\pi i \eta\sum_kY_k}\prod_{i}^{N}[s_b(m\pm(Y_i-\xi))]\times\\&\times e^{-2\pi i N \xi \eta}\PFS{[2^N]}(\vec{Z},\vec{Y},m)\prod_{i=1}^{2N}\prod_{j=1}^{F}\left[s_b(\frac{iQ}{2}-m\pm(Z_i-X_j))\right]=\\&
    =\int \text{d}\vec{Z}_{2N}  \ \D^{HB}_{2N}(\vec{Z};m)e^{2\pi i \xi \sum_{i=1}^{2N}Z_i} \prod_{i< j}^{2N}s_b(\frac{iQ}{2}-m\pm(Z_i+Z_j+\eta))\times\\&  \times \prod_{i=1}^{2N}\prod_{j=1}^{F}\left[s_b(\frac{iQ}{2}-m\pm(Z_i-X_j))\right]
\end{split}
\end{equation}
Note that the antisymmetric hypermultiplet appearing in the equation above carries the correct $U(1)_R$ and $U(1)_A$ charges to allow for a consistent coupling with the adjoint chiral field in the $\mathcal{N}=4$ superpotential of the final theory. The result is precisely the antisymmetric $U(2N)$ SQCD, as expected\footnote{Another antisymmetric module is given by a $T[U(2N)]$ theory with a $U(N)\times U(N)$ subgroup of one of its $U(2N)$ symmetries gauged, and one extra twisted flavour on one of the two $U(N)$ nodes. Sequentially dualising the ugly nodes, this module is dual to an antisymmetric and a fundamental hypermultiplet of the other $U(2N)$ symmetry.}.
Moreover, we stress that this strategy does not rely on the fact that $U(2N)$ gauge symmetry sees only fundamental flavors. In fact, the $U(2N)$ symmetry can be simply a gauge node in a big, very generic, quiver theory and antisymmetric module would work in the same way.

As a final remark, we point out that the ``antisymmetric module" theory is very similar to the ``converter module" described in the previous section. In fact the two theories both consist of the same $T_{[2^N]}[U(2N)]$ (or equivalently $T^{[2^N]}[U(2N)]$) theory with a gauged $U(N)$ global symmetry. 
The important difference resides in the fact that for the antisymmetric module we introduce a fundamental hyper for the gauged $U(N)$ symmetry, which is not present in the $USp$ converter. 

\subsection{The antisymmetric module for $U(2N+1)$}

\begin{figure}[]
    \centering
    \includegraphics[width=1\linewidth]{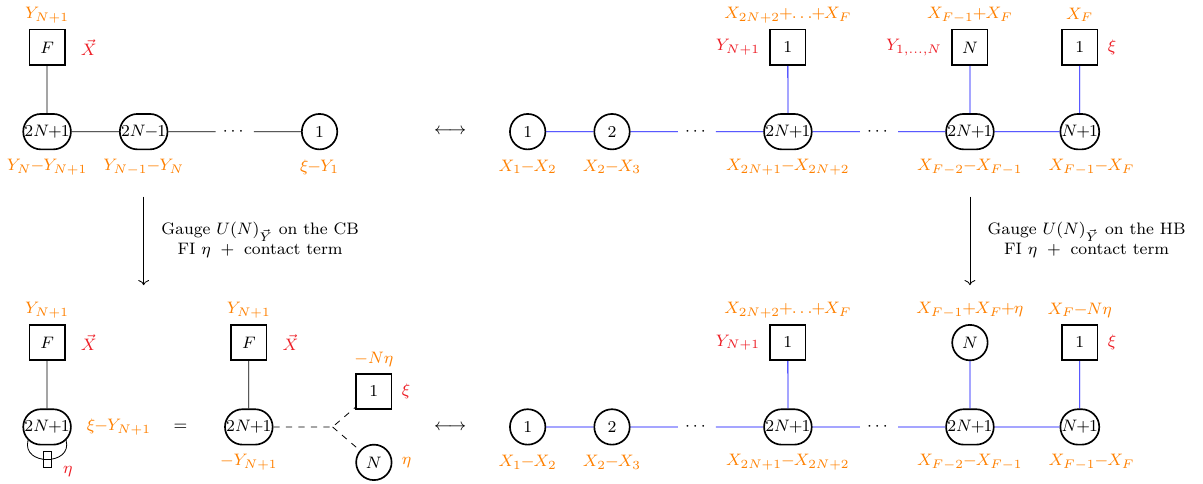}
    \caption{Schematic procedure to derive the mirror dual of the $U(2N+1)$ SQCD with $F > 2N+2$ flavors and an hypermultiplet in the antisymmetric representation. In the first line we have the starting mirror duality between linear unitary quivers. We then gauge the $U(N)$ global symmetry to reach the wanted mirror duality in the second line.}
    \label{cbgaugingtoantiodd}
\end{figure}
We now turn to the odd rank case. To derive the mirror duality for the $U(2N+1)$ SQCD with $F$ flavours and an hypermultiplet in the antisymmetric representation we proceed similarly to the previous section.
Our starting point is the duality between unitary linear quivers depicted in the first line of Figure \ref{cbgaugingtoantiodd}.
On the r.h.s.~if we gauge the $U(N)$ flavor symmetry we obtain the mirror dual of the $U(2N+1)$ SQCD with an antisymmetric. To obtain the correct number of real parameters we introduce an FI $\eta$ for the $U(N)$ gauge group\footnote{Notice that w.r.t.~the even case, we now have already the parameter $\xi$ as the extra topological symmetry of the $U(1)$ node in the l.h.s.~of Figure \ref{cbgaugingtoantiodd}}. For convenience, we also add a contact term of the form $e^{-2\pi i \xi N\eta}$.

This logic implies that the corresponding operation on the electric side of the duality reported in Figure \ref{cbgaugingtoantiodd}, which consists of gauging the $U(N)$ CB symmetry must yield the $U(2N+1)$ SQCD with $F$ flavors and one antisymmetric hypermultiplet.

\begin{figure}[]
    \centering
    \includegraphics[width=0.85\linewidth]{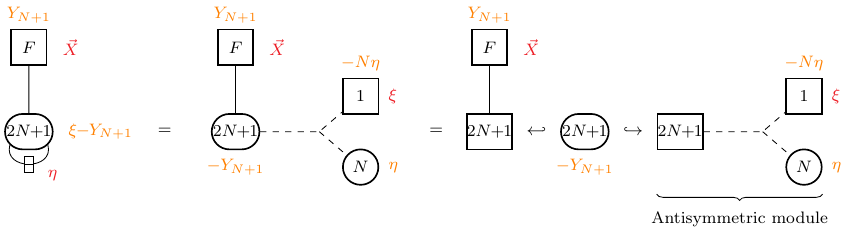}
    \caption{We start from the identity relating the $U(2N+1)$ SQCD with $F$ flavours and an antisymmetric hypermultiplet to the gauged $T_{[2^N,1]}[U(2N+1)]$ theory, schematically depicted by a dashed line, whose $U(N)$ symmetry is gauged. On the r.h.s.\ this setup is represented as the gauging of the $U(2N+1)$ symmetry of both the $F$ flavors and the antisymmetric module.}
    \label{antimoduleodd}
\end{figure}

\begin{figure}[]
    \centering    \includegraphics[width=.8\linewidth]{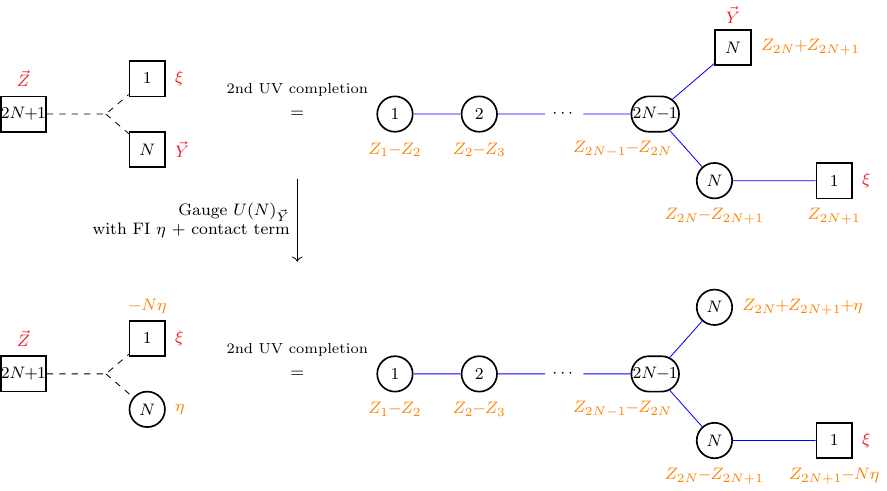}
    \caption{In the first row, the right-hand side displays the $T^{[2^N,1]}[U(2N+1)]$ quiver, which exhibits a manifest $U(N) \times U(1)$ flavor symmetry, whereas the dashed line on the left represents the IR SCFT to which it flows. In the second row, gauging the $U(N)$ symmetry, along with the inclusion of the appropriate contact term, yields the antisymmetric module. In the resulting right-hand quiver, the newly gauged $U(N)$ node is coupled to $2N-1$ flavors, rendering it an ugly node.}
    \label{antimodulebrokenodd}
\end{figure}

So we proceed as in the previous section by 
``ungauging" the $U(2N+1)$ node of the theory on the l.h.s.~to isolate the $T_{[2^N,1]}[U(2N+1)]$ with the $U(N)$ global symmetry gauged, as shown in Figure \ref{antimoduleodd}. As in the even case this theory has the property of "adding" an hypermultiplet in the antisymmetric representation of the $U(2N+1)$ global symmetry.
It is useful to study the gauging in the mirror description of the $T_{[2^N,1]}[U(2N+1)]$, so that the $U(N)$ gauged symmetry is manifest, as shown in 
figure \ref{antimodulebrokenodd}
The resulting quiver, in the bottom right corner of Figure \ref{antimodulebrokenodd} is an ``ugly" theory, since the newly gauged $U(N)$ node sees $2N-1<2N$ fundamental hypers. We can analyze the theory using the electric algorithm by sequentially dualizing the underbalanced nodes. A careful application of the algorithm reveals that the theory does not become ``bad" at any stage; rather, we encounter a sequence of ugly nodes. Ultimately, all the gauge nodes confine, leaving a residual theory of free hypermultiplets in the antisymmetric representation of the $U(2N+1)$ symmetry emerging on the sequence of balanced nodes of the starting theory in Figure \ref{antimodulebrokenodd}.

At the level of the $S^3_b$ partition function the result of the electric dualization is:
\begin{equation}\label{eq:pf_adder_odd}
\begin{split}
&\int d\vec{Y}_{N}\,\DCB{N}(\vec{Y};m)    e^{2\pi i \eta\sum_kY_k}\PFS{[2^N,1]}(\vec{Z},(\vec{Y},\xi),m)e^{-2\pi i N\xi \eta} = 
\\&=\prod_{i< j}^{2N+1}[s_b(iQ/2-m\pm(Z_i+Z_j+\eta ))]e^{2\pi i \xi \sum_{i=1}^{2N+1}Z_i}  
\end{split}
\end{equation}
As for the previous example, we can check that the the dimension of the CB of the starting theory, on the bottom right corner of Figure \ref{antimodulebrokenodd}, matches the dimension of the antisymmetric representation of $U(2N+1)$, which is the number of the resulting free hypermultiplets.
 
If we restore the $U(2N+1)$ gauging with the addition of the $F$ flavors we obtain:
\begin{equation}
\begin{split}
\mathcal{Z}&=e^{2\pi i Y_{N+1}\sum_{j=1}^F X_j}\int \mathrm{d}\vec Z_{2N+1}\,\Delta^{\rm HB}_{2N+1}(\vec Z;m)\,e^{-2\pi i Y_{N+1}\sum_{i=1}^{2N+1}Z_i}\times\\
&\quad\times\int \mathrm{d}\vec Y_N\,\Delta^{\rm CB}_N(\vec Y;m)\,e^{2\pi i\eta\sum_{k=1}^N Y_k}\,e^{-2\pi i N\xi\eta}\,\mathcal{Z}_{[2^N,1]}\big(\vec Z,(\vec Y,\xi),m\big)\times\\
&\quad\times\prod_{i=1}^{2N+1}\prod_{j=1}^F s_b\!\left(\frac{iQ}{2}-m\pm(Z_i-X_j)\right)=\\
&=e^{2\pi i Y_{N+1}\sum_{j=1}^F X_j}\int \mathrm{d}\vec Z_{2N+1}\,\Delta^{\rm HB}_{2N+1}(\vec Z;m)\,e^{2\pi i(\xi-Y_{N+1})\sum_{i=1}^{2N+1}Z_i}\times\\
&\quad\times\prod_{i=1}^{2N+1}\prod_{j=1}^F s_b\!\left(\frac{iQ}{2}-m\pm(Z_i-X_j)\right)\prod_{1\le i<j\le 2N+1}s_b\!\left(\frac{iQ}{2}-m\pm(Z_i+Z_j+\eta)\right).
\end{split}
\end{equation}
It is worth noting that the antisymmetric hypermultiplet appearing in the equation above carries the correct $U(1)_R$ and $U(1)_A$ charges to allow for a consistent coupling with the adjoint field in the $\mathcal{N}=4$ superpotential of the final theory. The result is the antisymmetric $U(2N+1)$ SQCD with $F$ flavours, as expected\footnote{Another antisymmetric module is given by a $T[U(2N+1)]$ theory with a $U(N)\times U(N+1)$ subgroup of one of its $U(2N+1)$ symmetries gauged, and one extra twisted flavour on the $U(N+1)$ node. Sequentially dualising the ugly nodes, this module is dual to an antisymmetric and a fundamental hypermultiplet of the other $U(2N+1)$ symmetry.}.
Moreover, we stress that this strategy does not rely on the fact $U(2N+1)$ gauge symmetry sees only fundamental flavors. In fact, the $U(2N+1)$ symmetry can be simply a gauge node in a generic quiver theory and antisymmetric module would work in the same way.

\section{More mirror pairs} \label{sec: quiverexamples}

In this section, we apply the new tools introduced in the previous sections, namely the converter and the antisymmetric modules, to systematically construct and analyze mirror dualities involving $USp(2N)$ gauge nodes and/or antisymmetric tensors.

\begin{figure}[]
    \centering
    \includegraphics[width=0.5\linewidth]{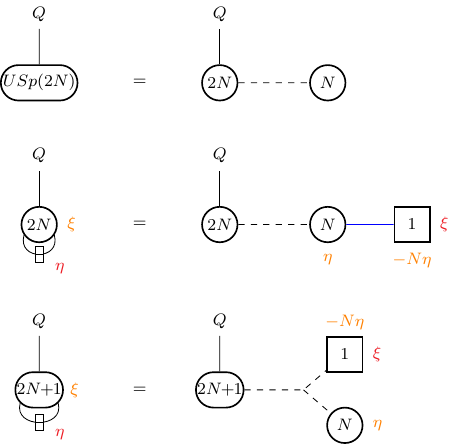}
    \caption{Schematic representation of the action of the  converter and the antisymmetric modules. We denote with $Q$ a generic quiver to which the node we consider are attached. Notice that the node does not have to be connected to $Q$ via a bifundamental, as the notation might suggests, but it can appear in any way in it.}
    \label{fig:action_summary}
\end{figure}

We begin by providing a summary of the action of the modules introduced in previous sections, illustrated in Figure \ref{fig:action_summary}.
We report also the action of the different modules at the level of the partition function. In particular the partition function of converter module, that appear in the first line of Figure \ref{fig:action_summary}, is given by:
\begin{equation} \label{eq: recapconverter}
\int \mathrm{d}\vec{Y}_{N}\,\DCB{N}(\vec{Y};m)\,\PFS{[2^N]}(\vec{Z},\vec{Y},m)=\sum_{\sigma\in \frac{W_{U(2N)}}{W_{USp(2N)}}}\frac{\DHB{USp(2N)}(\vec{Z}_\sigma;m)}{\DHB{2N}(\vec{Z};m)}\,\prod_{i=1}^N\delta\big(Z_{\sigma(2i-1)}+Z_{\sigma(2i)}\big)\,,
\end{equation}
The partition function of the antisymmetric module in the even case, that appear in the second line of Figure \ref{fig:action_summary}, is given by:
\begin{equation} \label{eq: recapmodule_even}
\begin{split}
&\int \mathrm{d}\vec{Y}_{N}\,\DCB{N}(\vec{Y};m)\,e^{2\pi i\eta\sum_{k=1}^N Y_k}\,e^{-2\pi i N\xi\eta}\prod_{i=1}^{N}s_b\big(m\pm(Y_i-\xi)\big)\,\PFS{[2^N]}(\vec{Z},\vec{Y},m)=\\
&=e^{2\pi i\xi\sum_{i=1}^{2N}Z_i}\prod_{1\le i<j\le 2N}s_b\!\left(\frac{iQ}{2}-m\pm(Z_i+Z_j+\eta)\right),
\end{split}
\end{equation}
The partition function of the antisymmetric module in the odd case that appear in the third line of Figure \ref{fig:action_summary}, is given by:
\begin{equation} \label{eq: recapmodule_odd}
\begin{split}
&\int \mathrm{d}\vec{Y}_{N}\,\DCB{N}(\vec{Y};m)\,e^{2\pi i\eta\sum_{k=1}^N Y_k}\,e^{-2\pi i N\xi\eta}\,\PFS{[2^N,1]}\big(\vec{Z},(\vec{Y},\xi),m\big)=\\
&=e^{2\pi i\xi\sum_{i=1}^{2N+1}Z_i}\prod_{1\le i<j\le 2N+1}s_b\!\left(\frac{iQ}{2}-m\pm(Z_i+Z_j+\eta)\right).
\end{split}
\end{equation}
The strategy for our construction is as follows. We start from a given theory that has, as a sub-quiver, a tail which locally coincides with the $T_{[2^N]}[U(2N)]$ or $T_{[2^N,1]}[U(2N+1)]$ theories. In this way we know that, by appropriately gauging the $U(N)$ symmetry emerging on the CB of these theories, we obtain the converter or the antisymmetric module (see Figure \ref{fig:action_summary}).
Then, if the mirror dual of the starting theory is known, we simply apply the same gauging procedure. By construction, this corresponds to gauging a manifest flavor symmetry in the mirror dual. Using the results summarized in Figure \ref{fig:action_summary}, we then obtain a mirror duality for a theory with $USp(2N)$ gauge nodes and/or with antisymmetric hypermultiplets.

We will not report the action at the level of the $S^3_b$ partition function anymore, but every detail about the results reported in this section can be computed carefully using \eqref{eq: recapconverter}, \eqref{eq: recapmodule_even} and \eqref{eq: recapmodule_odd}. We will instead report the quiver notation; see Section \ref{sec:notation} on how to assign a partition function to a quiver.

We will first recover known mirror dualities, providing a systematic field-theoretical proof for them. These known examples are restricted to the class of linear quivers that possess $USp(2N)$ or antisymmetric hypermultiplets exclusively on the first and/or on the last gauge nodes.
Crucially, this restriction ensures that in general the resulting mirror dual remains Lagrangian. Because the modules arise from gauging $T_\rho$ tails, the theory before the gauging is a linear unitary quiver, with a known Lagrangian mirror, only when these tails are attached strictly to the boundary nodes. Inserting more than two modules, or coupling one internally, yields a non-linear quiver whose mirror is generally non-Lagrangian.

However, notable low-rank exceptions exist for both the antisymmetric module and the converter when attached to $U(2)$ gauge nodes, as well as for the antisymmetric module attached to a $U(3)$ node\footnote{There are also some special cases for converter and antisymmetric module for $U(4)$ gauge groups, that we will comment in \cite{cbgauge}}. As detailed in Figure \ref{fig:action_summary}, in these scenarios the structural complexity of the module collapses to a single node. This dramatic simplification relaxes the aforementioned constraints, thereby permitting the insertion of multiple modules or converters beyond the standard limit of two. 
Specifically, these low-rank cases work as follows: the antisymmetric module for a $U(3)$ node simply adds a fundamental flavor, while the $U(2)$ antisymmetric module adds matter in the determinant representation. Similarly, in the $N=1$ case, the converter reduces to transforming $U(2)$ into $SU(2)$ merely by gauging its topological symmetry, effectively reproducing the $SL(2,\mathbb{Z})$ trick of \cite{Witten:2003ya}.

Finally, as already mentioned, the construction of the mirror dual through the converter/module can be performed on any generic theory, beyond the class described above. Therefore, later in this section, we will study examples of this instance, discovering new mirror dualities that now relate quasi-Lagrangian theories, that are theories constructed through the gauging of emergent symmetries. This study will be performed by expanding the method of \cite{Hwang:2021ulb, Comi:2022aqo}, introducing the converter/module as a new ingredient.

\subsection{More SQCD examples}

As a warm-up example let us consider the SQCD case again, but now we attempt to use two modules at the same time, instead of a single one as in Section \ref{sec: uspgood_converter} and \ref{sec: un_antimodule}. A simple compatibility analysis tells us that we can never act with the converter module and the odd-rank antisymmetric module, because they require a different node to act on. Similarly, we can not act with two converter module, since after the first one the node is already $USp(2N)$. Therefore we are let with three possible compatible combination: the converter module and the even-rank antisymmetric module producing the $USp(2N)$ SQCD with an antisymmetric tensor, and two odd-rank or two even-rank antisymmetric modules. Notice that by considering only two modules we always start from a linear quiver, for which it is guaranteed to know the lagrangian mirror dual, so that we can proceed as in Section \ref{sec: uspgood_converter} and \ref{sec: un_antimodule}.
All these dualities can be also derived using brane setups and we now re-derive them using field-theoretical arguments.

\begin{figure}[]
    \centering
    \includegraphics[width=\linewidth]{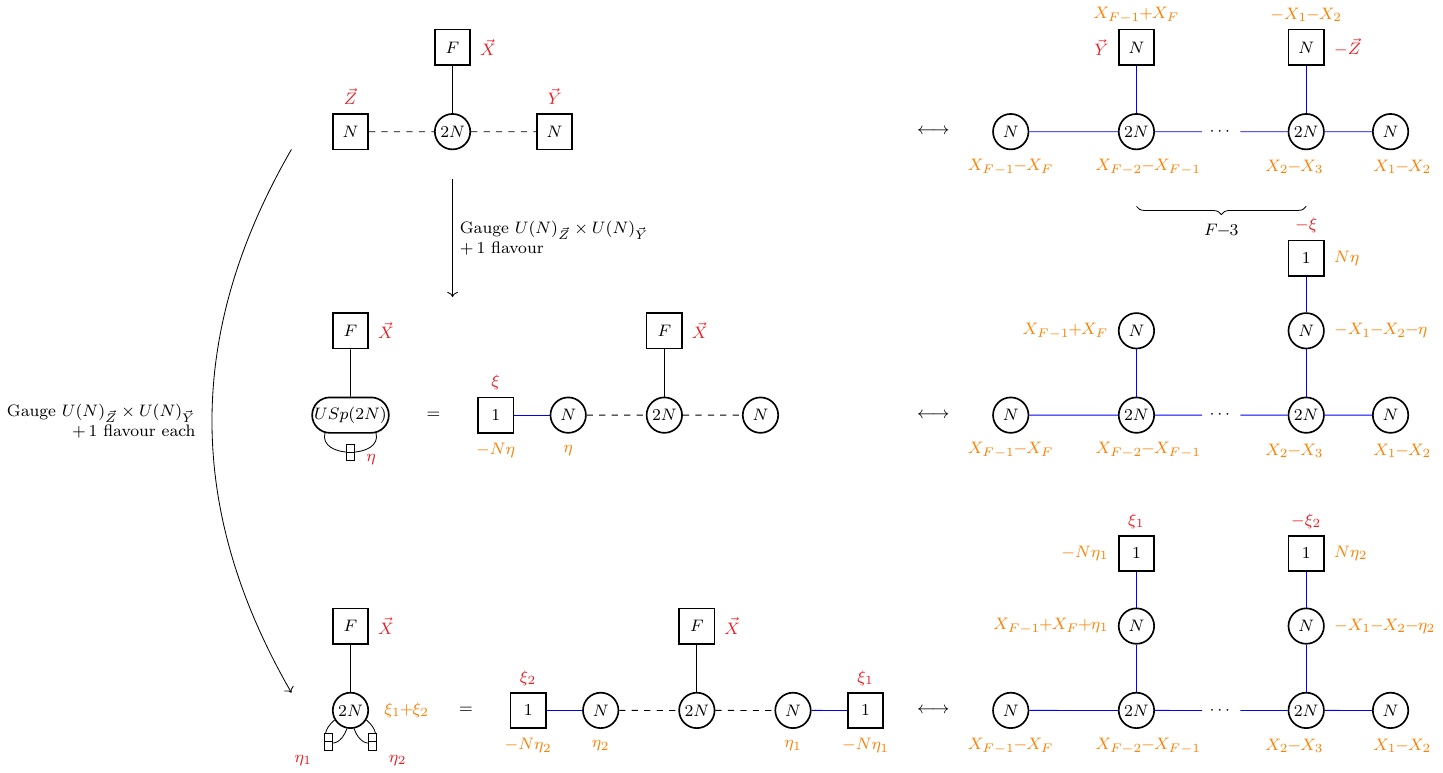}
    \caption{In the first row, a mirror duality between two linear unitary quivers is displayed. On the left-hand side, the $U(2N)$ node with $F$ flavors is attached to two $T_{[2^N]}[U(2N)]$ tails, featuring two emergent $U(N)$ symmetries that become manifest flavor symmetries on the right-hand side. In the second row, gauging one $U(N)$ symmetry, and the other $U(N)$ symmetry together with one additional flavor, produces a converter module and an antisymmetric module. This configuration leads to the mirror dual of $USp(2N)$ SQCD with $F$ flavors and an antisymmetric hypermultiplet. In the third row, gauging both $U(N)$ symmetries, each coupled to an additional flavor, produces two antisymmetric modules, yielding the mirror dual of $U(2N)$ SQCD with $F$ flavors and two antisymmetric hypermultiplets.}
    \label{fig: usp+antisymm_good}
\end{figure}

\paragraph{Antisymmetric $USp$ SQCD:}
Let us consider first the case of the $USp(2N)$ SQCD with an antisymmetric hypermultiplet and $F$ flavours. We start from the mirror pair between linear unitary quivers in the first line of Figure \ref{fig: usp+antisymm_good}. The goodness condition for the $USp(2N)$ antisymmetric SQCD requires $F \geq 3$, where $F=3$ is the balanced case with topological symmetry enhancement. However, the starting unitary quiver requires $F \geq 4$ to be good and we will only consider this case for the moment. The case of $F=3$ will be considered later in Section \ref{sec: balancedcase}.

We then perform the gauging of the two $U(N)$ global symmetries, introducing also a fundamental hyper for one of the two. This procedure on the r.h.s.~of Figure \ref{fig: usp+antisymm_good} consist in gauging manifest flavor symmetries, leading to non-linear shaped quiver. On the l.h.s.~these two gaugings are performed on emergent symmetries and they produce a converter module and an antisymmetric module (for even rank), as in the second line of Figure \ref{fig: usp+antisymm_good}. We can then use the results in \eqref{eq: recapconverter} and \eqref{eq: recapmodule_even}. Notice that the converter module of \eqref{eq: recapconverter} is a distribution that in this case acts also on the partition function of the antisymmetric module of \eqref{eq: recapmodule_even}. As a result the antisymmetric hyper of $U(2N)$ is converted into an hyper in the tracefull antisymmetric representation of $USp(2N)$. However, notice that the tracefull antisymmetric representation of $USp(2N)$ decomposes into two irreducible representations, the traceless antisymmetric and a singlet, the trace taken with the symplectic form.
Thus, the "antisymmetric hypermultiplet" in the resulting $USp(2N)$ theory contains a singlet, alongside  matter in the irreducible antisymmetric representation.
The contribution to the partition function of \eqref{eq: recapmodule_even} once we act with the distribution of \eqref{eq: recapconverter} is:
\begin{equation}
    s_b\Big(\frac{iQ}{2}-m\pm\eta\Big)s_b\Big(\frac{iQ}{2}-m\pm\eta\Big)^{N-1}\prod_{s_1,s_2=\pm1}\prod_{1\le i<j\le N}s_b\Big(\frac{iQ}{2}-m+s_1Z_i+s_2Z_j\pm\eta\Big)
\end{equation}
The first factor is the contribution of the trace taken with the symplectic form, which is a gauge singlet and gives a free hypermultiplet. The remaining factors correspond to the traceless antisymmetric representation of dimension $N(2N-1)-1$, whose $N-1$ zero weights account for the power $N-1$.
This indeed implies that the resulting $USp(2N)$ SQCD with an antisymmetric hypermultiplet contains a free hypermultiplet, namely the trace of the antisymmetric tensor. Likewise, in the mirror quiver in the second line of Figure~\ref{fig: usp+antisymm_good}, we observe monopoles that saturate the unitarity bound and thus become free in the IR. These two monopoles correspond to the magnetic fluxes $\pm(1,0,\dots,0)$ for each $U(N)$ gauge node and $\pm(1,1,0,\dots,0)$ for each $U(2N)$ gauge node.\footnote{Notice that these monopoles becoming free is a phenomena that appears in all $G$ affine Dynkin-shaped quivers with a total of only one flavor. The mirror dual on the second line of Figure \ref{fig: usp+antisymm_good} is simply the case where the group is $D_F$.}.

\paragraph{$U(N)$ SQCD with two antisymmetric hypers:}
The second example is the $U(N)$ SQCD with two antisymmetric hypermultiplets. This duality can be obtained by considering two antisymmetric modules. Indeed, one has to treat separately the even/odd rank cases as the modules are different in the two situations.
The procedure for the even case is depicted in Figure \ref{fig: usp+antisymm_good}. We start from the theory in the first line and gauge appropriately $U(N)_{\vec{Z}},U(N)_{\vec{Y}}$ with one flavour each and land on the mirror duality for $U(2N)$ SQCD with two antisymmetric hypermultiplets, depicted in the third line of Figure \ref{fig: usp+antisymm_good}. 

The procedure in the odd case is reported in Figure \ref{fig: qcd
2antisymm_odd_good}, along with the resulting mirror duality. Notice that we assume $F > 3$, the balanced case corresponding to $F=3$ is discussed later in Section \ref{sec: balancedcase}.

\begin{figure}[]
    \centering
    \includegraphics[width=\linewidth]{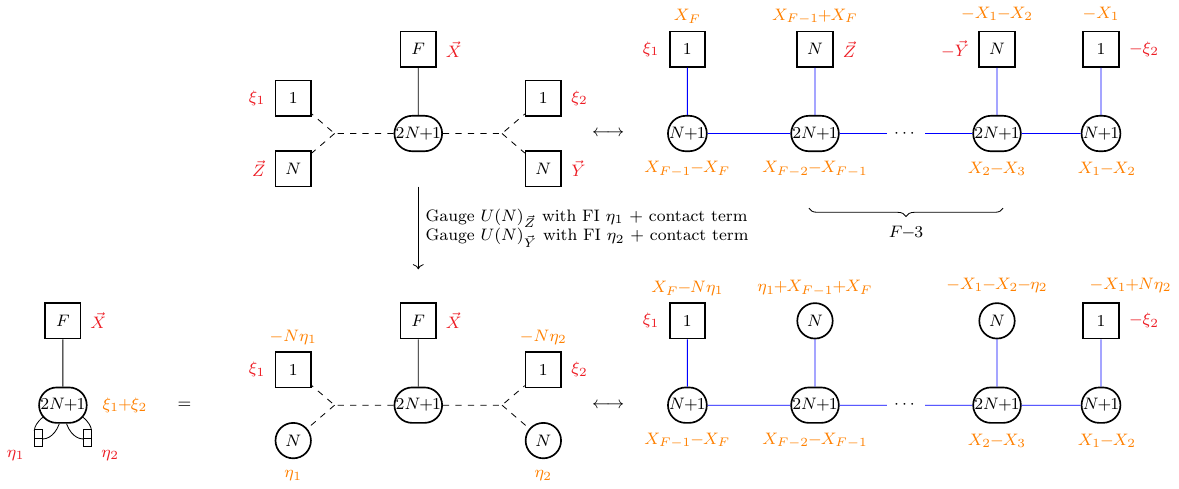}
    \caption{In the first row, a mirror duality between two linear unitary quivers is displayed. On the left-hand side, the $U(2N+1)$ node with $F$ flavors is attached to two $T_{[2^N,1]}[U(2N+1)]$ tails, featuring emergent $U(N)\times U(1)$ symmetries that become manifest flavor symmetries on the right-hand side. In the second row, gauging the two $U(N)$ symmetries produces two antisymmetric modules, yielding the mirror dual of $U(2N+1)$ SQCD with $F$ flavors and two antisymmetric hypermultiplets.}
    \label{fig: qcd
2antisymm_odd_good}
\end{figure}

Summarizing, by attaching at most two modules to the same unitary gauge node we have derived the mirror duals of the $USp(2N)$ SQCD with an antisymmetric hypermultiplet and of the $U(N)$ SQCD with two antisymmetric hypermultiplets, for both even and odd rank. In the next subsections we study the action of modules in a unitary quivers.

\subsection{Mirror of quivers: Lagrangian case}

We can indeed generalize the strategies presented so far to quiver theories. The procedure is analogous to that used to derive mirror dualities for SQCD theories: we start from a suitable mirror pair between unitary linear quiver; we then gauge a global symmetry so that on one side it corresponds to the gauging of manifest flavor symmetries, while on the other side corresponds to gauging emergent symmetries producing converter/antisymmetric modules. The result of this procedure is a mirror pair that will relate linear theories with antisymmetric tensors and/or symplectic gauge nodes to non-linear unitary quivers.

\begin{figure}
    \centering
    \includegraphics[width=1\linewidth]{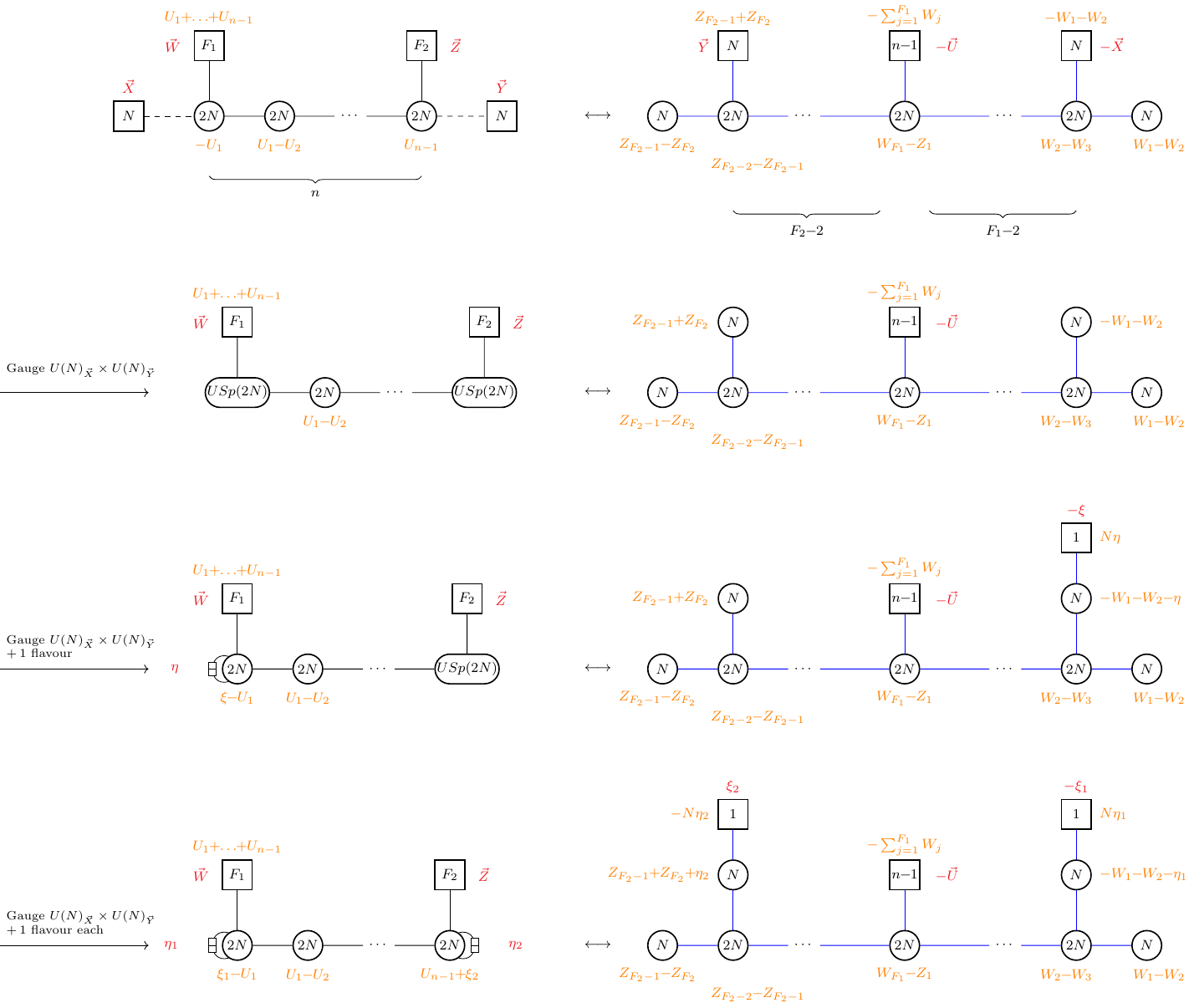}
    \caption{In the first row, a mirror duality between two linear unitary quivers is displayed. On the left-hand side, a linear quiver features two $T_{[2^N]}[U(2N)]$ tails with emergent $U(N)$ symmetries, which appear as manifest flavor symmetries on the right-hand side. In the second row, gauging the two $U(N)$ symmetries produces two converter modules, yielding the mirror dual of the linear quiver with $USp(2N)$ gauge nodes at both ends. In the third row, gauging one $U(N)$ symmetry with an additional flavor and the other without produces an antisymmetric module and a converter module; this leads to the mirror dual of the linear quiver with an antisymmetric hypermultiplet on the first node and a $USp(2N)$ node at the end. In the fourth row, gauging both $U(N)$ symmetries, each with one additional flavor, produces two antisymmetric modules, resulting in the mirror dual of the linear quiver with an antisymmetric hypermultiplet on both the first and last nodes.}
    \label{fig: quiverduality}
\end{figure}

As a representative example, let us consider the mirror pair between two unitary linear quivers reported in the first line of Figure \ref{fig: quiverduality}. On the r.h.s.~we can gauge $U(N)$ flavor symmetries to obtain a non-linear unitary quiver. This corresponds on the l.h.s.~to the gauging of emergent $U(N)$ symmetries, that produce converter modules. By doing that we obtain the mirror duality in the second line of Figure \ref{fig: quiverduality}. If we instead add fundamental hypers to the newly gauged $U(N)$ symmetries, we obtain antisymmetric modules for $U(2N)$ groups, for example, leading to the duality in the third line of Figure \ref{fig: quiverduality}.

Indeed this simple example can be generalized further. There are two basic assumptions in the chosen example that we now comment. First, we can produce a linear quiver with $USp$ nodes or antisymmetric tensors that are overbalanced. Indeed, for special values of the number of flavors and/or of the ranks one can have a balanced theory with emergent topological symmetries, however these are not captured by the results in Figure \ref{fig: quiverduality}. Nonetheless, these cases can be derived by our strategy and this point will be commented in Section \ref{sec: balancedcase}. The second assumption is that the starting mirror pair is between linear quivers. This assumption can be relaxed, ultimately leading to mirror dualities involving non-Lagrangian, or more precisely, quasi-Lagrangian theories on at least one side of the duality. These are constructed from a collection of Lagrangian theories by performing the diagonal gauging of emergent symmetries, a description that is meaningful only in the IR. We discuss this situation in the next subsection.

\subsection{New mirror dualities of quivers: non-Lagrangian case} \label{subsec: non-lagrangian}
In this section we show that our approach allows us to go beyond and find mirror of  more generic quivers with $USp$ gauge nodes and/or with antisymmetric tensors. As we will demonstrate, the mirror theory is in general quasi-Lagrangian, meaning that is it constructed from the diagonal gauging of emergent symmetries of Lagrangian theories and, thus, is a description that is meaningful only in the IR.

As an illustrative example, let us study the problem of find a mirror dual description for a linear quiver consisting of three $USp(2N)$ gauge nodes with $F_1$ flavors for the first gauge node, 1 flavour for the second and $F_2$ flavours for the third gauge node. The amount of flavors for the central $USp$ node is fixed for convenience, but it can be generalized straightforwardly from the discussion below.
Notice that this theory can not be realized using brane setups involving orientifold five-planes, as in the examples proposed in the previous sections.

\begin{figure}
    \centering
    \includegraphics[width=0.9\linewidth]{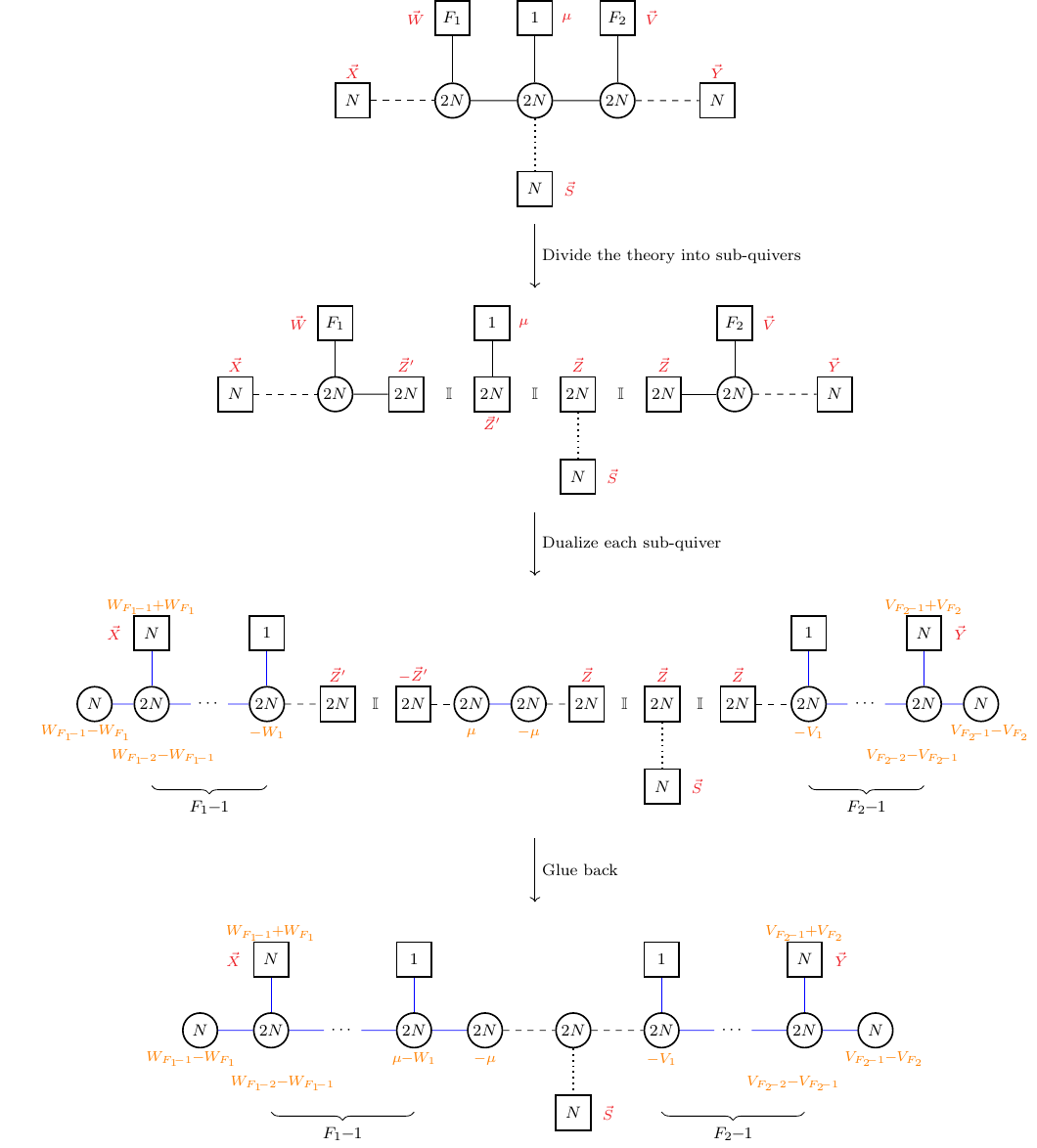}
    \caption{Derivation of the mirror dual of the unitary quiver with three $U(2N)$ gauge nodes, each attached to a $T_{[2^N]}[U(2N)]$ tail. The theory is reported in the first line; notice that the FI parameters of the three $U(2N)$ nodes come from the contact terms of the  $T_{[2^N]}[U(2N)]$ tails.  We decompose the theory into sub-quivers in the second line by ungauging the central $U(2N)$ symmetry, where $\mathbb{I}$ denotes the identification of the $U(2N)$ symmetries to be gauged back at the end. We then dualize each sub-quiver in the third line. Finally, implementing the identity wall and gauging back the central $U(2N)$ symmetry yields the quasi-Lagrangian mirror dual in the last line.}
    \label{fig: mirror_3usp}
\end{figure}

To construct such theory we can start from a unitary quiver composed of three $U(2N)$ gauge nodes with $F_1$ flavors for the first gauge node, 1 flavour for the second and $F_2$ flavours for the third gauge node, and we attach to each of these nodes a $T_{[2^N]}[U(2N)]$ theory, obtaining the first quiver in Figure \ref{fig: mirror_3usp}. Notice that the resulting quiver is not linear and a Lagrangian mirror dual is not expected. However we know, using the results presented in Section \ref{sec: uspgood_converter} and summarized in \eqref{eq: recapconverter}, that if we gauge the $U(N)$ emergent symmetries on the $T_{[2^N]}[U(2N)]$ tails they become converter modules with the effect of transforming the three $U(2N)$ gauge nodes into $USp(2N)$.

Even though the mirror dual of this theory is not known, we can still proceed to dualize it piecewise, following the logic of the dualization algorithm of \cite{Comi:2022aqo}.
We then chop this theory into two building blocks by ungauging the central $U(2N)$ gauge symmetry, as in the second line of Figure \ref{fig: mirror_3usp}. We then obtain two $T_{[2^N]}[U(2N)]$ theories with the $U(2N)$ global symmetry gauged with the addition of $2N+F_1$ flavors on the left and $2N+F_2$ flavors on the right. These two blocks are glued together via the diagonal gauging of a $U(2N)$ global symmetry with the addition of an extra $T_{[2^N]}[U(2N)]$ theory and a hypermultiplet in the fundamental representation of $U(2N)$.

The two building blocks are then linear unitary quivers and they can be dualized using for example the strategy of \cite{Comi:2022aqo} or any other equivalent dualization procedure. The fundamental hypermultiplet of the central node is dualised as well, while the central $T_{[2^N]}[U(2N)]$ is left untouched. The result of the dualization is given by linear quiver that are characterized by a $T[U(2N)]$ tail, that in the third line of Figure \ref{fig: mirror_3usp} is depicted in short as a dashed line connecting two $U(2N)$ global symmetries. We then restore the $U(2N)$ gauge symmetry frozen at the first step, which now implied the diagonal gauging of the $U(2N)$ symmetry arising from the two $T[U(2N)]$ theories and the $U(2N)$ symmetry of the $T_{[2^N]}[U(2N)]$ block. The result is the last quiver in Figure \ref{fig: mirror_3usp}. Notice that the resulting theory is quasi-Lagrangian as it contains a diagonal gauging of emergent symmetries\footnote{When gluing the building blocks, whenever a global symmetry of a $T_\rho[U(M)]$ theory (denoted by a dashed line) is gauged, it must be assigned the measure corresponding to the branch it acts upon, following the conventions of Section~\ref{sec:notation}: $\Delta^{\rm HB}$ for the Higgs branch and $\Delta^{\rm CB}$ for the Coulomb branch. Since each $T_\rho[U(M)]$ theory features one symmetry of each type, a dashed line always connects a node that has to be gauged with $\Delta^{\rm HB}$ to one that has to be gauged with $\Delta^{\rm CB}$. The appropriate measure for a given node is determined by the hypermultiplets charged under it: black hypermultiplets require $\Delta^{\rm HB}$, while blue ones require $\Delta^{\rm CB}$.}.

\begin{figure}[]
    \centering
    \includegraphics[width=\linewidth]{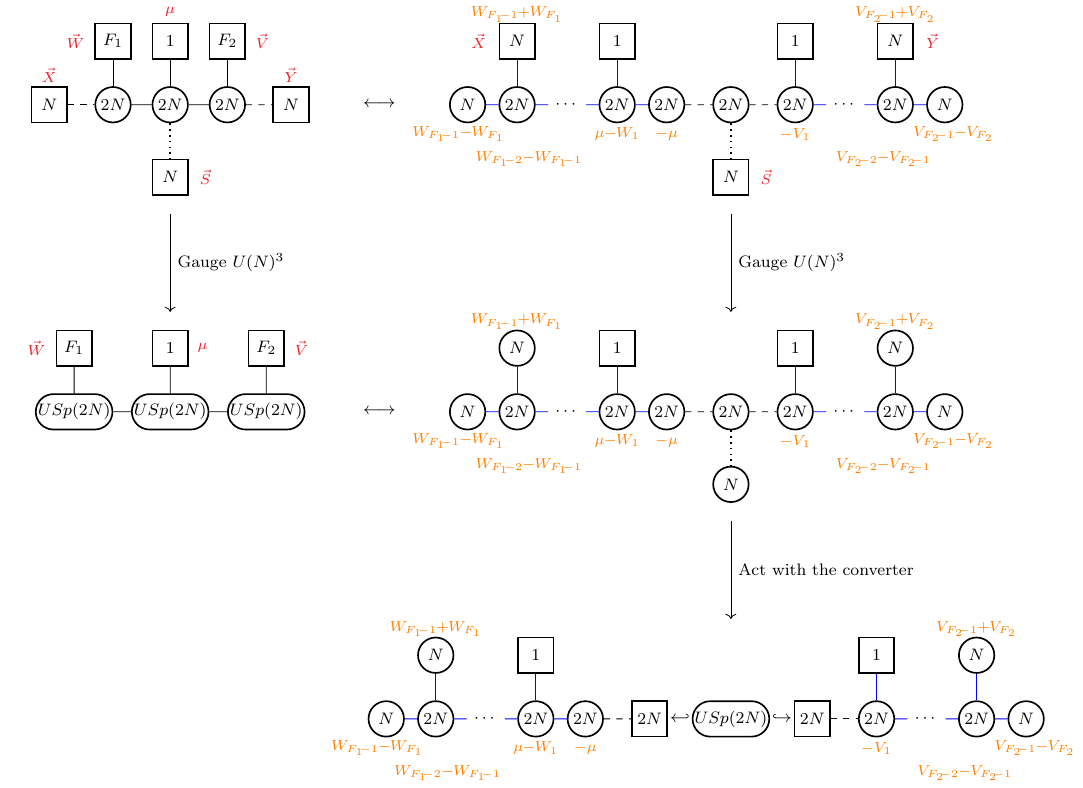}
    \caption{Starting from the mirror duality of Figure \ref{fig: mirror_3usp}, reported in the first row, we gauge the three $U(N)$ global symmetries, obtaining the mirror duality in the second row. This yields the linear quiver with three $USp(2N)$ gauge nodes and its quasi-Lagrangian mirror dual. In the last row, we let the converter module, consisting of the central $T_{[2^N]}[U(2N)]$ theory with its $U(N)$ symmetry gauged, act on the central $U(2N)$ gauge node, converting it into $USp(2N)$. The resulting mirror theory consists of two unitary linear quivers glued by diagonally gauging the $USp(2N)$ subgroup of the $U(2N)$ symmetries of the two $T[U(2N)]$ theories.}
    \label{fig: mirror_3usp_final}
\end{figure}

So far the duality relates two theories with only unitary gauge nodes, which we report again in the first line of Figure \ref{fig: mirror_3usp_final}. To obtain the theory with three $USp(2N)$ gauge nodes, we simply gauge the three $U(N)$ global symmetries; from the perspective of the mirror theory, two of these are manifest flavor symmetries, while the third is the global symmetry of the central $T_{[2^N]}[U(2N)]$ theory. The result is the duality in the second line of Figure \ref{fig: mirror_3usp_final}. Notice that the resulting duality relates a theory with $USp$ gauge nodes to a linear quasi-Lagrangian quiver that contains as a sort of building block, a theory composed of two $T[U(2N)]$ theories and a $T_{[2^N]}[U(2N)]$, with gauged global symmetries. The resulting theory can be interpreted as a generalized quiver, similar to those  appearing from the class-S construction of \cite{Gaiotto:2009we,Benini:2010uu}, in which a non-Lagrangian building block is coupled to ordinary gauge nodes and matter. The central building block, given by two $T[U(2N)]$ theories and a $T_{[2^N]}[U(2N)]$ theory with their $U(2N)$ symmetries diagonally gauged, coincides with the mirror of a circle compactification of a class-S theory, namely the 6d $\mathcal{N}=(2,0)$ $\mathfrak{su}(2N)$ theory on a sphere with two full punctures and one $[2^N]$ puncture.

But we can also rewrite the result by noticing the the $T_{[2^N]}[U(2N)]$ theory with gauged $U(N)$ global symmetry is the converter module and thus we can let it act and convert the central $U(2N)$ gauge group to $USp(2N)$.
The result is a theory that consist of the gluing of two unitary linear quivers through the diagonal gauging of the $USp(2N)$ subgroup of the emergent $U(2N)$ symmetries arising from the $T[U(2N)]$ tails, as reported in the last line of Figure \ref{fig: mirror_3usp_final}.

\begin{figure}[]
    \centering
    \includegraphics[width=0.85\linewidth]{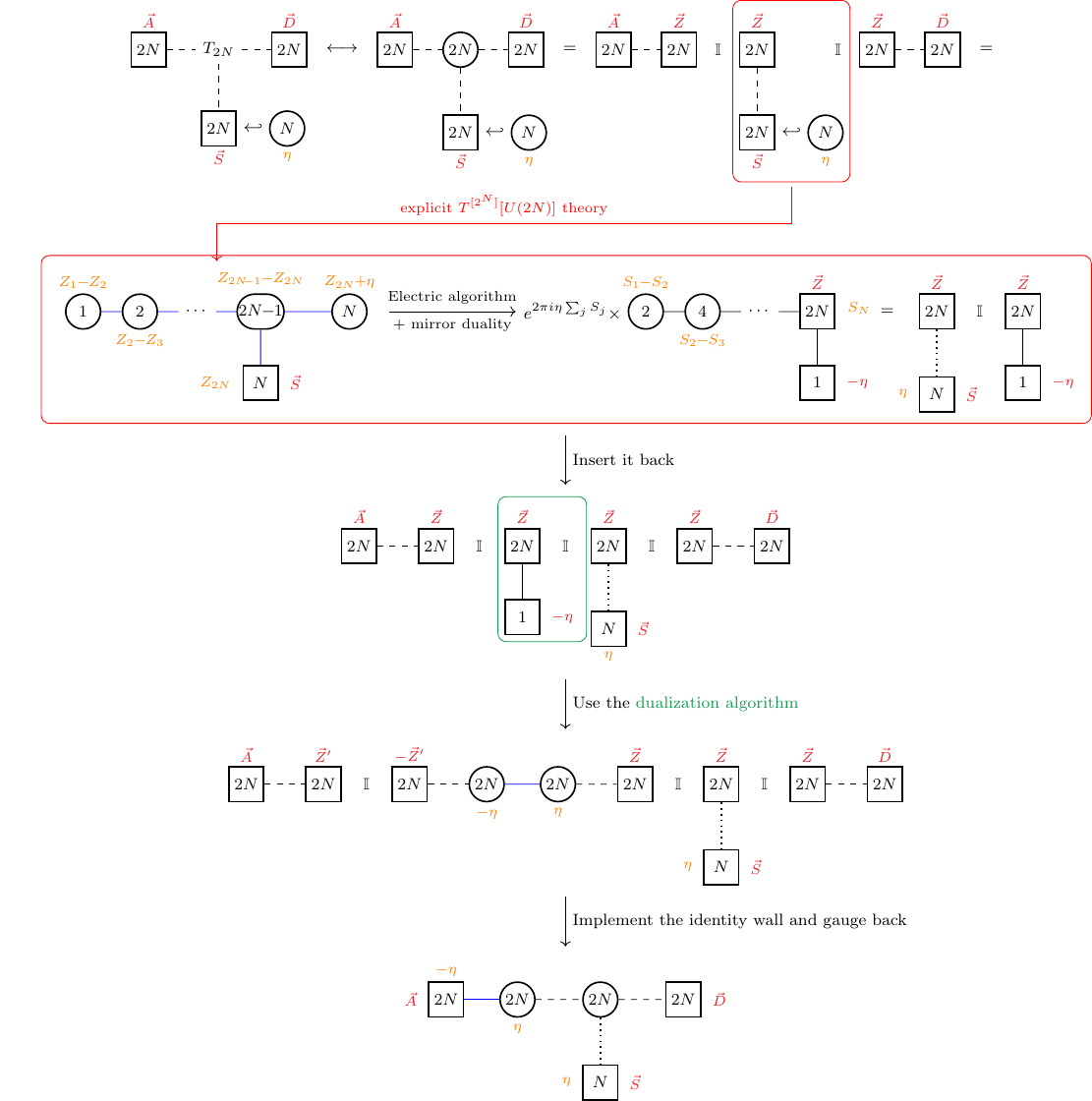}
    \caption{Rewriting of the $T_{2N}$ theory with a $U(N)$ subgroup of one of its $U(2N)$ symmetries gauged. Starting from its mirror description, three $T[U(2N)]$ theories with their $U(2N)$ symmetries diagonally gauged, we divide the theory into blocks in the first row. We then show the UV completion of the red block, in which the $U(N)$ gauging is realized as an HB gauging in the second row. Applying the electric dualization algorithm and mirror symmetry yields a $T_{[2^N]}[U(2N)]$ theory, together with a fundamental hypermultiplet. Inserting this result back into the theory of the first row gives the third row, where we dualize the green block, connecting $U(2N)_{\vec{Z}'}$ to $U(2N)_{\vec{Z}}$, using the local dualization algorithm obtaining the theory in the fourth row. Finally, we implement the identity wall and gauge back in the last row.}
    \label{manipulationT2N}
\end{figure}

\begin{figure}[]
    \centering
    \includegraphics[width=0.75\linewidth]{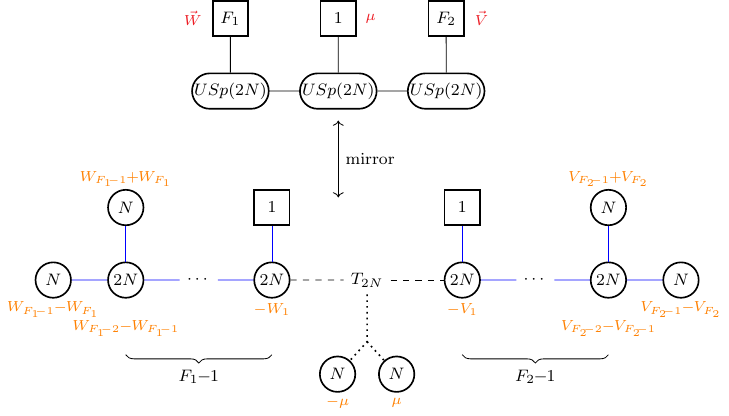}
    \caption{Mirror duality for the linear quiver with three $USp(2N)$ gauge nodes from Figure \ref{fig: mirror_3usp_final}, rewritten using the manipulation in Figure \ref{manipulationT2N}. The central building block is the $T_{2N}$ theory, whose three $U(2N)$ symmetries are all gauged: two are gauged with the $U(2N)$ nodes at the ends of the two unitary tails, and the third is gauged through its $U(N)\times U(N)$ subgroup.}
    \label{mirrorthreeuspT2nversion}
\end{figure}

We can further manipulate the mirror duality of Figure \ref{fig: mirror_3usp_final} in order to see the appearance of the circle compactification of the $T_{2N}$ theory \cite{Gaiotto:2009we,Benini:2010uu}. We use the manipulation of Figure
\ref{manipulationT2N}. 
In particular we start from a $T_{2N}$ theory with a $U(N)$ subgroup of one of its $U(2N)$ global symmetries gauged, reported in the first line of Figure \ref{manipulationT2N}. Our notation for the $T_{2N}$ theory is chosen to explicitly highlight its three $U(2N)$ global flavor symmetries. Since $T_{2N}$ is inherently a non-Lagrangian theory, it is useful to consider its mirror dual. This dual theory admits a Lagrangian description, which is constructed via the diagonal gauging of a common Higgs branch symmetry associated with three $T[U(2N)]$ tails. In the first line we divide the theory into blocks, and study the red block. In particular we write on the left of the second line of Figure \ref{manipulationT2N} its UV completion in which the $U(N)$ gauging is an HB gauging. Note that the theory is ugly since the $U(N)$ gauge node sees $2N-1<2N$ flavours. We can then apply the electric dualization algorithm and mirror the interacting theory that is left after the application of the algorithm. The result is reported on the right in the second line of Figure \ref{manipulationT2N}. We then insert back the theory in the original theory of the first line of Figure \ref{manipulationT2N}. We then use the local dualization algorithm on the block that is highlighted in green in the third line of Figure \ref{manipulationT2N} and implement the identity-wall to obtain the result in the last line of Figure \ref{manipulationT2N}. 
Thanks to this manipulation we can rewrite the mirror duality of Figure \ref{fig: mirror_3usp_final} as reported in Figure \ref{mirrorthreeuspT2nversion}.

\begin{figure}[]
    \centering
    \includegraphics[width=0.75\linewidth]{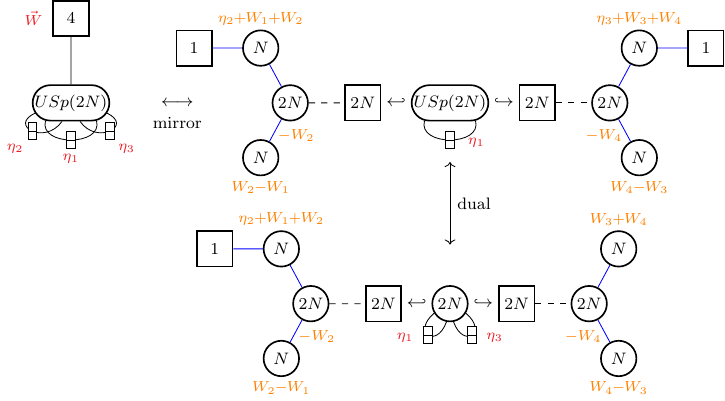}
    \caption{Mirror duality for the $USp(2N)$ theory with four flavours and three hypermultiplets in the antisymmetric representation. The second line shows an equivalent quasi-Lagrangian description, where the central $U(2N)$ gauge node carries two antisymmetric hypermultiplets.}
    \label{fig:extraexample}
\end{figure}

Indeed this construction can be generalized further to produce similar quasi-Lagrangian quivers that are dual to more generic quivers with $USp$ gauge nodes and/or with antisymmetric tensors.

As a further example of the techniques introduced in this section, in Figure~\ref{fig:extraexample} we report the mirror dual of the $USp(2N)$ theory with four flavors and three antisymmetric hypermultiplets. Also in this case the mirror theory is quasi-Lagrangian. Moreover, it admits a second, equivalent quasi-Lagrangian description, reported in the second line of Figure~\ref{fig:extraexample}, in which the central $USp(2N)$ node with an antisymmetric hypermultiplet is replaced by a $U(2N)$ node with two antisymmetric hypermultiplets.

We conclude this section with an observation regarding the structural nature of the modules employed. Our converter and antisymmetric modules can be formally identified with specific $T_\rho[G]$ theories: they correspond to $T_{[2^N]}[SU(2N)]$ in the even rank case and $T_{[2^N,1]}[SU(2N+1)]$ in the odd rank case. Consequently, these objects are ubiquitous in the mirror duals of the 3d reduction of $\mathfrak{su}(N)$ Class $\mathcal{S}$ theories.
This identification facilitates the direct application of these tools to the study of specific global symmetry gaugings within the Class $\mathcal{S}$ framework. The mirror duals in this broader context will predominantly be non-Lagrangian theories.

\section{Balanced theories and emergent global symmetries} \label{sec: balancedcase}
In this section we will reconsider some of the examples discussed in the previous section in the limiting case where the electric theory in the mirror duality is balanced, which corresponds to cases where there is an enhacement of the topological symmetry.

So far the strategy employed in Section \ref{sec: uspgood_converter}, \ref{sec: un_antimodule} and \ref{sec: quiverexamples}, has been to start from a mirror pair of good linear unitary quivers, then gauge emergent symmetries. In this section we begin to study the interplay between a possible badness (or uglyness) in the starting unitary quiver and the gauging of emergent symmetries. 

It turns out that mirror dualities of balanced quivers arises from cases where the initial unitary quiver is an ugly theory\footnote{We say that a theory is ugly when its IR physics is described by a good interacting theory and a free sector.}. 
We will then systematically recover many expected dualities, motivated by stringy construction, with a purely field theoretical strategy.

In this section we focus only in the special case where the starting unitary theory is ugly, while in Section \ref{sec: badusp} we will turn our attention to the situation where the starting theory is bad.

\subsection{Balanced SQCD}
We now study the various SQCD theories considered in the previous sections in the balanced limit.

\begin{figure}
    \centering
    \includegraphics[width=.8\linewidth]{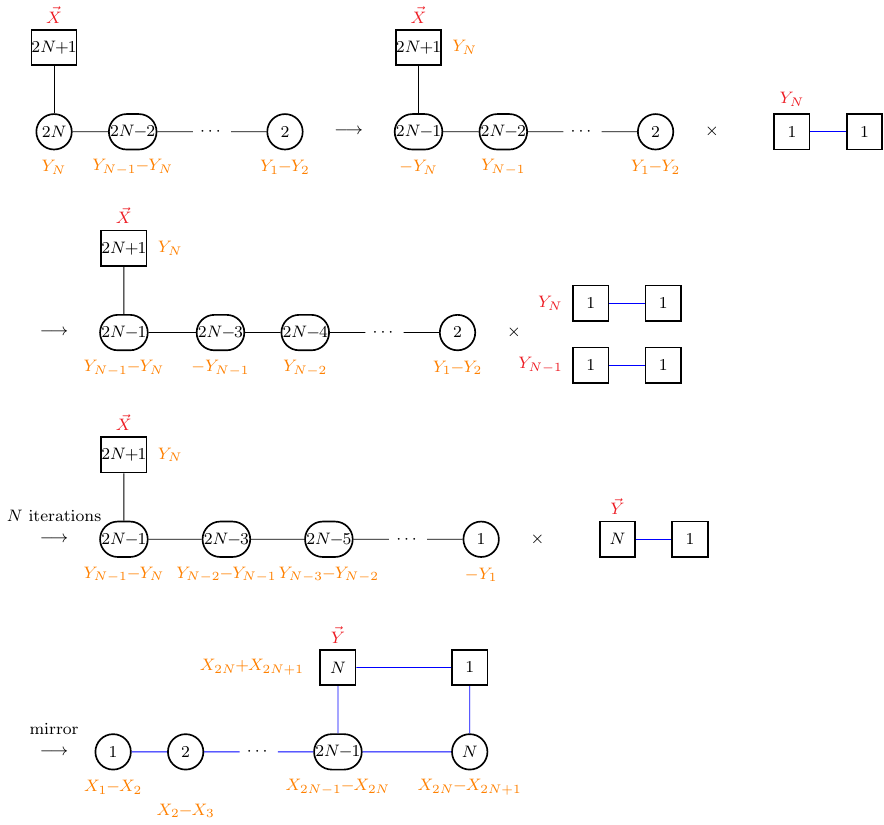}
    \caption{Iterative dualization of the ugly quiver under study. At each step, we apply the duality in \eqref{eq: uglyduality_reference} to the ugly gauge node, which lowers its rank by one, produces a free hypermultiplet, and shifts the FI parameters. After $N$ iterations, all gauge nodes are balanced and we obtain $N$ free hypermultiplets. In the last line, we take the mirror dual of the resulting good linear quiver.}
    \label{fig: usp_balanced_mirror}
\end{figure}

As a first example we derive the mirror dual of the balanced $USp(2N)$ SQCD, that is with $F=2N+1$ flavors, as
depicted in the second line of Figure \ref{fig: uspgood_mirror}. 
The procedure to derive this mirror duality follows precisely the same strategy as in the good case in Section \ref{sec: uspgood_converter}. This means that we consider first a linear quiver given by a $U(2N)$ gauge node with a $T^{[2^N]}[U(2N)]$ tail, on the top-left corner of Figure \ref{fig: usp_balanced_mirror}, knowing that gauging the emergent $U(N)$ symmetry has the effect of converting the $U(2N)$ group into $USp(2N)$, providing the desired SQCD. 
The important difference w.r.t.~the over--balanced case is that the starting linear unitary quiver, in the top-left corner of Figure \ref{fig: usp_balanced_mirror}, is an ugly theory since the $U(2N)$ gauge node sees $4N-1$ flavors\footnote{Notice that having an ugly node does not imply in general that the theory as a whole is ugly, in the sense that it can be described as a good theory times free twisted hypers. It is however true in this example and in all the other examples considered later on.}. This theory therefore does not admit a mirror dual in the standard sense. Since the theory is ugly, we expect to be able to describe it in the IR as a good interacting theory times a free sector of hypermultiplets. If one finds the correct good interacting theory that describes the ugly theory in the IR, then we can take its mirror-dual and find a mirror description for the ugly theory.
This procedure is effectively implemented by iteratively applying the following duality (obtained setting $F=2N-1$ in \eqref{eq:bad_sqcd}):
\begin{equation} \label{eq: uglyduality_reference}
    \includegraphics[width=.5\textwidth]{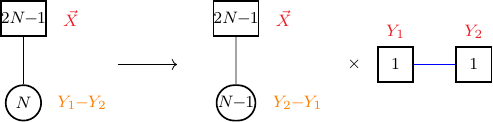}
\end{equation}

\begin{figure}
    \centering
    \includegraphics[width=.8\linewidth]{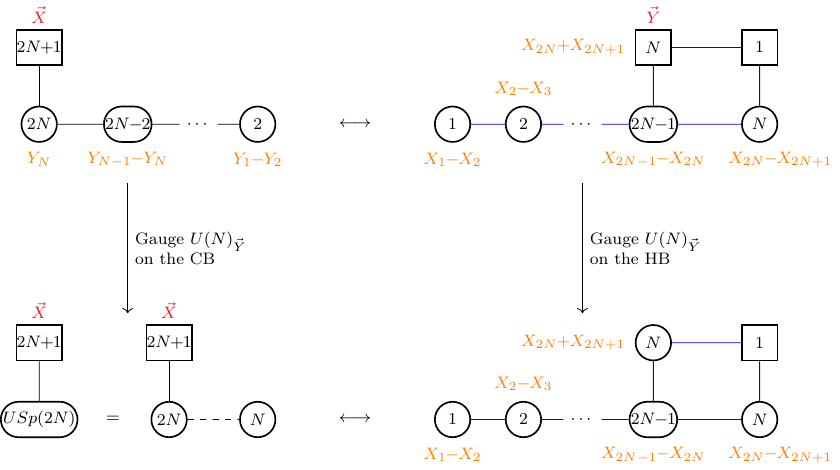}
    \caption{Derivation of the mirror dual of balanced $USp(2N)$ SQCD with $F = 2N+1$ flavors. In the first row, the linear unitary quiver on the left-hand side is ugly, as the $U(2N)$ gauge node sees $4N-1$ flavors. Its ``mirror description" on the right-hand side (derived in Figure~\ref{fig: usp_balanced_mirror}) consists of a good linear unitary quiver together with a free sector of hypermultiplets, depicted as a solid line connecting two square flavor nodes. In the second row, gauging the $U(N)$ symmetry generates a converter module on the left-hand side, turning the $U(2N)$ node into $USp(2N)$. On the right-hand side, the gauged $U(N)$ symmetry also acts on the free sector, yielding the mirror dual of the balanced $USp(2N)$ SQCD.}
    \label{fig: usp_balanced_final}
\end{figure}

To better explain this procedure, let us apply it to the precise theory in interest, starting from the top-left corner of Figure \ref{fig: usp_balanced_mirror}. At the first step we simply dualize the $U(2N)$ gauge node using the duality in \eqref{eq: uglyduality_reference}, notice that as its rank lowers by one, the $U(2N-2)$ gauge node becomes ugly since it now sees $4N-5$ fundamental hypers. We then dualize this node using \eqref{eq: uglyduality_reference}, which has the effect of making the following gauge node $U(2N-4)$ ugly. We iterate this procedure until the resulting theory is good, meaning that all the nodes are balanced. The precise result can be found by keeping track carefully of the FI parameters, that change after each dualization due to the BF coupling in \eqref{eq: uglyduality_reference}, and also enter in the charge of the free hypers dictating how they transform under the topological symmetry of the initial theory. 
The final step is to perform mirror duality on the resulting good theory to find the mirror dual of the starting ugly theory. This mirror duality is reported in the first line of Figure \ref{fig: usp_balanced_final}.

We then consider the ``mirror duality" depicted in the first line of Figure \ref{fig: usp_balanced_final} and proceed by gauging the $U(N)$ global symmetry. On the l.h.s.~this symmetry is emergent on the CB and it corresponds to the action of the converter theory of Section \ref{sec: uspgood_converter}, thus landing on the balanced $USp(2N)$ SQCD as a result. On the r.h.s.~the symmetry is instead manifest and, most importantly, it acts also on the free sector. By gauging this symmetry we land on the mirror duality in the second line of Figure \ref{fig: usp_balanced_final}, which is the correct mirror duality for the balanced $USp(2N)$ SQCD.

This procedure shows the interplay between the converter module and a starting ugly theory. 
In a similar way, we can apply this same strategy to the other SQCD theories considered in the previous sections. Specifically, for $U(2N)$ and $U(2N+1)$ SQCD with one antisymmetric hypermultiplet, this procedure yields the mirror duals in the balanced case (the resulting dualities are shown in the second and fourth rows of Figure~\ref{fig: antsyimm_mirgood}). 

\begin{figure}[h!]
    \centering
    \includegraphics[width=1.15\linewidth]{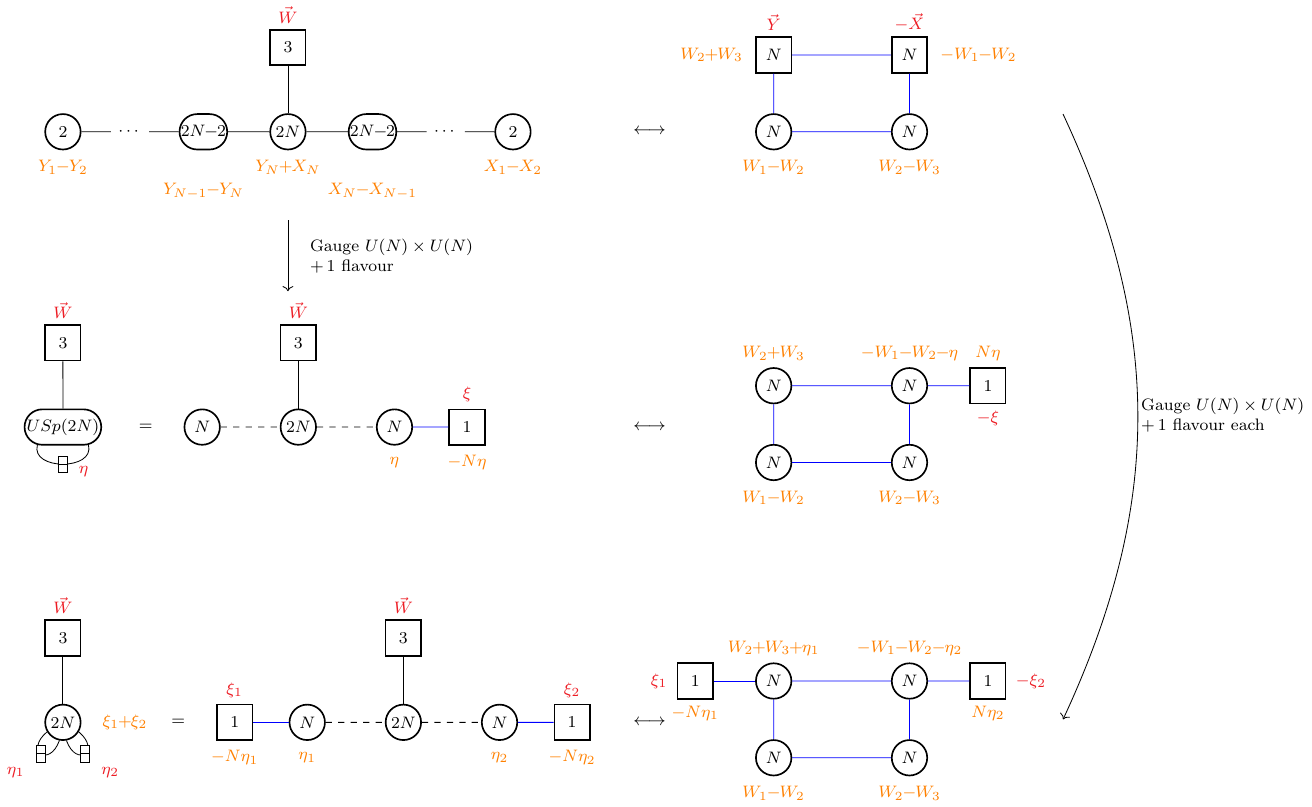}
    \caption{In the first row we report a ``mirror duality'' between an ugly linear unitary quiver and a good circular quiver with a free sector of hypermultiplets is displayed. In the second row, gauging both $U(N)$ symmetries, with one of them coupled to an additional flavor, produces a converter module and an antisymmetric module, leading to the mirror dual of balanced $USp(2N)$ SQCD with an antisymmetric hypermultiplet. In the third row, gauging both $U(N)$ symmetries, each coupled to an additional flavor, produces two antisymmetric modules, yielding the mirror dual of balanced $U(2N)$ SQCD with two antisymmetric hypermultiplets.}
    \label{fig: usp+anti_balanced}
\end{figure}

\begin{figure}[h!]
    \centering
    \includegraphics[width=\linewidth]{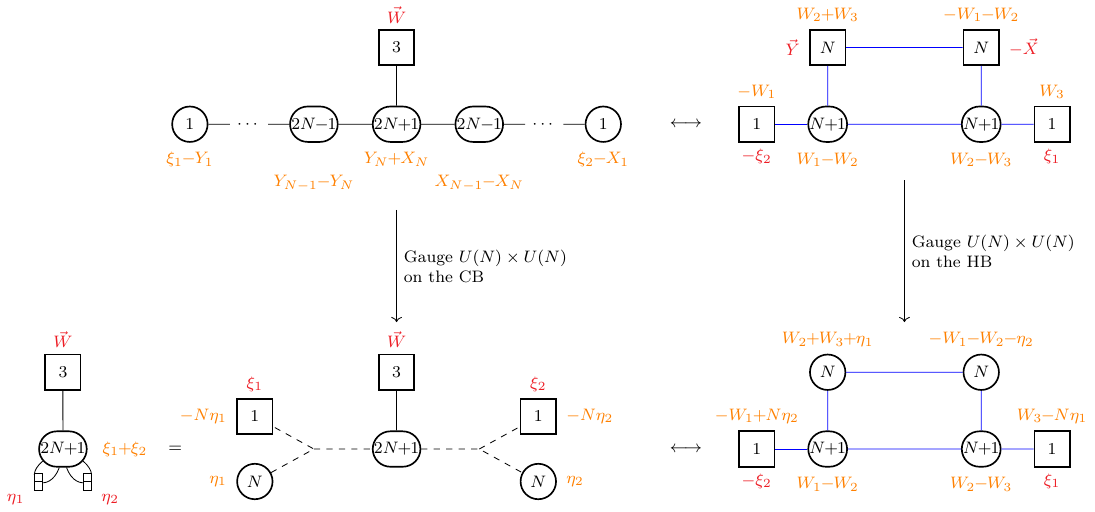}
    \caption{In the first line we report the mirror duality for the ugly unitary quiver obtained by attaching two $T_{[2^N,1]}[U(2N+1)]$ tails to a $U(2N+1)$ gauge node with three flavours. In the second line we gauge the two $U(N)$ symmetries of the tails which act as two antisymmetric modules. In this way we obtain the mirror duality of $U(2N+1)$ SQCD with three flavours and two antisymmetric hypermultiplets.}
    \label{fig: U2N+1+2anti_balanced}
\end{figure}

For $USp(2N)$ SQCD with one antisymmetric hypermultiplet and for $U(2N)$ SQCD with two antisymmetric hypermultiplets, the derivations are reported in Figures~\ref{fig: usp+anti_balanced}. We display both the mirror duality between the initial unitary quivers and the final duality obtained via gauging. The case of $U(2N+1)$ SQCD with two antisymmetric hypermultiplets is treated analogously and is reported in Figure~\ref{fig: U2N+1+2anti_balanced}.

\clearpage
\subsection{Balanced theories and moduli spaces of instantons} 

\begin{figure}
    \centering
    \includegraphics[width=\linewidth]{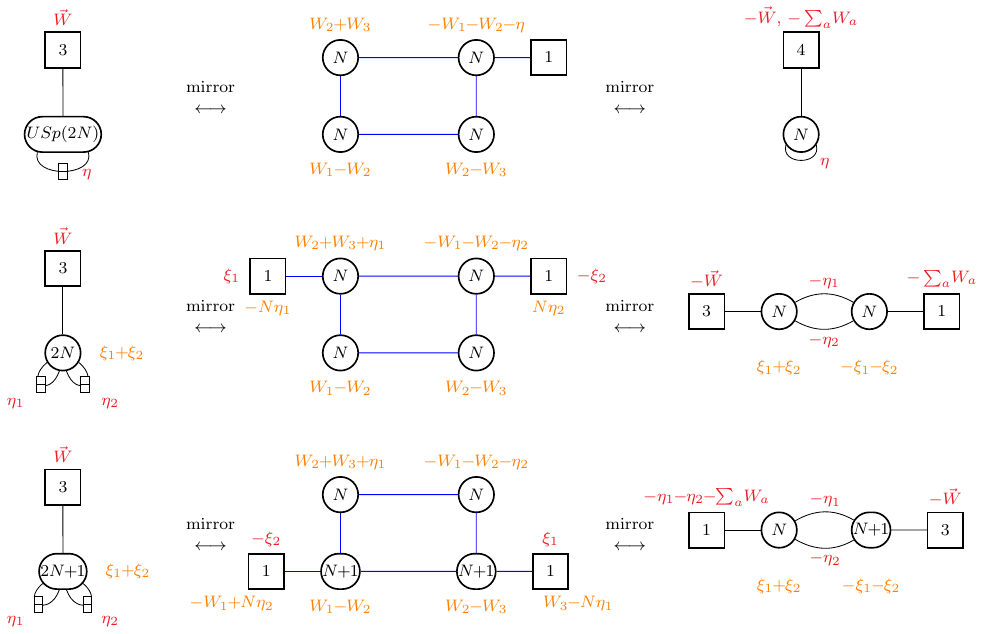}
    \caption{Web of dualities for balanced SQCD theories with antisymmetric matter. In each row, the theory on the left is mirror dual to the unitary circular quiver in the middle. This mirror dualities are the ones derived in Figures~\ref{fig: usp+anti_balanced} and~\ref{fig: U2N+1+2anti_balanced}. These unitary circular quiver in turn admits a second mirror description given by the theory on the right. In the first row, $USp(2N)$ SQCD with three flavours and one antisymmetric hypermultiplet is dual to $U(N)$ SQCD with four flavours and one adjoint hypermultiplet. In the second and third rows, $U(2N)$ and $U(2N+1)$ SQCD with three flavours and two antisymmetric hypermultiplets are dual to two-node circular quivers. The dualities between the leftmost and rightmost theories are "electric", as explained in the main text.}
    \label{fig: electric_instanton_dualities}
\end{figure}

Let us now focus on some examples from the previous subsection, that are the mirror of the balanced $USp(2N)$ antisymmetric SQCD and of the $U(N)$ SQCD with two antisymmetric hypermultiplets. 
Notice that the mirror dual description is a unitary circular quiver and, as so, they admit an alternative mirror description which is a unitary circular quiver. This mirror description can be found by studying $\mathcal{S}$-duality for Hanany-Witten \cite{Hanany:1996ie} Type IIB brane setups where the D3 branes are placed on a circle, or alternatively they can be found using a purely field theoretical strategy in analogy with the linear case \cite{Comi:2026lcj}.
This web of dualities is depicted in Figure \ref{fig: electric_instanton_dualities}.

We stress that the dualities between the leftmost and rightmost theories are ``electric'', rather than ``mirror'', in the sense that they map flavor to flavor symmetries and topological to topological symmetries, without exchanging them. In these ``electric" dualities global symmetries map in an intricate way. Let us consider for example the first duality in Figure \ref{fig: electric_instanton_dualities}, which is between two SQCD theories, the global symmetries are:
\begin{equation}
\begin{split}
    &\text{$U(N)$ adjoint SQCD with 4 flavors:} \quad SU(4) \times U(1)_{\text{adj}} \times U(1)_{\text{top}} \\
    &\text{$USp(2N)$ antisymmetric SQCD with 3 flavors:} \quad SO(6) \times U(1)_{\text{anti}} \times U(1)_{\text{emergent}} 
\end{split}
\end{equation}
Where in the $USp(2N)$ SQCD there is an emergent $U(1)$ symmetry in the IR. Notice that the agreement between the global symmetries is possible due to the isomorphisms between $SU(4) \cong SO(6)$. In the second and third dualities in Figure \ref{fig: electric_instanton_dualities} the global symmetries are given by:
\begin{equation}
\begin{split}
    &\text{$U(N)$ with two anti and 3 flavors:} \quad \left[ SU(3) \times SU(2)_{\text{anti}} \times U(1) \right]_{\text{flav}} \times U(1)_{\text{top}} \times U(1)_{\text{emergent}} \\
    &\text{Two nodes circular quiver:} \quad \left[ SU(3) \times U(1) \times SU(2)_{\text{baryonic}} \right]_{\text{flavor}} \times \left[ U(1) \times U(1) \right]_{\text{top}}
\end{split}
\end{equation}
In contrast with the previous case, no exceptional isomorphism between groups is needed here.
In these dualities the flavor symmetries map to each other while the topological symmetry and the emergent $U(1)$ symmetry map to the topological symmetry of the circular quiver.

These three electric dualities have a natural interpretation in terms of instanton moduli spaces. In string theory, the theories in Figure~\ref{fig: electric_instanton_dualities} arise on the worldvolume of $K$-D2 branes, where $K$ is the instanton number. For $SU(4)$ instantons the D2-branes probe 4 D6-branes that can wrap a $\mathbb{C}^2/\mathbb{Z}_n$ singularity, while for $SO(6)$ instantons they probe 6 D6-branes with a parallel orientifold and possibly wrapping the $\mathbb{C}^2/\mathbb{Z}_n$ singularity. On the worldvolume of the D2-branes there is a 3d $\mathcal{N}=4$ quiver theory whose Higgs branch describe moduli spaces of $SU(4)$ or $SO(6)$ instantons \cite{Witten:1995gx,Douglas:1995bn,Douglas:1996sw,Dey:2013fea,Cremonesi:2014xha}. By virtue of the isomorphism $SU(4) \cong SO(6)$, the corresponding instanton moduli spaces, hence the Higgs branches, must coincide; our electric dualities promote this geometric matching to proper IR dualities between two theories.

To make this explicit, consider the first duality in Figure~\ref{fig: electric_instanton_dualities}. Both theories are constructed as moduli spaces of instantons on flat space $\mathbb{C}^2/\mathbb{Z}_1 \equiv \mathbb{C}^2$ \cite{Atiyah:1978ri}, so that the equivalence is the following.
\begin{equation}
\begin{split}
    &\text{$U(N)$ adjoint SQCD with $4$ flavors: $N$ $SU(4)$ instantons on $\mathbb{C}^2$,} \\
    &\text{$USp(2N)$ antisymmetric SQCD with $3$ flavors: $N$ $SO(6)$ instantons on $\mathbb{C}^2$,}
\end{split}
\end{equation}
which coincide since $SU(4) \cong SO(6)$.

This observation can be generalized further. We can predict that the quivers corresponding to $SU(4)$ and $SO(6)$ instantons are dual provided that the geometric data coincide.
Namely, the matching requires that we are indeed describing the same number of instantons $K$ on the same geometry $\mathbb{C}^2/\mathbb{Z}_n$, with the same holonomy data. The holonomy is specified by choosing a partition of $4$ or a D-partition of $6$ (where every even number appears even times). The matching of these partitions is done by matching the commutant of the $SU(2)$ embedded in $SU(4)$ or $SO(6)$. Namely the correspondence is:
\begin{equation}
    [1^4] \leftrightarrow [1^6] \qquad [2,1^2] \leftrightarrow [2^2,1^2] \qquad [2^2] \leftrightarrow [3,1^3] \qquad [3,1] \leftrightarrow [3^2] 
\end{equation}
Also the number of D2-branes, giving the instanton number, they have to split on the $\mathbb{C}^2/\mathbb{Z}_n$ orbifold, which is dictated by a partition of $K$. 
Following \cite{Dey:2013fea}, the most generic quivers take the form shown below, where these data are encoded in the gauge and flavor ranks $K_i$ and $N_i$:
\begin{figure}[H]
    \centering
    \includegraphics[width=1\linewidth]{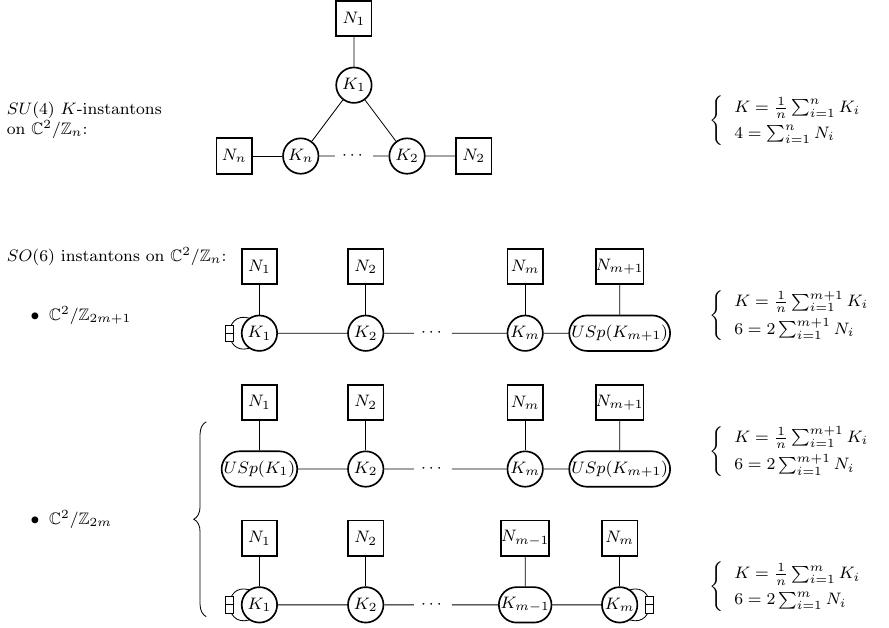}
    \caption{Quiver theories whose Higgs branch is the moduli space of $SU(4)$ instantons (top) and $SO(6)$ instantons (bottom) on $\mathbb{C}^2/\mathbb{Z}_n$, following \cite{Dey:2013fea}. The instanton number $K$ and the holonomies at infinity are encoded in the gauge ranks $K_i$ and in the flavour ranks $N_i$, subject to the constraints shown next to each quiver. For $SO(6)$ instantons the quiver depends on the parity of $n$. Two quivers describing $SU(4)$ and $SO(6)$ instantons with the same instanton data are expected to be dual, as a consequence of the isomorphism $SU(4)\cong SO(6)$.}
    \label{eq: instanondualities_reference}
\end{figure}
The first duality in Figure \ref{fig: electric_instanton_dualities} represents the case of $\mathbb{C}^2/\mathbb{Z}_1 \equiv \mathbb{C}^2$, while the other two represent cases of $\mathbb{C}^2/\mathbb{Z}_2$. We can then generalize this further by looking at examples where the theory describing $SO(6)$ instantons are more generic quiver theories.

\begin{figure}
    \centering
    \includegraphics[width=\linewidth]{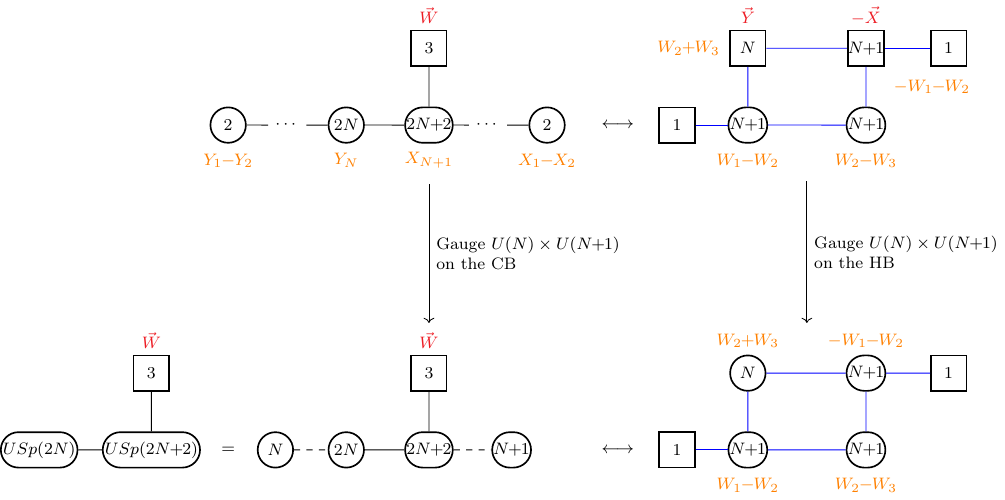}
    \caption{Derivation of the mirror dual of the balanced $USp(2N)\times USp(2N+2)$ quiver with three flavours on the $USp(2N+2)$ node. In the first row, the linear unitary quiver on the left-hand side is ugly, as the $U(2N+2)$ gauge node sees $4N+3$ flavours. Its mirror description on the right-hand side consists of a good quiver together with a free sector of hypermultiplets. In the second row, gauging the $U(N)\times U(N+1)$ symmetry produces two converter modules on the left-hand side, turning the $U(2N)$ and $U(2N+2)$ nodes into $USp(2N)$ and $USp(2N+2)$. On the right-hand side, the gauged symmetries act also on the free sector, and we obtain a unitary circular quiver.}
    \label{fig: instanton_example1}
\end{figure}

As an example, we can study balanced theories with two $USp(2N)$ gauge groups. As in the previous subsection, we aim to start from linear unitary quivers constructed using the converter module of Section \ref{sec: uspgood_converter}, that are ugly theories. For example we can start from the quiver theory in the top-left corner of Figure \ref{fig: instanton_example1}. This theory is ugly, which can be noticed by the fact that the $U(2N+2)$ node sees $4N+3$ flavors in total. By running the iterative dualization using the duality in \eqref{eq: uglyduality_reference} and performing the mirror dual of the result, we obtain the quiver on the top-right corner of Figure \ref{fig: instanton_example1}. We can now gauge the $U(N)$ and $U(N+1)$ global symmetries such that on the l.h.s.~we obtain the $USp$ converter and obtain the quiver with two $USp$ gauge nodes. On the r.h.s.~we instead simply gauge flavor symmetries that importantly act also on the free sector. The result is the duality between the $USp \times USp$ quiver and the circular unitary quiver in the second line of Figure \ref{fig: instanton_example1}.

\begin{figure}
    \centering
    \includegraphics[width=.9\linewidth]{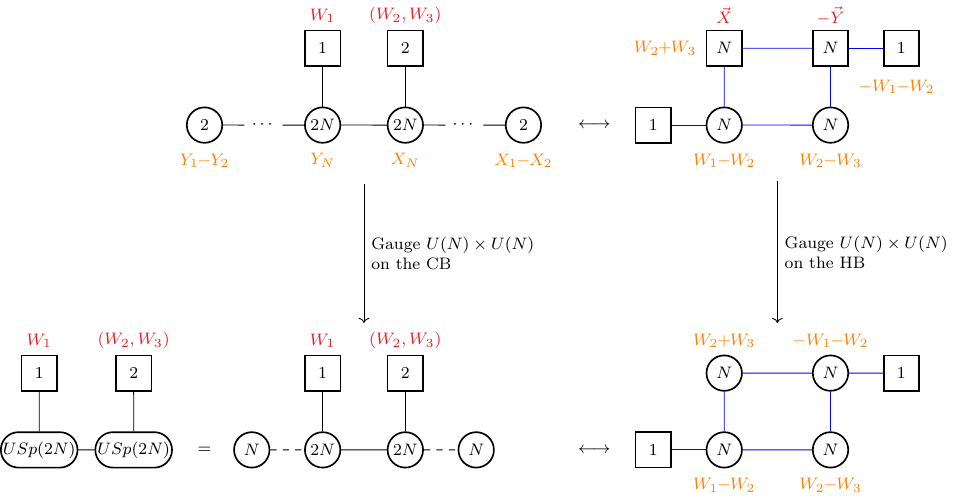}
    \caption{Derivation of the mirror dual of the balanced $USp(2N)\times USp(2N)$ quiver with one flavour on the first node and two flavours on the second. In the first row, the linear unitary quiver on the left-hand side is ugly, as the first $U(2N)$ gauge node sees $4N-1$ flavours, and its mirror description on the right-hand side contains a free sector of hypermultiplets. In the second row, gauging the $U(N)\times U(N)$ symmetry produces two converter modules on the left-hand side, while on the right-hand side it acts also on the free sector, yielding a unitary circular quiver.}
    \label{fig: instanton_example2}
\end{figure}

Similarly, we can study a case where both the $USp$ nodes have flavors, whose derivation is analogous and reported in Figure \ref{fig: instanton_example2}

\begin{figure}
    \centering
    \includegraphics[width=\linewidth]{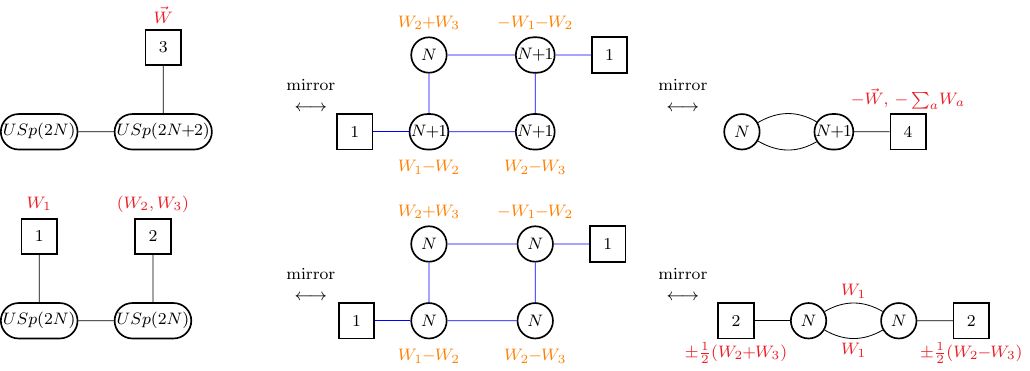}
    \caption{Electric dualities for balanced symplectic quivers. In each row, the $USp\times USp$ quiver on the left is mirror dual to the unitary circular quiver in the middle, derived in Figures \ref{fig: instanton_example1} and \ref{fig: instanton_example2}, which in turn is mirror dual to the two-node circular quiver on the right. In the first row, the $SO(6)$ flavour symmetry of the symplectic quiver maps to the $SU(4)$ flavour symmetry of the circular quiver. In the second row, the $SO(4)\times SO(2)$ flavour symmetry maps to $SU(2)\times SU(2)$, together with the $SU(2)$ rotating the two bifundamental hypermultiplets. With the parametrization shown, the dualities hold without additional contact terms.}
    \label{fig: instanton_electricex2}
\end{figure}

All in all, we have derived two dualities relating symplectic theories with unitary circular quivers. We can then mirror-dualize the unitary circular quiver to obtain electric dualities, as reported in Figure \ref{fig: instanton_electricex2}. Both these dualities can be interpreted in terms of moduli spaces of $SU(4)/SO(6)$ instantons and, referring to Figure \ref{eq: instanondualities_reference}, we can observe the coherent mapping of the instanton number and holonomies. It is worth discussing the map of the global symmetries, as it is quite non-trivial. In the first duality shown in Figure~\ref{fig: instanton_electricex2}, the symplectic quiver has an $SO(6) \times SU(2)$ flavor symmetry, where the $SU(2)$ factor rotates the bifundamental hypermultiplet. Correspondingly, the circular quiver has an $SU(4) \times SU(2)$ flavor symmetry, where the $SU(2)$ is the baryonic symmetry. For the two full global symmetries to match, the duality implies that the symplectic theory develops an emergent $U(1) \times U(1)$ topological symmetry in the IR, which maps to the manifest $U(1) \times U(1)$ topological symmetry of the circular quiver. In the second example, the flavor symmetry of the symplectic theory is $SO(4) \times SO(2) \times SU(2)$, whereas that of the circular quiver is $SU(2)^3 \times U(1)$, which is consistent with the isomorphism $SO(4) \cong SU(2) \times SU(2)$ and $U(1) \cong SO(2) $. Also in this case, we predict an emergent $U(1) \times U(1)$ topological symmetry on the symplectic side mapping to the topological symmetry of the circular quiver.

Many more dualities can be derived in a similar spirit. We point out a series of observation. First, we observe by a simple algebraic analysis, that not all the dualities predicted by $SU(4) \cong SO(6)$ isomorphisms can be derived with this strategy. The reason is that a large number of good circular unitary quivers that can be interpreted as describing $SU(4)$ instantons, are expected to be dual to theories with underbalanced $USp$ nodes. It is worth to mention that the underbalancing of $USp$ nodes inside larger quivers does not necessarily imply that the theory possesses monopole operators violating the unitarity bound. It would be interesting to further study these examples by analyzing these symplectic theories. All in all, the conservative statement is that any linear quiver with a $USp$ or unitary node with an antisymmetric nodes at the extremities, in the balanced regimes and with 3 total number of flavors, it is electric-dual to a unitary circular quiver by means of a $SU(4) \cong SO(6)$ duality and they can be derived using the strategy described in this section, namely starting from ugly linear unitary theories.
In the next section we expand this analysis to balanced theories that can not be interpreted as describing the moduli space of instantons.

\subsection{More balanced examples: doubling of topological symmetries}

In this subsection we study more examples of balanced quivers with $USp(2N)$ gauge nodes, with a particular focus on a phenomena where the balancing of a $USp(2N)$ gauge nodes causes the doubling of the emergent symmetry.

\begin{figure}
    \centering
    \includegraphics[width=\linewidth]{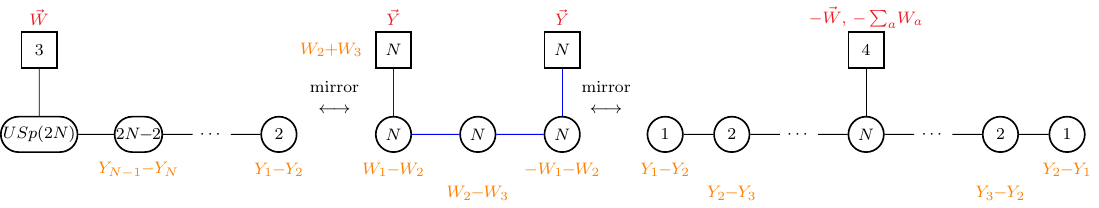}
    \caption{Triality involving the balanced $USp(2N)$ node with three flavours attached to a $T_{[2^N]}[U(2N)]$ tail, obtained from the first row of Figure \ref{fig: usp+anti_balanced} by gauging only one of the two $U(N)$ symmetries. The first duality is the mirror dual derived with the converter module, in which the two $U(N)$ flavour nodes carry the same parameters $\vec{Y}$. The second duality is the standard mirror symmetry of the resulting linear quiver. The SO(6) flavour symmetry of the first theory maps to the SU(4) flavour symmetry of the last one.}
    \label{fig: balancedquivertriality}
\end{figure}

\begin{figure}
    \centering
    \includegraphics[width=\linewidth]{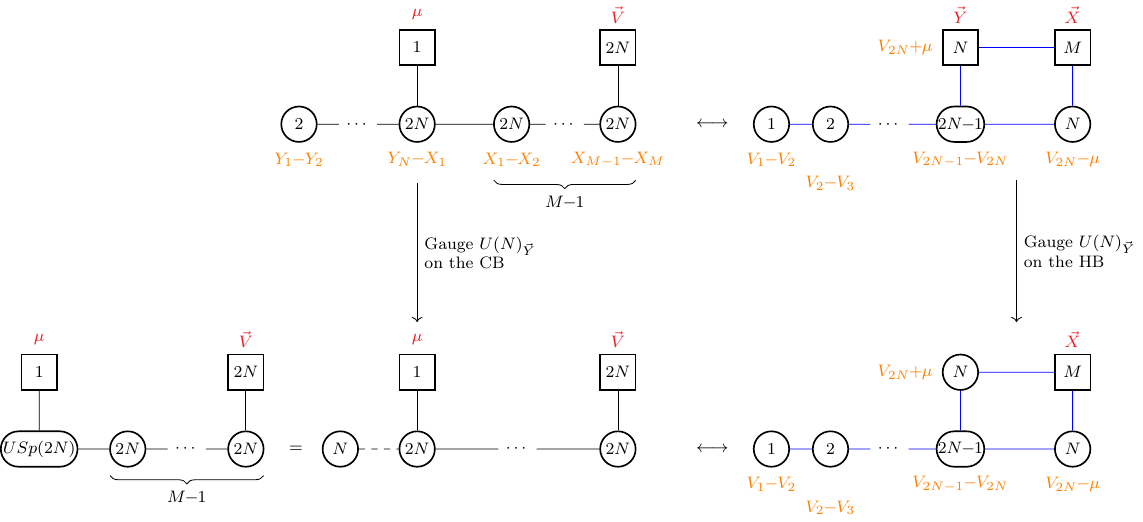}
    \caption{Derivation of the mirror dual of a linear quiver of $U(2N)$ gauge nodes terminating with a balanced $USp(2N)$ node with one flavour. In the first row, the linear unitary quiver on the left-hand side is ugly, as the $U(2N)$ gauge node attached to the $T_{[2^N]}[U(2N)]$ tail sees $4N-1$ flavours. Its mirror description on the right-hand side contains a free sector of hypermultiplets. In the second row, gauging a $U(N)$ symmetry produces a converter module on the left-hand side, turning the $U(2N)$ node into $USp(2N)$. On the right-hand side the gauged symmetry acts also on the free sector, producing a bifurcated tail.}
    \label{fig: doubling_ex1}
\end{figure}

A first class of examples that we propose consists of dualities similar in spirit to those presented in the previous subsection, namely they are all subtly hiding the $SU(4) \cong SO(6)$ isomorphism, but that are not related to moduli spaces of instantons. Let us consider concretely one example, where we start again from the mirror pair in the first line of Figure \ref{fig: usp+anti_balanced} between the ugly quiver on the l.h.s.~and its mirror description with a free sector on the r.h.s. Starting from this theory we decide to gauge only one of the two $U(N)$ global symmetries with the effect of converting the $U(2N)$ node into $USp(2N)$, but we do not gauge the second $U(N)$, thus remaining with a linear quiver given by a $T_{[2^N]}[U(2N)]$ theory with the $U(2N)$ manifest symmetry gauged as $USp(2N)$ with 3 flavors. In the mirror theory we are gauging a manifest $U(N)$ flavor symmetry acting on the free sector, thus obtaining a linear quiver with three $U(N)$ gauge nodes. Indeed the final linear quiver can be dualized in a ``standard" way so that we obtain a triality that is given in Figure \ref{fig: balancedquivertriality}. The duality relating the first and last quivers maps the $SO(6)$ flavor symmetry into the $SU(4)$ flavor symmetry. A peculiar property that we observe is that in the first theory in Figure \ref{fig: balancedquivertriality} there is an emergent $U(N)$ topological symmetry arising from the balanced tail, however the dual frames show that a second $U(N)$ topological symmetry is expected to emerge in the IR, with no Cartan subgroup visible already in the UV. As so, one should understand that the mathematical identity between the partition functions is valid only in for special values of the real parameters.
In short, we can simply notice that the balancing of the $USp$ gauge node is doubling the enhancement of the topological symmetry from the naive $SU(N)$ to a $S[U(N)\times U(N)]$ emergent symmetry. We now aim to study further this phenomena with more examples.
We can obtain many more similar dualities by starting from other examples in the previous subsections and by proceeding analogously.
The next example consists in considering a linear quiver given by a sequence of $U(2N)$ gauge nodes terminating with a $USp(2N)$ node, with a suitable number of flavors such that all the nodes of the theory are balanced. This theory can be constructed starting from the linear unitary quiver in the top-left corner of Figure \ref{fig: doubling_ex1}

We apply the usual strategy. The starting theory is ugly, as the $U(2N)$ gauge node sees $4N-1$ fundamental hypers. We then dualize iteratively the theory using the duality in \eqref{eq: uglyduality_reference}. We thus obtain a mirror theory, reported in the top-right corner of Figure \ref{fig: doubling_ex1}. We then gauge the $U(N)$ emergent symmetry, such that on the l.h.s.~we convert the $U(2N)$ gauge node into $USp(2N)$, while on the r.h.s.~we are gauging a flavor symmetry acting also on the free sector. Finally, we recover the duality in the second line of Figure \ref{fig: doubling_ex1}. Notice the peculiar feature that the topological symmetry emerging on the balanced tail of unitary nodes is double from $U(M)$ to $S[U(M)\times U(M)]$, due to the $USp(2N)$ gauge node being balanced.

\begin{figure}
    \centering
    \includegraphics[width=.8\linewidth]{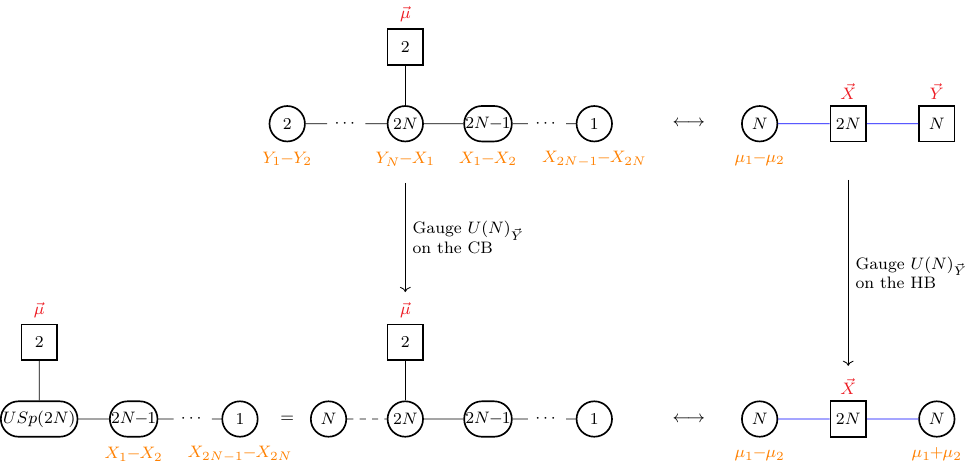}
    \caption{Derivation of the mirror dual of the $T[U(2N)]$ quiver whose $U(2N)$ flavour symmetry is gauged as $USp(2N)$ with two flavours. In the first row, the linear unitary quiver on the left-hand side is ugly, and its ''mirror'' description on the right-hand side,  contains a free sector of hypermultiplets. In the second row, gauging the emergent $U(N)$ symmetry yields a mirror duality between the linear quiver with unitary nodes and a $USp(2N)$ node, and two copies of balanced $U(N)$ SQCD.}
    \label{fig: doubling_ex2}
\end{figure}

As a last example we consider a linear quiver given by a $T[SU(2N)]$ theory whose $SU(2N)$ flavor symmetry is gauged as $USp(2N)$ with 2 flavors. To obtain its mirror dual we start from the unitary linear quiver on the top-left corner of Figure \ref{fig: doubling_ex2}.
The theory is ugly, we then dualize it using \eqref{eq: uglyduality_reference} to obtain the mirror theory in the top-right corner of Figure \ref{fig: doubling_ex2}. By gauging the emergent $U(N)$ symmetry we obtain the mirror duality in the second line of Figure \ref{fig: doubling_ex2}. Notice that the result is a mirror duality relating the linear quiver with unitary and a $USp$ gauge node to two copies of the balanced $U(N)$ SQCD.

\section{The bad \texorpdfstring{$USp(2N)$}{USp(2N)} SQCD}
\label{sec: badusp}

So far, the strategy introduced in Section~\ref{sec: uspgood_converter} has been applied to good theories (Sections~\ref{sec: uspgood_converter}--\ref{sec: quiverexamples}) and balanced theories (Section~\ref{sec: balancedcase}). In all these cases, the starting point was a mirror duality between unitary quivers, where gauging a unitary symmetry induced the appearance of converter and antisymmetric modules.

\begin{figure}[]
\centering
\includegraphics[width=.7\linewidth]{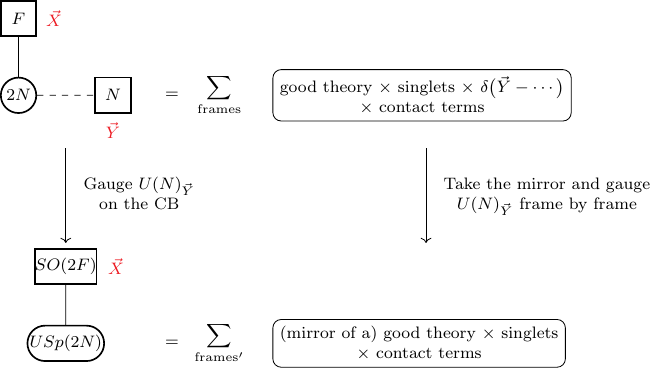}
\caption{Strategy to compute the partition function of the bad $USp(2N)$ SQCD,
$F\le 2N$. The starting
unitary quiver is bad, and the electric algorithm of
Section~\ref{sec:brokenbad} writes its partition function as a sum of frames. On
the l.h.s.\ the gauging of $U(N)_{\vec Y}$ acts as the converter module turning $U(2N)$ into $USp(2N)$. On the r.h.s.\
the same gauging is performed frame by frame. The resulting frames contain no
delta function.}
\label{fig:bad-strategy}
\end{figure}

In this section, we turn our attention to the bad regime, focusing specifically on the unitary electric quiver depicted in the top-left corner of Figure~\ref{fig:bad-strategy}. Upon gauging a $U(N)$ symmetry on its Coulomb branch, this electric theory flows to $USp(2N)$ SQCD with $F$ flavours, shown in the bottom-left corner of Figure~\ref{fig:bad-strategy}. Depending on the number of flavours, we distinguish three regimes: for $F \ge 2N+2$, the starting electric quiver is good, admits a unitary mirror dual, and flows upon gauging to the good $USp(2N)$ SQCD of Section~\ref{sec: uspgood_converter}; for $F = 2N+1$, it is ugly, still possesses a unitary mirror dual, and lands on the balanced $USp(2N)$ SQCD of Section~\ref{sec: balancedcase}. Conversely, for $F \le 2N$, the starting unitary quiver becomes bad and a standard mirror dual is no longer available; nevertheless, gauging the $U(N)$ symmetry still yields $USp(2N)$ SQCD with $F \le 2N$ flavours, which is bad as well. Note that the $USp(2N)$ theory is good for $F > 2N$ and bad for $F \le 2N$, thus exhibiting a similar IR behaviour as the initial unitary quiver. Studying this bad regime is the focus of the present section.
Although a standard mirror dual is unavailable when the starting quiver is bad, its $S^3_b$ partition function can still be written exactly as a sum of frames, each containing a good theory, by applying the electric algorithm reviewed in Section~\ref{sec:brokenbad}. This underpins the modified strategy summarized in Figure~\ref{fig:bad-strategy}. Recall that obtaining $USp(2N)$ SQCD from the electric quiver requires gauging the $U(N)_{\vec Y}$ symmetry, which is realized as a topological symmetry on the electric side. To implement this gauging in the bad regime, we first apply the electric algorithm to the unitary quiver. This yields a sum of frames, each consisting of a good theory, a set of singlets, and possibly Dirac delta functions involving the $\vec Y$ parameters. Within each frame, we then take the mirror dual of the good theory so that this $U(N)_{\vec Y}$ symmetry becomes a manifest flavour symmetry. Finally, we gauge $U(N)_{\vec Y}$ frame by frame with the measure $\Delta^{\rm CB}_N(\vec Y;m)$, as depicted in Figure~\ref{fig:bad-strategy}.

The main novelty with respect to previous sections is that the gauging now acts on a \emph{distribution}, rather than on an ordinary function.\footnote{More precisely, this is not the first time that we gauge a distribution: the converter module arises from gauging a $U(2N)$ symmetry of a broken theory, whose partition function is also a distribution. However, this is the first time that we gauge the partition function of a bad, rather than broken, theory.} This leads to three main consequences that we will encounter in the examples below. First, the Dirac delta functions freeze some of the parameters $\vec Y$, so that only the remaining ones are effectively gauged. Second, frames related by the Weyl group of $U(N)_{\vec Y}$ give the same contribution to the integral and can thus be identified, cancelling (part of) the $1/N!$ Weyl factor in the measure. Finally, the singlets charged under $U(N)_{\vec Y}$ either become matter fields for the newly gauged nodes or cancel against the vector multiplet contribution in $\Delta^{\rm CB}_N(\vec Y;m)$. A first example of this mechanism has already appeared in Section~\ref{sec: uspgood_converter}, in the derivation of the converter module~\eqref{eq: converter}.

There is an important difference compared to the case of bad $U(N)$ SQCD discussed in Section~\ref{sec:brokenbad}. There, the frames associated with a monopole VEV carry a $\delta$ function involving the FI parameter, leaving only a single frame free of such constraints. For $USp(2N)$ SQCD, by contrast, we obtain a sum of frames without any $\delta$ functions, as none survive once $U(N)_{\vec Y}$ is gauged in the sum of frames.

Before turning to the explicit examples, let us recall that the badness of $USp(2N)$ SQCD with $F$ flavours is controlled by the $R$-charge of the bare monopole $V_0$ with magnetic flux $(1,0,\dots,0)$, which for canonical $\mathcal{N}=4$ $R$-charges is $R[V_0]=F-2N$. 
The good/bad regime is dictated by wether $R[V_0]$ satisfies or not the unitarity bound $R[V_0] \geq 1/2$, where saturating the unitarity bound implies that the monopole becomes free and the theory is said to be ugly.
Since in this case $R[V_0]$ is an integer, there is no ugly regime: the theory is good for $F\ge 2N+1$ (balanced at $F=2N+1$) and bad for $F\le 2N$~\cite{Gaiotto:2008ak,Assel:2018exy}. We therefore measure the badness by
\begin{equation}\label{eq:bad-b}
  b \equiv 1-R[V_0] = 2N-F+1\,,
\end{equation}
which is strictly positive precisely in the bad regime.

Although a precise dictionary between the vacua of a bad theory and the frames appearing in its partition function is not available, the Coulomb branch analysis of~\cite{Assel:2018exy} indicates which features to expect and motivates our choice of examples. We organise the rest of the section as follows. In Subsection~\ref{sec:bad-F2N}, we begin with the $b=1$ case, $F=2N$, whose Coulomb branch exhibits two maximally singular points exchanged by the $\mathbb{Z}_2$ parity; correspondingly, we find a pair of frames mapped into each other by this symmetry. As the number of flavours is lowered, the structure depends on the parity of $F$. As a representative of the odd case $F<2N$, we consider $USp(4)$ with $3$ flavours (Subsection~\ref{sec:bad-usp4F3}), where we expect frames consisting of balanced $USp(2)$ SQCD with an emergent topological symmetry, together with free twisted hypermultiplets. We indeed recover these frames, alongside additional ones in which operators of vanishing $R$-charge acquire a VEV. For even $F<2N$, we consider $USp(6)$ with $4$ flavours (Subsection~\ref{sec:bad-usp6F4}), where the two $\mathbb{Z}_2$-related frames of the $F=2N$ case are expected to reappear together with free twisted hypermultiplets. In Section~\ref{sec:bad-evil}, we examine pure $USp(2N)$ SYM, whose Coulomb branch is smooth, and recover the partition function of $N$ free twisted hypermultiplets.
Finally, at $m=iQ/4$ (that is the $\mathcal{N}=4$ R-charge assignment) the partition function of $\mathcal{N}=4$ $USp(2N)$ with $F$ flavours coincides with that of an $\mathcal{N}=2$ $USp(2N)$ theory with $2F$ fundamental chirals, and therefore obeys the identity of van de Bult~\cite{vandeBult:2007} encoding Aharony duality~\cite{Aharony:1997gp}. In Section~\ref{sec:bad-symmetric} we compare our bad theories with this identity.
\subsection{\texorpdfstring{$USp(2N)$}{USp(2N)} with 2N flavours}
\label{sec:bad-F2N}
\begin{figure}
\centering
\includegraphics[width=\textwidth]{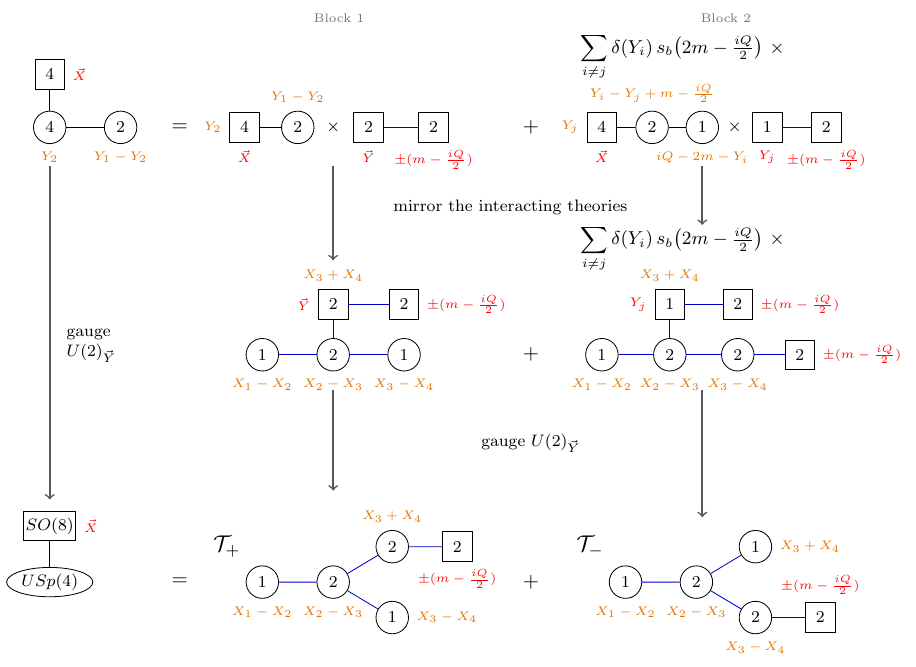}
\caption{Derivation of the partition function of $USp(4)$ with $4$ flavours. On the left, gauging $U(2)_{\vec Y}$ on the Coulomb branch of the bad starting quiver yields $USp(4)$ with $4$ flavours. On the right, the same gauging is performed on the sum of frames obtained by applying the electric algorithm to the bad theory in the top-left corner, which we organise into two blocks. Block~1 consists of a single frame, given by $U(2)$ with $4$ flavours and $4$ free twisted hypermultiplets. Block~2 contains two frames, exchanged by the Weyl group of $U(2)_{\vec Y}$, each given by a linear quiver, 2 free twisted hypermultiplets, and a delta function acting on the $\vec Y$ parameters. 
With $\pm (m-\frac{iQ}{2})$ we mean that one flavour has parameter $m-\frac{iQ}{2}$ and the other one has parameter $-m+\frac{iQ}{2}$.
In the first step, we take the mirror dual of the good interacting theory in each frame. In the second step, gauging $U(2)_{\vec Y}$ acts separately on the two blocks: in Block~1 it yields $\mathcal{T}_+$, whereas in Block~2 the two frames give the same contribution, the delta function removes one integral, and we obtain $\mathcal{T}_-$.}
\label{fig:bad-usp4F4}
\end{figure}

We first study the partition function of bad $USp(4)$ SQCD with $4$ flavours and then generalise the analysis to $USp(2N)$ with $2N$ flavours.
The procedure is summarised in Figure \ref{fig:bad-usp4F4}. We start by considering the linear quiver in the upper left corner of Figure \ref{fig:bad-usp4F4}. From the previous sections, we know that gauging the $U(2)$ topological symmetry of the $U(2)$ node induces the appearance of the converter module, which converts $U(4)$ into $USp(4)$ and yields the bad $USp(4)$ SQCD with $4$ flavours, as shown on the left-hand side of Figure \ref{fig:bad-usp4F4}.
We can also notice that the starting unitary theory is bad, since the $U(4)$
node sees $4+2=6<8$ flavours.

We now apply the electric algorithm reviewed in Section~\ref{sec:brokenbad} to the starting quiver. Doing so produces the sum of three frames shown in the top-right corner of Figure~\ref{fig:bad-usp4F4}.
We organise the sum of frames into two blocks: Block~1 consists of a single frame with no $\delta$ function and $4$ free twisted hypermultiplets, whereas Block~2 consists of two frames that are related to each other by the exchange of the parameters $Y_1 \leftrightarrow Y_2$ (i.e.\ by the action of the Weyl group of $U(2)$). Each frame in Block~2 contains an interacting theory, $2$ free twisted hypermultiplets, and a $\delta$ function involving $\vec Y$ parameters.
We take the mirror dual of the interacting theories in each block, as depicted in the second row of Figure~\ref{fig:bad-usp4F4}. In this way, the free twisted hypermultiplets and the matter fields of the mirror quivers are placed on the same footing, they all become hypermultiplets in the mirror description, drawn in blue. Moreover, $U(2)_{\vec Y}$ acts on both of them as a flavour symmetry.
We then proceed to gauge $U(2)_{\vec Y}$. Since we have a sum of frames, the gauging acts separately on each of them. In Block~1, the free twisted hypermultiplets become fundamental matter fields for the newly gauged $U(2)$ node. Notice that although we gauge $U(2)_{\vec Y}$ without FI parameter, contact terms already present in the theory for this $U(2)$ symmetry becomes FI parameter for this newly introduced gauge group in the resulting theory. Altogether, we obtain the theory $\mathcal{T}_+$ shown in the bottom row of Figure~\ref{fig:bad-usp4F4}.

The gauging in Block~2 requires more care. The two frames in Block~2 are exchanged by the Weyl group of $U(2)_{\vec Y}$, and once $U(2)_{\vec Y}$ is gauged they yield the same contribution. The resulting multiplicity of $2$ cancels the $\tfrac{1}{2}$ Weyl factor in the $U(2)$ gauging measure. Moreover, the delta function fixes one of the two $Y$ parameters to zero and removes one of the two integrals, leaving only a $U(1)$ symmetry to be gauged. Upon imposing this $\delta$-function constraint, several fields become massive (in the partition function, this cancellation occurs via the identity $s_b(x)s_b(-x)=1$). In particular, the free twisted hypermultiplets, together with the free chiral multiplet contributing $s_b(2m-iQ/2)$, cancel against contributions from the $\mathcal{N}=4$ vector multiplet introduced by the gauging. The net effect is that we are left with the measure for a $U(1)$ gauging and no remaining free twisted hypermultiplets, as we now show explicitly at the level of the partition function:

{\allowdisplaybreaks
\begin{align}
&\int d\vec Y\,\Delta^{CB}_2(\vec Y;m)\,\mathcal{Z}_{\text{Block 2}}(\vec Y,\vec X)=\nonumber\\
&=\int\frac{dY_1\,dY_2}{2}\,\Delta^{CB}_2(\vec Y;m)\sum_{i\neq j}\delta(Y_i)\,
s_b\big(2m-\tfrac{iQ}{2}\big)\nonumber\\
&\qquad\times s_b\big(m\pm(Y_j+m-\tfrac{iQ}{2})\big)\,
s_b\big(m\pm(Y_i-Y_j+m-\tfrac{iQ}{2})\big)\,e^{2\pi i Y_j\sum_a X_a}\nonumber\\
&\qquad\times\int d\vec u\,\Delta^{HB}_2(\vec u;m)\int dw\,\Delta^{HB}_1(w;m)\,
e^{2\pi i (Y_i-Y_j+m-\frac{iQ}{2})\sum_\alpha u_\alpha}\,e^{2\pi i(iQ-2m-Y_i)w}\nonumber\\
&\qquad\times\prod_{\alpha=1}^2\Big[\prod_{a=1}^4 s_b\big(\tfrac{iQ}{2}-m\pm(u_\alpha-X_a)\big)\;
s_b\big(\tfrac{iQ}{2}-m\pm(u_\alpha-w)\big)\Big]\nonumber\\
&=\int dY\,\Delta^{CB}_1(Y;m)\,e^{2\pi i Y\sum_a X_a}
\int d\vec u\,\Delta^{HB}_2(\vec u;m)\int dw\,\Delta^{HB}_1(w;m)\nonumber\\
&\qquad\times e^{2\pi i (m-\frac{iQ}{2}-Y)\sum_\alpha u_\alpha}\,e^{2\pi i(iQ-2m)w}
\prod_{\alpha=1}^2\Big[\prod_{a=1}^4 s_b\big(\tfrac{iQ}{2}-m\pm(u_\alpha-X_a)\big)\;
s_b\big(\tfrac{iQ}{2}-m\pm(u_\alpha-w)\big)\Big]\,.
\end{align}}
The two terms of the sum give the same contribution, cancelling the Weyl factor $\tfrac12$. Setting $Y_2=0$, $Y_1\equiv Y$, the free twisted hypermultiplets, $s_b(\tfrac{iQ}{2}\pm Y)\,s_b(2m-\tfrac{iQ}{2}\pm Y)$, and the singlet $s_b(2m-\tfrac{iQ}{2})$ cancel against terms in $\Delta^{CB}_2$, leaving only the $U(1)$ measure $\Delta^{CB}_1(Y;m)=s_b(\tfrac{iQ}{2}-2m)$.
Altogether, this reduces the $U(2)$ gauging to a $U(1)$ gauging and yields the theory $\mathcal{T}_-$ shown in the bottom row of Figure~\ref{fig:bad-usp4F4}.
The partition function of the bad $USp(4)$ SQCD with $4$ flavours is thus the
sum of two frames, each given by a good interacting quiver\footnote{Recall that the partition function of a bad theory is divergent. In our result, the frames $\mathcal{T}_\pm$ come with flavour parameters specialised to combinations of $m$ and $iQ$, and precisely this specialisation makes their partition functions divergent. At the level of the integral, this is due to colliding poles that pinch the integration contour, a phenomenon we discuss in Section~\ref{sec:bad-usp4F3}.}.

It is instructive to examine how the $\mathbb{Z}_2$ parity acts on this result. Recall from Section~\ref{sec: uspgood_converter} that the flavour symmetry of $USp(4)$ SQCD with $4$ flavours is $O(8) = SO(8) \rtimes \mathbb{Z}_2$, where the $\mathbb{Z}_2$ parity acts on the real masses by flipping the sign of one of them, say $X_4 \to -X_4$. In the good mirror dual of Figure~\ref{fig: uspgood_mirror}, $\mathbb{Z}_2$ exchanges the two nodes of the bifurcation. In the last row of Figure \ref{fig:bad-usp4F4}, instead, $\mathbb{Z}_2$ exchanges the two frames: each individual frame is $SO(8)$ invariant but not $\mathbb{Z}_2$ invariant, whereas their sum is invariant.\footnote{It is tempting to think of bad $USp(2N)$ SQCD with $2N$ flavours as a discrete analogue of a broken theory, since its frames are related to each other by the action of a global symmetry that is broken by each individual frame. This is coherent with the fact that, since the symmetry involved here is the discrete $\mathbb{Z}_2$, no delta function appears at the level of partition function.}

\begin{figure}[h!]
\centering
\includegraphics[width=0.75\textwidth]{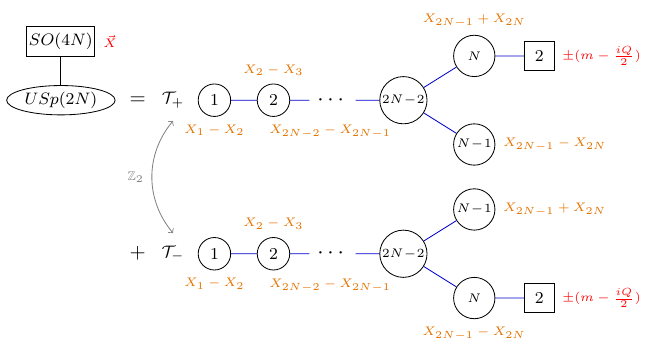}
\caption{The partition function of the bad $USp(2N)$ SQCD with $2N$ flavours
is the sum of two frames, $\mathcal{T}_+$ and $\mathcal{T}_-$. The two
quivers differ only by which node of the fork carries the two flavours. The
gray arrow indicates the action of the $\mathbb{Z}_2$ parity symmetry,
$X_{2N}\to-X_{2N}$, which exchanges the two frames.}
\label{fig:bad-F2N}
\end{figure}

The same computation goes through for higher rank.
We report the result in Figure \ref{fig:bad-F2N}.
Also in this case the $\mathbb{Z}_2$ parity simmetry acts sending $X_F\to -X_F$, thus exchanging the $\mathcal{T}_+$ and $\mathcal{T}_-$ frame, like in the $Usp(4)$ with 4 flavours case.

The moduli space of the bad $USp(2N)$ SQCD has been studied in~\cite{Ferlito:2016grh,Assel:2018exy}. Although a precise relation between the partition function of a bad theory and its moduli space is not yet understood, it is instructive to compare our result with these analyses, since some common features emerge.
Our result can first be compared with~\cite{Ferlito:2016grh}, where the Higgs branch of $USp(2N)$ SQCD with $2N$ flavours was shown to be the union of two cones, which correspond to the Coulomb branches of the $\mathcal{T}_+$ and $\mathcal{T}_-$ quivers, respectively \footnote{For $N=1$ this was already observed in~\cite{Gaiotto:2008ak}, see also~\cite{Seiberg:1994aj} for the four-dimensional $\mathcal{N}=2$ theory, which has the same Higgs branch as the 3d $\mathcal{N}=4$ theory. For $N>1$, the presence of two components exchanged by the $\mathbb{Z}_2$ parity was pointed out in~\cite{Gaiotto:2008ak}.}. 

Our result can also be compared with the analysis of the Coulomb branch of
the bad $USp(2N)$ SQCD carried out in~\cite{Assel:2018exy}. For $F=2N$ there
are two most singular points, exchanged by $\mathbb{Z}_2$, where the two
components of the Higgs branch meet the Coulomb branch and the theory flows to
an interacting SCFT. At each of the two points, the mirror of this SCFT is
given by one of our $\mathcal{T}_\pm$ quivers.
In addition, there is a single \emph{symmetric vacuum}, the only one preserving
$\mathbb{Z}_2$, where the infrared theory is $USp(2N-2)$ with $2N$ flavours
plus one free twisted hypermultiplet. At generic parameter $m$ none of our frames
corresponds to this vacuum. We come back to this point in
Section~\ref{sec:bad-symmetric}.

\subsection{\texorpdfstring{$USp(4)$}{USp(4)} with 3 flavours}
\label{sec:bad-usp4F3}
When $F < 2N$ in the $Usp(2N)$ SQCD with $F$ flavours, the structure of the result becomes more intricate. As a first example, we consider $USp(4)$ SQCD with $3$ flavours.

\begin{figure}[h!]
\centering
\includegraphics[width=1.1\textwidth]{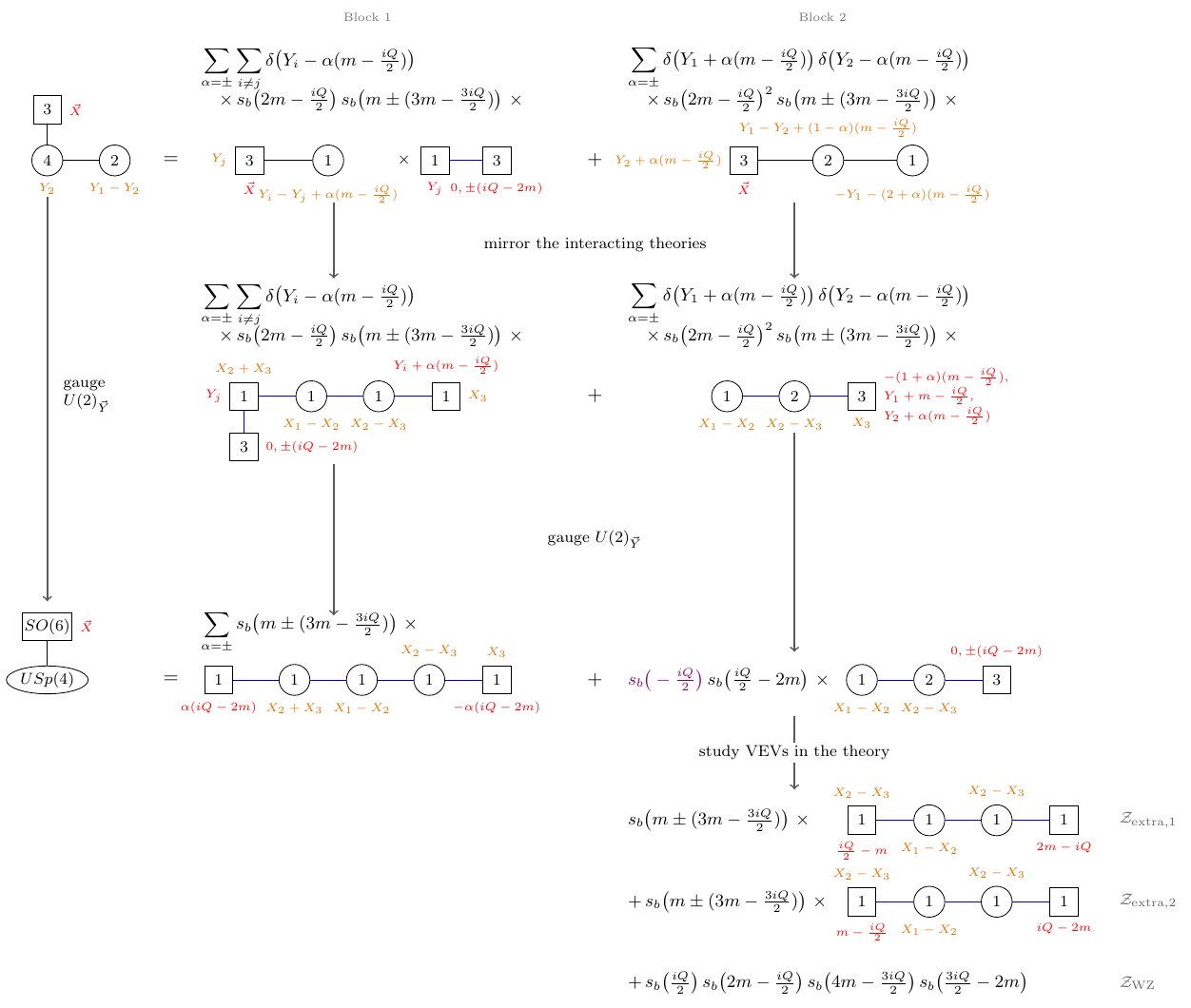}
\caption{Derivation of the partition function of bad $USp(4)$ with $3$ flavours. On the left, gauging $U(2)_{\vec Y}$ on the Coulomb branch of the bad starting quiver yields $USp(4)$ with $3$ flavours. On the right, the same gauging is performed on the sum of frames obtained by applying the electric algorithm to the bad theory in the top-left corner, which we organise into two blocks. Block~1 contains four frames, each given by $U(1)$ with $3$ flavours, $3$ free twisted hypermultiplets, and a delta function fixing one of the $\vec Y$ parameters. Block~2 contains two frames, each given by $T[SU(3)]$ and two delta functions fixing both $Y_1$ and $Y_2$. In the first step, we take the mirror dual of the interacting theory in each frame, and in the second step we gauge $U(2)_{\vec Y}$. In Block~1, the frames are identified in pairs by the Weyl group, yielding two frames, each given by an Abelian linear quiver and a free twisted hypermultiplet. Notice that this Abelian quiver is the mirror dual of $SU(2)$ with $3$ flavours, albeit with a specialised flavour parameter. In Block~2, the two frames coincide. After the gauging, a zero $s_b(-iQ/2)$ appears, highlighted in violet, which must be treated carefully (see the main text for more details).}
\label{fig:bad-usp4F3}
\end{figure}

The procedure is summarised in Figure~\ref{fig:bad-usp4F3}. We start by considering the linear quiver in the top-left corner of the figure. Gauging the $U(2)$ topological symmetry of the $U(2)$ node induces the appearance of the converter module, which converts $U(4)$ into $USp(4)$ and yields the bad $USp(4)$ SQCD with $3$ flavours, as shown on the left-hand side of Figure~\ref{fig:bad-usp4F3}. In this case as well, the starting unitary theory is bad, since the $U(4)$ node sees $3+2=5<8$ flavours.

We now apply the electric algorithm to the starting quiver. Doing so produces the sum of six frames shown in the first row on the right-hand side of Figure~\ref{fig:bad-usp4F3}.

We organise the sum of frames into two blocks. Block~1 consists of four frames, each carrying one $\delta$ function that fixes one of the parameters $Y_1, Y_2$. Each of these frames contains $U(1)$ with $3$ flavours, $3$ free twisted hypermultiplets, and additional singlets. The four frames are related in pairs by the action of the Weyl group of $U(2)$, which exchanges $Y_1 \leftrightarrow Y_2$. Block~2 consists of two frames, each carrying two $\delta$ functions that fix both $Y_1$ and $Y_2$. In each of these frames, the interacting theory is $T[U(3)]$, and the two frames are related to each other by the exchange $Y_1 \leftrightarrow Y_2$.

We now take the mirror dual of the interacting theories in each block, as depicted in the second row of Figure~\ref{fig:bad-usp4F3}. In Block~1, the mirror dual of $U(1)$ with $3$ flavours is an Abelian linear quiver with two gauge nodes. In Block~2, $T[U(3)]$ is self-mirror, and in the mirror description the parameters $\vec Y$ become the real masses of the $3$ flavours coupled to the $U(2)$ node.

We now proceed to gauge $U(2)_{\vec Y}$, which acts separately on each frame.
In Block~1 the $\delta$ function sets one of the $Y_1,Y_2$ parameters. The two
frames related by the Weyl group give the same contribution, which cancels the
$\tfrac12$ Weyl factor in the $U(2)$ gauging measure, and only $U(1)$ is
left to be gauged (after the action of the $\delta$ function). Upon imposing the $\delta$-function constraint, several
fields become massive. 
The remaining twisted hypermultiplet becomes a fundamental matter field for
the newly gauged $U(1)$ node, and the contact terms provide its FI parameter
$X_2+X_3$. 

Altogether, we obtain two frames, each given by the Abelian linear quiver with three gauge nodes shown in the bottom row of Block~1, together with a free twisted hypermultiplet. The two frames are exchanged by the $\mathbb{Z}_2$ parity, which acts as $X_3 \to -X_3$. The interacting quiver in each frame is the mirror dual of $USp(2)$ with $3$ flavours. Notice, however, a subtlety. The real mass parameter for the $U(1)$ flavour symmetry of the Abelian quiver is fixed to a combination of $m$ and $iQ/2$. Under mirror symmetry, this parameter is mapped to the parameter associated with the $U(1)$ topological symmetry of $USp(2)$ with $3$ flavours. However, in $USp(2)$ with $3$ flavours, this $U(1)$ symmetry is emergent in the IR: there is no Fayet--Iliopoulos term in the Lagrangian, and hence no parameter in the partition function to which this value can be assigned.

The gauging in Block~2 requires more care. The two frames are exchanged by the Weyl group of $U(2)_{\vec Y}$ and yield the same contribution, which again cancels the Weyl factor $\tfrac{1}{2}$. Since the $\delta$ functions fix both $Y_1$ and $Y_2$, no integrals remain. Upon imposing the $\delta$-function constraints, several fields become massive and a new feature emerges: the apperance of a singlet factor $s_b(-\tfrac{iQ}{2})$, which vanishes. This is the contribution of a chiral multiplet of R-charge $2$,\footnote{In our conventions, a chiral multiplet of R-charge $r$ and no other charges contributes $s_b\big(\tfrac{iQ}{2}(1-r)\big)$ to the partition function; see Appendix~\ref{S3conventions}.} neutral under all symmetries, and it is highlighted in violet in Figure~\ref{fig:bad-usp4F3}. Naively, this zero would make the entire contribution of Block~2 vanish. However, the remaining integrand is singular: as the parameters are tuned to the support of the $\delta$ functions, the poles of the integrand move in the complex plane until the integration contour becomes trapped between colliding sets of poles. The zero and the pinching of the contour therefore arise together, so that Block~2 takes the indeterminate form $0\cdot\infty$. As in~\cite{Garavaglia:2026kcc,Garavaglia:2026qgw} (see also \cite[section 5]{Isachenkov:2014eya} for a discussion on contour pinching), such a contribution has to be evaluated by taking the residues at the pinching poles, and, as we show below, the zero cancels the divergence produced by the pinching.

At the level of the partition function we find:
\begin{equation}
\begin{aligned}
  \int\mathrm{d}\vec Y\,\Delta^{\rm CB}_2(\vec Y;m)\,\mathcal{Z}_{\rm Block\,2}
  &=s_b\big(-\tfrac{iQ}{2}\big)\,s_b\big(\tfrac{iQ}{2}-2m\big)\,
   \PFS{}^{[1^3]}\big((2m-iQ,\,0,\,iQ-2m),\vec X,\tfrac{iQ}{2}-m\big)\\
  &=s_b\big(-\tfrac{iQ}{2}\big)\,s_b\big(\tfrac{iQ}{2}-2m\big)
   \int\mathrm{d}z\,\Delta^{\rm CB}_1(z;m)\,e^{2\pi i z(X_1-X_2)}\\
  &\quad\times\int\mathrm{d}\vec v\,\Delta^{\rm CB}_2(\vec v;m)\,
   e^{2\pi i(X_2-X_3)(v_1+v_2)}\prod_{a=1}^2 s_b\big(m\pm(z-v_a)\big)\\
  &\quad\times\prod_{a=1}^2 s_b\big(m\pm(v_a+iQ-2m)\big)\,s_b\big(m\pm v_a\big)\,
   s_b\big(m\pm(v_a-iQ+2m)\big)\,,
\end{aligned}
\label{eq:bad-usp4F3-block2}
\end{equation}
As anticipated, although the integral is multiplied by a zero, inspecting the poles of the integrand reveals that they pinch the integration contour. To trace the origin of this divergence explicitly, we examine the contribution of flavours of the $U(2)$ gauge node in~\eqref{eq:bad-usp4F3-block2}, isolating two chiral multiplets charged under this node whose contribution to the partition function is:
\begin{equation}
  s_b(m+v_1)\,s_b(iQ-m-v_1)\,.
\end{equation}
These double sine functions have poles at
\begin{equation}
  v_1=\tfrac{iQ}{2}-m+i\Big(n_1b+\tfrac{n_2}{b}\Big)\,,\qquad
  v_1=\tfrac{iQ}{2}-m-i\Big(n_3b+\tfrac{n_4}{b}\Big)\,,\qquad
  n_i\in\mathbb{Z}_{\ge0}\,.
\end{equation}
The leading poles, with $n_i=0$, collide from the two sides of the integration
contour and pinch it at $v_1=\tfrac{iQ}{2}-m$.

Evaluating the contour in the presence of this pinching freezes $v_1$ at
$\tfrac{iQ}{2}-m$, and the partition function is obtained by evaluating the
residues associated with the pinching poles. These residues produce a
divergence $s_b(\tfrac{iQ}{2})$, which is compensated by the zero
$s_b(-\tfrac{iQ}{2})$. We considered the gauge parameter $v_1$, however the same computation applies for $v_2$ and we obtain the same contribution
cancelling the Weyl factor $\tfrac12$ of $U(2)$. The contributions involving the
broken gauge generators combine with those of the corresponding adjoint and
hypermultiplet components and cancel. We find:
\begin{equation}
\begin{aligned}
  \mathcal{Z}_{\rm extra_1}
  &=s_b\big(m\pm(3m-\tfrac{3iQ}{2})\big)\,
   e^{2\pi i(X_2-X_3)(\frac{iQ}{2}-m)}
   \int\mathrm{d}z\,\Delta^{\rm CB}_1(z;m)\,e^{2\pi i z(X_1-X_2)}
   \\
  &\quad\times \int\mathrm{d}v\,\Delta^{\rm CB}_1(v;m)\,e^{2\pi i v(X_2-X_3)} s_b\big(m\pm(z+m-\tfrac{iQ}{2})\big)\,
   s_b\big(m\pm(z-v)\big)\,
  \\
  &\quad\times s_b\big(m\pm(v+iQ-2m)\big)\,,
\end{aligned}
\label{eq:bad-usp4F3-extra-prime}
\end{equation}
where $v\equiv v_2$ is the surviving parameter of the $U(2)$ node. This is an
Abelian linear quiver with two gauge nodes, whose two flavours have masses
$\tfrac{iQ}{2}-m$ and $2m-iQ$, times a free twisted hypermultiplet
$s_b\big(m\pm(3m-\tfrac{3iQ}{2})\big)$ and a contact term. This is the first theory in the last row of Figure~\ref{fig:bad-usp4F3}, after the pinching.

Physically, the pinching signals that an operator acquires a VEV. The meson built from the two chiral multiplets above is neutral under all symmetries and has vanishing R-charge. Consequently, it can couple in the superpotential to the chiral multiplet of R-charge $2$ encountered previously. Moreover, since this R-charge $2$ singlet is completely neutral, it can also appear linearly in the superpotential; taking its equation of motion then forces the meson to acquire a non-zero VEV.
The pinching evaluates the effect of its VEV.
However notice that this is not the only
pinching that occurs in~\eqref{eq:bad-usp4F3-block2}. 

We can indeed find other mesonic operators that are uncharged under all symmetries and thus can acquire a VEV (correspondingly we have different pinching of the integration contour)
In particular, the two chirals\footnote{Notice that these are similar to the chiral multiplets considered previously. The only difference is that the gauge parameter has the opposite sign.}
\begin{equation}
  s_b(m-v_1)\,s_b(iQ-m+v_1)
\end{equation}
contributing to~\eqref{eq:bad-usp4F3-block2} have poles at
\begin{equation}
  v_1=m-\tfrac{iQ}{2}+i\Big(n_1b+\tfrac{n_2}{b}\Big)\,,\qquad
  v_1=m-\tfrac{iQ}{2}-i\Big(n_3b+\tfrac{n_4}{b}\Big)\,,\qquad
  n_i\in\mathbb{Z}_{\ge0}\,,
\end{equation}
whose leading poles ($n_i=0$) pinch the integration contour at $v_1=m-\tfrac{iQ}{2}$.
Proceeding as above, we find
\begin{equation}
\begin{aligned}
  \mathcal{Z}_{\rm extra_2}
  &=s_b\big(m\pm(3m-\tfrac{3iQ}{2})\big)\,
   e^{2\pi i(X_2-X_3)(m-\frac{iQ}{2})}
   \int\mathrm{d}z\,\Delta^{\rm CB}_1(z;m)\,e^{2\pi i z(X_1-X_2)}
  \\
  &\quad\times \int\mathrm{d}v\,\Delta^{\rm CB}_1(v;m)\,e^{2\pi i v(X_2-X_3)} s_b\big(m\pm(z-m+\tfrac{iQ}{2})\big)\,
   s_b\big(m\pm(z-v)\big)\,\\
  &\quad\times
   s_b\big(m\pm(v-iQ+2m)\big)\,,
\end{aligned}
\label{eq:bad-usp4F3-extra}
\end{equation}
which is the second theory in the last row of Figure \ref{fig:bad-usp4F3}. It
has the same structure as~\eqref{eq:bad-usp4F3-extra-prime}, with the masses of
the two flavours of the Abelian quiver now given by $m-\tfrac{iQ}{2}$ and
$iQ-2m$, and it is the image of~\eqref{eq:bad-usp4F3-extra-prime} under the
$\mathbb{Z}_2$ parity.

Finally, consider the long meson that connects the flavours of the $U(2)$ node
with masses $2m-iQ$ and $iQ-2m$, passing through the $U(1)$ node. The four
chirals it is built from contribute to~\eqref{eq:bad-usp4F3-block2} as
\begin{equation}
  s_b\big(m+v_2-2m+iQ\big)\,s_b\big(m+z-v_2\big)\,s_b\big(m+v_1-z\big)\,
  s_b\big(m-v_1+iQ-2m\big)\,.
\end{equation}
These double sine functions have poles at
\begin{equation}
\begin{aligned}
  &v_2=m-\tfrac{iQ}{2}+i\Big(n_1b+\tfrac{n_2}{b}\Big)\,,&\qquad
  &z=v_2+\tfrac{iQ}{2}-m+i\Big(n_3b+\tfrac{n_4}{b}\Big)\,,\\
  &v_1=z+\tfrac{iQ}{2}-m+i\Big(n_5b+\tfrac{n_6}{b}\Big)\,,&\qquad
  &v_1=\tfrac{iQ}{2}-m-i\Big(n_7b+\tfrac{n_8}{b}\Big)\,,
\end{aligned}
\end{equation}
with $n_i\in\mathbb{Z}_{\ge0}$. Combining the first three conditions gives
$v_1=\tfrac{iQ}{2}-m+i\Big((n_1+n_3+n_5)\,b+\tfrac{n_2+n_4+n_6}{b}\Big)\,,$ which collides with the last one for $n_i=0$, so that the leading poles pinch
the contour of $v_1$ at $v_1=\tfrac{iQ}{2}-m$. 

In a similar way, combining different conditions, the contours of $z$ and $v_2$ are also pinched by the leading poles, respectively at $z=0$ and $v_2=m-\tfrac{iQ}{2}$.

Correspondingly, the long meson
has vanishing total charge and can acquire a VEV. The two possible assignments
of the frozen values to $v_1$ and $v_2$ cancel the Weyl factor $\tfrac12$. The
divergence of the pinching of $v_1$ is compensated by $s_b(-\tfrac{iQ}{2})$. Evaluating the contour in the presence
of these pinchings, all the gauge integrals are frozen and we find the
Wess--Zumino model
\begin{equation}
  \mathcal{Z}_{\rm WZ}=s_b\big(\tfrac{iQ}{2}\big)\,s_b\big(2m-\tfrac{iQ}{2}\big)\,
  s_b\big(4m-\tfrac{3iQ}{2}\big)\,s_b\big(-2m+\tfrac{3iQ}{2}\big)\,,
  \label{eq:bad-usp4F3-WZ}
\end{equation}
that is, the two free twisted hypermultiplets
$s_b\big(m\pm(m-\tfrac{iQ}{2})\big)$ and $s_b\big(m\pm(3m-\tfrac{3iQ}{2})\big)$,
which is the third theory in the last row of Figure~\ref{fig:bad-usp4F3}. The
factor $s_b(\tfrac{iQ}{2})$ is the contribution of a neutral chiral of R-charge
$0$ and it's divergent. Note that this is the field content of
the symmetric vacuum of~\cite{Assel:2018exy} for $N=2$, $F=3$, and we come back
to it in Section~\ref{sec:bad-symmetric}.

Analysing these pinchings, Block~2 thus gives a sum of three frames, as
reported in Figure~\ref{fig:bad-usp4F3}. However, it is not clear whether all
these contributions have to be considered\footnote{For example, the
Wess--Zumino frame~\eqref{eq:bad-usp4F3-WZ} contains the divergent factor
$s_b(\tfrac{iQ}{2})$, and following the criterion of~\cite{Giacomelli:2023zkk} in the case of unitary bad theories,
frames containing $s_b(\tfrac{iQ}{2})$ have to be discarded.}. 

A possible way to fix this ambiguity is suggested by studying FI deformations \cite{vanBeest:2021xyt} at the level of partition functions \cite{Garavaglia:2026kcc}. We can start from the mirror duality of the $Usp(4)$ balanced theory with $5$ flavours and decoupling 
flavours by large real masses, which in the mirror are FI deformations, until we get as an electric theory
$USp(4)$ with $3$ flavours.
On the mirror side we should get the corresponding sum of frames. Preliminary computations along these lines suggest that the frames obtained via the pinching should not be considered, and thus we should consider only the frame obtained from block 1, however we leave a detailed study of this
procedure for future work.

We can compare these results with the Coulomb branch analysis of bad $USp(4)$ SQCD with $3$ flavours in~\cite{Assel:2018exy}. In this case, the most singular locus consists of a single extended component, at a generic point of which the IR theory is $USp(2)$ SQCD with $3$ flavours plus one free twisted hypermultiplet. Each of the two frames in Block~1 has precisely this field content. The symmetric vacuum of~\cite{Assel:2018exy} in this case is a smooth point of the Coulomb branch, lying outside the most singular locus, where the IR theory consists of two free twisted hypermultiplets. This matches the field content of $\mathcal{Z}_{\mathrm{WZ}}$ in~\eqref{eq:bad-usp4F3-WZ}. On the other hand, the frames $\mathcal{Z}_{\mathrm{extra},1}$ and $\mathcal{Z}_{\mathrm{extra},2}$, whose interacting part is the mirror dual of $U(1)$ with $3$ flavours, do not appear to correspond to any vacuum of the theory\footnote{Notice that in these frames the flavour symmetry is only $SU(3)\subset SO(6)$. While the $\mathbb Z_2$ parity also acts on the Coulomb branch and can therefore be spontaneously broken, as happens in each frame of Block~1, the $SO(6)$ symmetry acts only on the Higgs branch and is not expected to be broken on the Coulomb branch. This suggests that these frames should not contribute.}. A precise understanding of the frames arising from contour pinching and their relative coefficients remains open.
\subsection{\texorpdfstring{$USp(6)$}{USp(6)} with 4 flavours}
\label{sec:bad-usp6F4}
\begin{figure}[h!]
\centering
\includegraphics[width=0.95\textwidth]{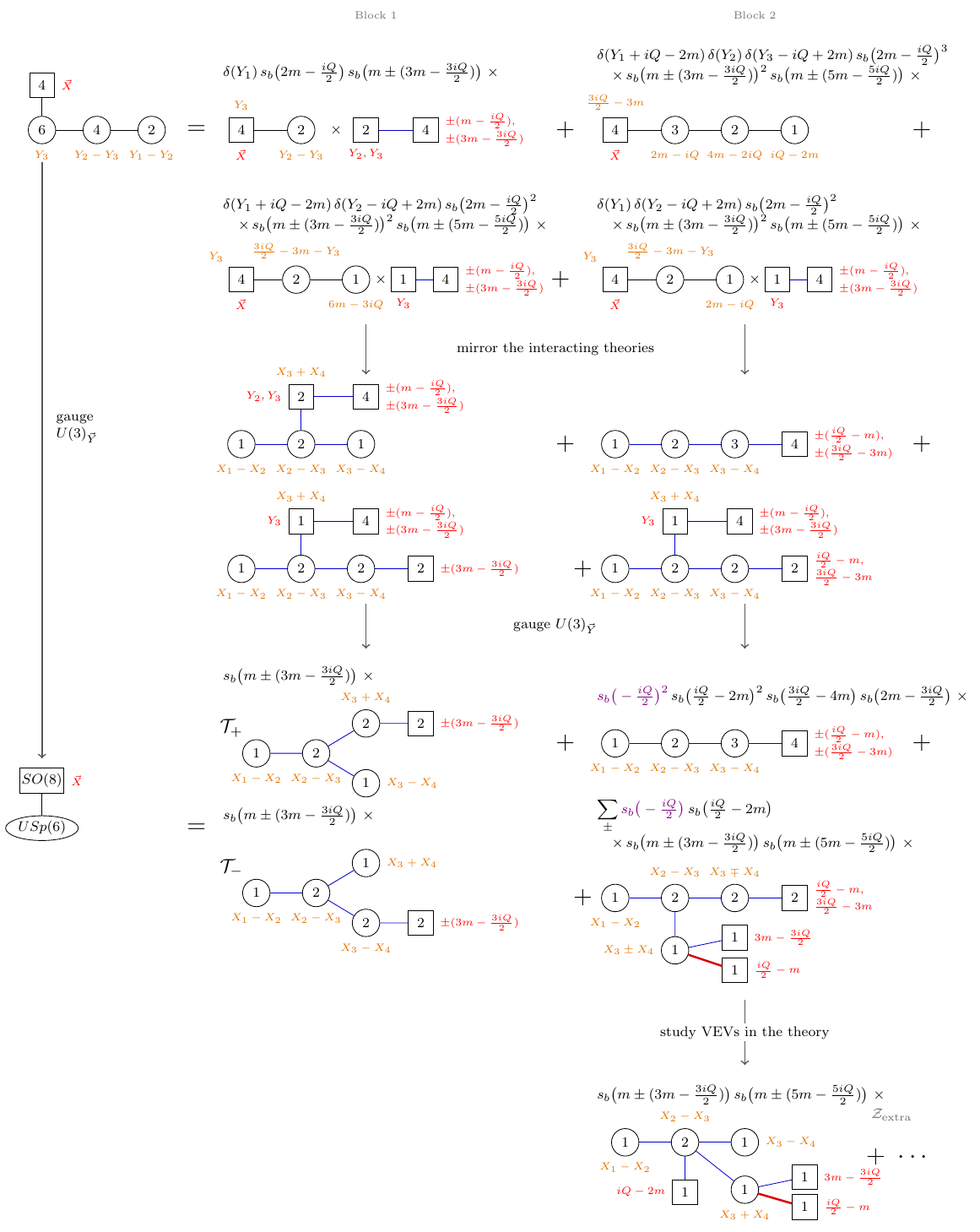}
\caption{Derivation of the partition function of bad $USp(6)$ with $4$ flavours. The $27$ frames produced by the electric algorithm are organised into two blocks, and for each block we display one representative frame. Block~1 contains the $9$ frames without zeros after gauging and yields $\mathcal{T}_\pm$. Block~2 contains the $18$ frames with zeros, highlighted in violet, where contour pinching occurs; we display only one of the resulting frames, $\mathcal{Z}_{\mathrm{extra}}$, whose red hypermultiplet has axial charge $+1$ and r-charge $+1$. The $\cdots$ after the pinching denotes the various frames that can arise.}
\label{fig:bad-usp6F4}
\end{figure}

We now consider $USp(6)$ SQCD with $4$ flavours. Since the procedure is the same as in the previous sections, we outline only the main steps, which are summarised in Figure~\ref{fig:bad-usp6F4}.

We start from the linear quiver in the top-left corner of the figure. Gauging the $U(3)$ topological symmetry of the tail induces the converter module, which converts $U(6)$ into $USp(6)$ and yields bad $USp(6)$ SQCD with $4$ flavours. The starting unitary theory is bad as well, since the $U(6)$ node sees $4+4=8<12$ flavours.

We now apply the electric algorithm to the starting quiver, producing the $27$ frames shown in the first row of Figure~\ref{fig:bad-usp6F4}. We organise them into two blocks, according to whether the zero $s_b(-\tfrac{iQ}{2})$ appears after gauging. Block~1 consists of $3$ frames with one $\delta$ function, where the interacting theory is $U(2)$ with $4$ flavours, and $6$ frames with two $\delta$ functions, where the interacting theory is the linear quiver $U(2)\times U(1)$ with $4$ flavours coupled to the $U(2)$ node. Block~2 consists of $6$ frames with three $\delta$ functions and $T[SU(4)]$ as the interacting theory, together with $12$ frames with two $\delta$ functions and the same $U(2)\times U(1)$ linear quiver.

As in the previous sections, we then take the mirror duals of the interacting theories, shown in the second row of Figure~\ref{fig:bad-usp6F4}, and gauge $U(3)_{\vec Y}$, obtaining the frames in the third row of the figure. In each sum, the frames related by the Weyl group of $U(3)_{\vec Y}$ yield the same contribution, which cancels (part of) the Weyl factor $\tfrac{1}{3!}$. Block~1 behaves just like the case of $USp(4)$ with $4$ flavours: the first sum yields $\mathcal{T}_+$ and the second $\mathcal{T}_-$, where the two flavours of these quivers now have real masses $\pm(3m-\tfrac{3iQ}{2})$. Both frames are multiplied by a free twisted hypermultiplet and are exchanged by the $\mathbb{Z}_2$ parity.

In Block~2, instead, the gauging produces zeros $s_b(-\tfrac{iQ}{2})$. The Weyl group of $U(3)_{\vec Y}$ identifies equivalent frames, so that the $6$ frames whose interacting theory is $T[SU(4)]$ yield a single contribution with two zeros, while the remaining $12$ frames yield two contributions, exchanged by $\mathbb{Z}_2$, each with one zero. These contributions are shown in the third row of Figure~\ref{fig:bad-usp6F4}. At the same time, the corresponding integrals are divergent, so contour pinching occurs as in the previous section. In this case, multiple operators can acquire a VEV, and the pinching produces several frames. Rather than listing all of them, we focus on one interesting example, denoted by $\mathcal{Z}_{\mathrm{extra}}$.

It arises from the contributions with a single zero. Analysing one of the possible ways the contour can pinch, we obtain the frame $\mathcal{Z}_{\mathrm{extra}}$ shown at the bottom of Figure~\ref{fig:bad-usp6F4}. Note that this frame contains a hypermultiplet with axial charge $+1$, depicted in red, which contributes $s_b\big(-m\pm(Y-\tfrac{iQ}{2}+m)\big)$ to the partition function, where $Y$ is the Cartan parameter of the $U(1)$ node to which it is attached.

\begin{figure}[h!]
\centering
\includegraphics[width=0.9\textwidth]{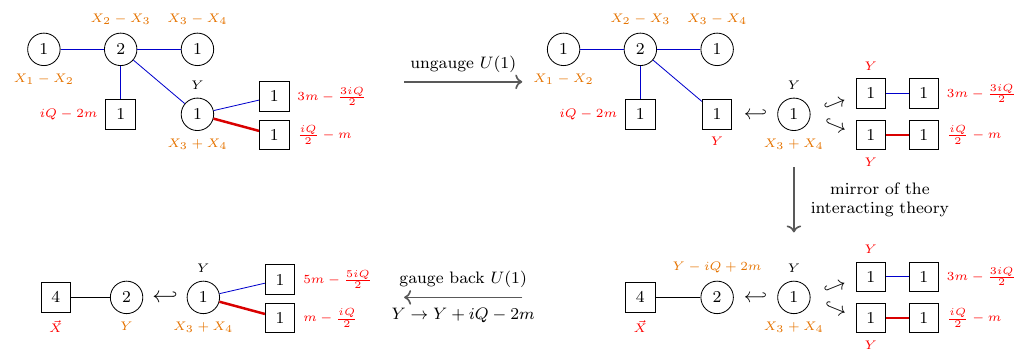}
\caption{Interpretation of the frame $\mathcal{Z}_{\mathrm{extra}}$ from Figure~\ref{fig:bad-usp6F4}, omitting the free twisted hypermultiplets. First, we ungauge the $U(1)$ node with gauge parameter $Y$. Second, we take the mirror dual of the remaining interacting quiver. Finally, we gauge back the $U(1)$ node and shift $Y\to Y+iQ-2m$. The result is $U(2)$ with $4$ flavours, whose topological symmetry is gauged by a $U(1)$ node coupled to the blue and red hypermultiplets.}
\label{fig:bad-usp6F4-extra}
\end{figure}

This frame admits a suggestive interpretation, shown in Figure~\ref{fig:bad-usp6F4-extra}, where it is displayed in the top-left corner (omitting the free hypermultiplets and showing only the interacting sector). We first ungauge the $U(1)$ node with gauge parameter $Y$, to which the blue and red hypermultiplets are attached. Taking the mirror dual of the remaining interacting quiver, we find $U(2)$ with $4$ flavours, flavour parameters $\vec X$, and FI parameter $Y-iQ+2m$, while the $U(1)$ node now gauges its topological symmetry. Finally, gauging back the $U(1)$ node and shifting $Y\to Y+iQ-2m$, we obtain $U(2)$ with $4$ flavours whose $U(1)$ topological symmetry is gauged and coupled to the extra matter charged under $U(1)_Y$, namely, the blue and red hypermultiplets, with their real masses shifted accordingly.

Interestingly, without this extra matter, gauging the $U(1)$ topological symmetry would turn $U(2)$ into $SU(2)$, reducing the frame to $SU(2)=USp(2)$ with $4$ flavours, which is a good theory.

We can compare these results with the Coulomb branch analysis of bad $USp(6)$ SQCD with $4$ flavours in~\cite{Assel:2018exy}.  In this case, the most singular locus consists of two components exchanged by $\mathbb{Z}_2$. At a generic point of each component, the IR theory is the one found at the most singular points of $USp(4)$ with $4$ flavours, whose mirror is given by one of the quivers $\mathcal{T}_\pm$ of Section~\ref{sec:bad-F2N}, plus one free twisted hypermultiplet. Each of the two frames in Block~1 has precisely this field content, and they are likewise exchanged by $\mathbb{Z}_2$. The symmetric vacuum of~\cite{Assel:2018exy} is again a smooth point of the Coulomb branch, where the IR theory consists of three free twisted hypermultiplets. This field content can be reproduced by one of the frames arising from contour pinching.\footnote{Interestingly, in~\cite{Assel:2018exy} the Coulomb branch of $USp(6)$ with $4$ flavours features a codimension-one singular locus, at a generic point of which the IR theory is $USp(2)$ with $4$ flavours plus two free twisted hypermultiplets. Up to the extra matter, this matches the field content of $\mathcal{Z}_{\mathrm{extra}}$, which likewise includes two free twisted hypermultiplets.}. As in the case of $USp(4)$ with $3$ flavours, these frames, such as $\mathcal{Z}_{\mathrm{extra}}$ and the one reproducing the symmetric vacuum, depend on how the $0\cdot\infty$ indeterminacy is regularised, and our computation does not determine their relative coefficients.
\subsection{\texorpdfstring{$USp(2N)$}{USp(2N)} SYM}
\label{sec:bad-evil}

\begin{figure}[h!]
\centering
\includegraphics[width=0.9\textwidth]{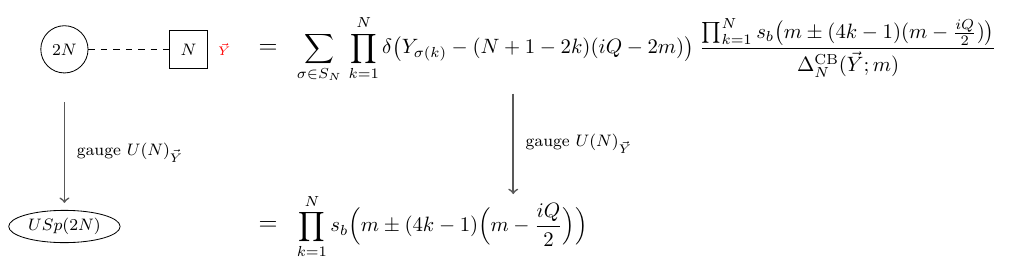}
\caption{Derivation of the partition function of pure $USp(2N)$ SYM. Applying the electric algorithm to the linear quiver yields $N!$ frames related by the Weyl group of $U(N)_{\vec Y}$ (that is, the permutation group $S_N$). Upon gauging $U(N)_{\vec Y}$, the measure $\Delta^{\mathrm{CB}}_N(\vec Y;m)$ cancels, leaving $N$ free twisted hypermultiplets.}
\label{fig:bad-uspSYM}
\end{figure}

Finally, we consider pure $USp(2N)$ SYM. Since the procedure is the same as in the previous sections, we outline only the main steps, which are summarised in Figure~\ref{fig:bad-uspSYM}.

We start from the theory in the top-left corner of the figure, where the dashed line denotes $T_{[2^N]}[U(2N)]$. Gauging the $U(N)_{\vec Y}$ symmetry of $T_{[2^N]}[U(2N)]$ induces the converter module, which converts $U(2N)$ into $USp(2N)$ and yields pure $USp(2N)$ SYM. In this case too, the starting unitary theory is bad, since the $U(2N)$ node sees only $2N-2<4N$ flavours. As before, we first evaluate the partition function of the bad theory using the electric algorithm and then perform the gauging frame by frame.
The electric algorithm produces several frames, in all of which the parameters $\vec Y$ are frozen by $\delta$ functions\footnote{Note that in some frames, the number of $\delta$ functions exceeds the number of parameters $\vec Y$; once $\vec Y$ is fixed, the remaining $\delta$ functions depend solely on $m$. Since such frames vanish for generic $m$, we discard them following the criterion of~\cite{Giacomelli:2024laq}}. We obtain in total $N!$ frames that are mapped into one another by the Weyl group of $U(N)_{\vec Y}$, and on the support of the $\delta$ functions their singlets combine into $N$ free twisted hypermultiplets divided by the measure $\Delta^{\mathrm{CB}}_N$, as shown in the first row of Figure~\ref{fig:bad-uspSYM}.

Upon gauging $U(N)_{\vec Y}$, the measure drops out and the $N!$ identical terms in the sum cancel the Weyl factor contained in the measure of the $U(N)$ gauging, so that
\begin{equation}
  \mathcal{Z}_{USp(2N),0}(m)=\prod_{k=1}^{N}s_b\Big(m\pm(4k-1)\big(m-\tfrac{iQ}{2}\big)\Big)\,,
  \label{eq:bad-sym-result}
\end{equation}
namely the partition function of $N$ free twisted hypermultiplets, in agreement with the moduli space analysis of~\cite{Assel:2018exy}.

\subsection{Comparison with the Aharony-like identity}
\label{sec:bad-symmetric}

For a specific value of the axial parameter, $m=\tfrac{iQ}{4}$ (that is the usual $\mathcal{N}=4 $ R-charge assingment), the $S^3_b$ partition function of $\mathcal{N}=4$ $USp(2N)$ SQCD with $F$ flavours, coincides with that of the $\mathcal{N}=2$ $USp(2N)$ theory with $2F$ fundamental chiral multiplets and no adjoint multiplet. For the latter, Aharony duality~\cite{Aharony:1997gp} corresponds to an exact identity for the partition function, proven by van de Bult~\cite{vandeBult:2007}. In this final subsection, we compare our results for the bad theories with this identity.

\paragraph{The $\mathcal{N}=2$ identity.} Consider the $\mathcal{N}=2$ theory with gauge group $USp(2N)$, $2F$ chiral multiplets in the fundamental representation, and no superpotential. We assign R-charge $r$ and real mass parameters $\pm X_1,\dots,\pm X_F$ to the $2F$ chiral multiplets, so that the partition function reads
\begin{equation}
  Z^{\mathcal N=2}_{USp(2N),2F}(\vec X;r)=\int\mathrm d\vec z\,
\frac{\prod_{j=1}^{F}\prod_{i=1}^{N}s_b\big(\tfrac{iQ}{2}(1-r)\pm z_i\pm X_j\big)}
{\prod_{i<j}s_b\big(\tfrac{iQ}{2}\pm z_i\pm z_j\big)\prod_{i}s_b\big(\tfrac{iQ}{2}\pm 2z_i\big)}\,.
  \label{eq:bad-N2-pf}
\end{equation}
For $F\ge N+1$, an identity due to van de Bult~\cite{vandeBult:2007}, which corresponds in field theory to Aharony duality for $USp(2N)$~\cite{Aharony:1997gp}, relates~\eqref{eq:bad-N2-pf} to the partition function of $USp(2\widetilde N)$ (with $\widetilde N=F-N-1$), coupled to $2F$ chiral multiplets of R-charge $1-r$, the $F(2F-1)$ mesons in the antisymmetric representation of $SU(2F)$ of R-charge $2r$, and a singlet $Y$ that flips the fundamental monopole and carries R-charge $R_Y=2F(1-r)-2N$:
\begin{equation}
\begin{split}
  \mathcal{Z}^{\mathcal{N}=2}_{USp(2N),2F}(\vec X;r)
  &=s_b\big(\tfrac{iQ}{2}(1-R_Y)\big)\,
   s_b\big(\tfrac{iQ}{2}(1-2r)\big)^{F}
   \prod_{1\le a<b\le F}s_b\big(\tfrac{iQ}{2}(1-2r)\pm X_a\pm X_b\big)\\
  &\quad\times\mathcal{Z}^{\mathcal{N}=2}_{USp(2\widetilde N),2F}(\vec X;1-r)\,.
\end{split}
\label{eq:bad-aharony}
\end{equation}
The electric integral converges for $r<\tfrac{F-N}{F}$, while the dual integral converges for $r>\tfrac{F-N-1}{F}$, so there is always a range of $r$ where~\eqref{eq:bad-aharony} holds as an equality between convergent integrals.
\paragraph{The $\mathcal{N}=4$ theory at $m=\tfrac{iQ}{4}$.} The partition function of $\mathcal{N}=4$ $USp(2N)$ SQCD with $F$ flavours and axial mass parameter $m$ is
\begin{equation}
  \mathcal{Z}^{\mathcal{N}=4}_{USp(2N),F}(\vec X;m)
  =\int\mathrm{d}\vec z\;\Delta^{\mathrm{HB}}_{USp(2N)}(\vec z;m)
  \prod_{i=1}^{N}\prod_{j=1}^{F}s_b\big(\tfrac{iQ}{2}-m\pm z_i\pm X_j\big)\,,
  \label{eq:bad-N4-pf}
\end{equation}
where $\Delta^{\mathrm{HB}}_{USp(2N)}(\vec z;m)$, defined in~\eqref{eq:USpHBmeasure}, collects the contributions of the vector multiplet and of the adjoint chiral multiplet. 
If we set $m=\tfrac{iQ}{4}$
the adjoint chiral multiplet in the vector multiplet has R-charge $1$ and take mass\footnote{at the level of partition function it happens via the identity $s_b(x)\,s_b(-x)=1$)}, and we get:
\begin{equation}
  \mathcal{Z}^{\mathcal{N}=4}_{USp(2N),F}\big(\vec X;\tfrac{iQ}{4}\big)
  =\mathcal{Z}^{\mathcal{N}=2}_{USp(2N),2F}\big(\vec X;\tfrac12\big)\,.
  \label{eq:bad-N4-N2}
\end{equation}

We can now apply~\eqref{eq:bad-aharony} at $r=\tfrac12$. The mesons pair up and cancel via $s_b(x)\,s_b(-x)=1$. Moreover, the dual integral is again an $\mathcal{N}=4$ partition function at $m=\tfrac{iQ}{4}$. We find
\begin{equation}
  \mathcal{Z}^{\mathcal{N}=4}_{USp(2N),F}\big(\vec X;\tfrac{iQ}{4}\big)
  =s_b\Big(\tfrac{iQ}{2}(2N-F+1)\Big)\,
  \mathcal{Z}^{\mathcal{N}=4}_{USp(2(F-N-1)),F}\big(\vec X;\tfrac{iQ}{4}\big)\,.
  \label{eq:bad-aharony-N4}
\end{equation}
Notice that for $F\le 2N$, the point $r=\tfrac12$ lies outside the window of convergence of the electric integral, so~\eqref{eq:bad-aharony-N4} is obtained by analytic continuation in $r$. 
\paragraph{Comparison with our frames.}
We can consider our result for $USp(4)$ with $3$ flavours, but it applies for every result we report in this section.
For $USp(4)$ with $3$ flavours, the r.h.s.\ of~\eqref{eq:bad-aharony-N4} consists of the single factor $s_b(iQ)$. 

For bad $USp(4)$ with $3$ flavours we get a Wess--Zumino frame~\eqref{eq:bad-usp4F3-WZ} that at $m=\tfrac{iQ}{4}$ it yields
\begin{equation}
  s_b\big(\tfrac{iQ}{2}\big)\,s_b(0)\,s_b(iQ)\,s_b\big(-\tfrac{iQ}{2}\big)=s_b(iQ)\,,
\end{equation}
which reproduces the r.h.s.\ of~\eqref{eq:bad-aharony-N4} exactly: the divergent factor $s_b(\tfrac{iQ}{2})$ is compensated by the zero $s_b(-\tfrac{iQ}{2})$. 

In other frames we get for $Usp(4)$ with $3$ flavours, instead, the same zero appears at $m=\tfrac{iQ}{4}$ in the free twisted hypermultiplet while the interacting sector diverges, so that these frames take the indeterminate form $0\cdot\infty$.

This is what happens in general. At $m=\tfrac{iQ}{4}$, all the frames develop a zero $s_b(-\tfrac{iQ}{2})$, corresponding to a chiral multiplet of R-charge $2$, and the resulting contour pinching describes a further VEV. In all the examples we have considered, following this VEV always leads to the r.h.s.\ of~\eqref{eq:bad-aharony-N4}\footnote{For $N+1\le F\le 2N$, the r.h.s.~of~\eqref{eq:bad-aharony-N4} has precisely the field content of the symmetric vacuum of~\cite{Assel:2018exy}, where the IR theory is $USp(2(F-N-1))$ SQCD with $F$ flavours plus $2N-F+1$ free twisted hypermultiplets. }. Naively, therefore, our frames reproduce the r.h.s.\ of~\eqref{eq:bad-aharony-N4} multiple times, whereas it appears only once in the identity itself. As discussed in Section~\ref{sec:bad-usp4F3}, however, the coefficients of the frames produced by contour pinching depend on how the $0\cdot\infty$ indeterminacy is treated. Hence, although every frame obtained via our method flows to the r.h.s.\ of~\eqref{eq:bad-aharony-N4} at $m=\tfrac{iQ}{4}$, our computation determines only which theory appears at this point and not its multiplicity or coefficient, the same subtlety encountered earlier.

\acknowledgments

We thank Sara Pasquetti and Simone Giacomelli for collaborations in early stages of the project and discussions. We also thank Chiung Hwang, Fabio Marino, Matteo Sacchi, Noppadol Mekareeya for discussions.

RC is supported by the STFC Consolidated Grant ST/X000575/1 and the STFC Consolidated Award UKRI4230: Abdus Salam Centre for Theoretical Physics at Imperial College London.

\appendix

\section{$\mathbf{S}^3_b$ partition function notation}
\label{S3conventions}
In this appendix, we collect the explicit expressions for the $S^3_b$ partition function~\cite{Hama:2011ea} used throughout the paper. The $\mathcal{N}=2^*$ setup, the parameter $m$, and the charge assignments for electric and magnetic theories have already been introduced in Section~\ref{sec:notation}, so here we only list the ingredients needed to write the integrals explicitly.

For a 3d $\mathcal{N}=2$ gauge theory with gauge group $G$ and chiral multiplets of trial R-charge $R$, transforming in the representations $R_G$ of $G$ and $R_F$ of the flavour symmetry, the partition function on the squashed sphere is given by the following integral over the Cartan subalgebra of $G$:
\begin{equation}\label{conventionpf}
    \mathcal{Z}(\xi,\vec{X}) = \intd \vec{Z}\;\, e^{2\pi i \xi \sum_{a=1}^{\mathrm{rk}(G)} Z_a}\,
    \frac{\prod_{\vec{\sigma}_G\in R_G}\prod_{\vec{\sigma}_F\in R_F} s_b\Big(\frac{iQ}{2}(1-R)-\vec{\sigma}_G(\vec{Z})-\vec{\sigma}_F(\vec{X})\Big)}{\prod_{\vec{\alpha}\in\Delta(G)} s_b\Big(\frac{iQ}{2}-\vec{\alpha}(\vec{Z})\Big)}\,,
\end{equation}
where
\begin{equation}
    \mathrm{d}\vec{Z}=\frac{1}{|W(G)|}\prod_{a=1}^{\mathrm{rk}(G)}\mathrm{d}Z_a\,.
\end{equation}
Here $\vec{Z}$ and $\vec{X}$ take values in the Cartan subalgebras of the gauge and flavour groups, $\vec{\sigma}_G$ and $\vec{\sigma}_F$ run over the weights of $R_G$ and $R_F$, $\Delta(G)$ is the set of roots of $G$, and $|W(G)|$ is the order of its Weyl group. The exponential factor encodes the contribution of an FI parameter $\xi$, which is present when $G$ contains $U(1)$ factors. The squashing parameter $b$ enters through $Q=b+b^{-1}$ and through the double-sine function, formally defined as
\begin{equation}
    s_b(x)=\prod_{l,n\geq 0}\frac{l\,b+n\,b^{-1}+\frac{Q}{2}-i\,x}{l\,b+n\,b^{-1}+\frac{Q}{2}+i\,x}\,,
\end{equation}
which satisfies $s_b(x)\,s_b(-x)=1$.

In the $\mathcal{N}=2^*$ setup, the contribution of the $\mathcal{N}=2$ vector multiplet and that of the adjoint chiral multiplet in the $\mathcal{N}=4$ vector multiplet are naturally combined into a single measure. When a $U(N)$ symmetry acting on the Higgs branch of an electric theory is gauged, the adjoint chiral multiplet has trial R-charge $2$ and axial charge $-2$ (see Section~\ref{sec:notation}), and the measure reads
\begin{equation}\label{HBmeasure}
    \DHB{N}(\vec{Z};m)=\frac{\prod_{i,j=1}^{N}s_b\big(2m-\frac{iQ}{2}+Z_i-Z_j\big)}{\prod_{i\neq j}^{N}s_b\big(\frac{iQ}{2}+Z_i-Z_j\big)}\,.
\end{equation}
When instead the gauged $U(N)$ symmetry acts on the Coulomb branch, the adjoint chiral multiplet has trial R-charge $0$ and axial charge $2$, and the measure is given by
\begin{equation}\label{eq:CBmeasure}
    \DCB{N}(\vec{Z};m)=\frac{\prod_{i,j=1}^{N}s_b\big(\frac{iQ}{2}-2m+Z_i-Z_j\big)}{\prod_{i\neq j}^{N}s_b\big(\frac{iQ}{2}+Z_i-Z_j\big)}\,.
\end{equation}
The two measures are exchanged by $m\to\frac{iQ}{2}-m$, consistent with the action of mirror symmetry on the axial mass. For a $USp(2N)$ gauge group, gauged on the Higgs branch of an electric theory, the adjoint representation has $N$ zero weights and roots $\pm Z_i\pm Z_j$ ($i<j$) and $\pm 2Z_i$, so that
\begin{equation}\label{eq:USpHBmeasure}
    \DHB{USp(2N)}(\vec{Z};m)=s_b\Big(2m-\frac{iQ}{2}\Big)^{N}\,
    \frac{\prod_{i<j}^{N}s_b\big(2m-\frac{iQ}{2}\pm Z_i\pm Z_j\big)\prod_{i=1}^{N}s_b\big(2m-\frac{iQ}{2}\pm 2Z_i\big)}{\prod_{i<j}^{N}s_b\big(\frac{iQ}{2}\pm Z_i\pm Z_j\big)\prod_{i=1}^{N}s_b\big(\frac{iQ}{2}\pm 2Z_i\big)}\,,
\end{equation}
while the corresponding Coulomb branch measure is again obtained via $m\to\frac{iQ}{2}-m$. The contributions of gauge nodes, hypermultiplets in various representations, as well as those of FI parameters and contact terms, are summarised in Figure~\ref{conventions}.

\bibliographystyle{JHEP}
\bibliography{ref}

\end{document}